\documentclass[11pt]{article}

\usepackage{amsmath,amsfonts,amssymb,amsthm,bbm,stmaryrd}
\usepackage{graphicx}
\usepackage{latexsym}
\usepackage{psfrag}
\usepackage[latin1]{inputenc}
\usepackage{hyperref}
\usepackage{color}
\numberwithin{equation}{section}
\usepackage{float}
\usepackage{multirow}
\usepackage{upgreek}

\newcommand{\be}{\begin{equation}}
\newcommand{\ee}{\end{equation}}
\newcommand{\barray}{\begin{array}}
\newcommand{\earray}{\end{array}}
\newcommand{\bea}{\begin{eqnarray}}
\newcommand{\eea}{\end{eqnarray}}
\newcommand{\bs}{\begin{subequations}}
\newcommand{\es}{\end{subequations}}

\newcommand{\bit}{\begin{itemize}}
\newcommand{\eit}{\end{itemize}}
\newcommand{\bd}{\begin{description}}
\newcommand{\ed}{\end{description}}

\def\nn{\nonumber}

\newcommand{\re}{\mathrm{Re}}
\newcommand{\im}{\mathrm{Im}}

\def\la{\langle}
\def\ra{\rangle}

\def\w{\wedge}
\def\cw{\curlywedge}
\newcommand{\p}{\partial}
\newcommand{\na}{\nabla}

\newcommand{\R}{\mathbb{R}}

\newcommand{\f}{\frac}
\newcommand{\tl}{\tilde}

\renewcommand{\a}{\alpha} \renewcommand{\b}{\beta} \newcommand{\g}{\gamma}  
\renewcommand{\d}{\delta}  \newcommand{\eps}{\epsilon} 
 \renewcommand{\th}{\theta}  \newcommand{\vth}{\vartheta} 
  \renewcommand{\k}{\kappa}  \renewcommand{\l}{\lambda}
\let\m=\mu    \let\n=\nu   \let\r=\rho \let\om=\omega
 \newcommand{\s}{\sigma}  \renewcommand{\t}{\tau}   \let\vphi=\varphi 
\let\G=\Gamma \let\D=\Delta   \let\L=\Lambda 
\let\Si=\Sigma \let\Om=\Omega

\newcommand{\SO}{\mathrm{SO}}
\newcommand{\SL}{\mathrm{SL}(2,\mathbb{C})}

\def\cH{{\cal H}}

\def\cN{{\cal N}}

\newcommand{\cR}{{\mathcal R}}

\newcommand{\eqonS}{\stackrel{\scri}=}
\newcommand{\eqons}{\,\hat{=}\,}
\newcommand{\eqon}[1]{\stackrel{{#1}}=}
\newcommand{\eqonN}{\,\eqon{\sscr\cN}\,}

\usepackage{pgf}
\makeatletter
\newcommand*{\pgfunderleftarrow}{%
  \@ifstar
    {\let\ifpgf@depth\iftrue\mathpalette\@pgfunderleftarrow}
    {\let\ifpgf@depth\iffalse\mathpalette\@pgfunderleftarrow}%
}
\newcommand*{\@pgfunderleftarrow}[2]{%
  #2%
  \edef\pgf@math@fam{\the\fam}%
  \pgfpicture
    \pgfsetbaseline{0pt}%                 % "baseline = 0pt"
    \pgf@relevantforpicturesizefalse      % "overlay"
    \pgfsetroundcap                       % "line cap = round"
    \pgfsetarrowsend{to}%                 % "arrows = -to"
    \pgfutil@tempdima=0.28pt%
    \advance\pgfutil@tempdima by.8\pgflinewidth%
    \pgfutil@tempdima-4\pgfutil@tempdima
    \sbox\pgfutil@tempboxa{$\m@th\fam\pgf@math@fam#1#2$}%
    \advance\pgfutil@tempdima-\dp\pgfutil@tempboxa
    \pgfutil@tempdimb\wd\pgfutil@tempboxa
    \pgfpathmoveto{\pgfqpoint{0pt}{\pgfutil@tempdima}}%
    \pgfpathlineto{\pgfqpoint{-\pgfutil@tempdimb}{\pgfutil@tempdima}}%
    \pgfusepath{stroke}%                  % "draw"
    \ifpgf@depth
      \pgf@relevantforpicturesizetrue
      \pgfpathmoveto{\pgfqpoint{0pt}{-\pgfutil@tempdimb}}%
      \pgfusepath{use as bounding box}%
    \fi
  \endpgfpicture
}
\makeatother
\newcommand{\pbi}[1]{\pgfunderleftarrow{#1}}

\newcommand{\sscr}{\scriptscriptstyle\rm}

\usepackage{manfnt}
\reversemarginpar

\newcommand{\Diff}{{\rm{Diff}}}

\usepackage{mathrsfs}
\newcommand{\Dd}{{\mathscr{D}}}%{{\cal D}}
\newcommand{\scri}{{\mathscr{I}}} 
\newcommand{\exb}{{\cal B}} 
\newcommand{\bb}{{\upbeta}}%{{\ss}}

\newcommand{\os}[1]{\overset{\scriptscriptstyle\circ}{#1}{}}

\usepackage{tikz}
\usetikzlibrary{arrows, decorations.pathmorphing, positioning,calc}
\newcommand{\nG}{n}%{{\mathbb n}}%{\overset{\sscr G}{n}}
\newcommand{\swap}{(1\!\!\leftrightarrow \!\!2)}

\begin{document}

\title{\bf Null infinity as an expanding horizon: \\ symmetry groups and the comparison with physical null hypersurfaces}

\author{\Large{Antoine Rignon-Bret$^a$ and Simone Speziale$^b$}
\smallskip \\ 
\small{$^a$\it{Universit\'e de Lorraine, CNRS, Laboratoire de Physique et de Chimie Th\'eoriques, F-54000, Nancy, France}} \\
\small{$^b$\it{Aix Marseille Univ., Univ. de Toulon, CNRS, CPT, UMR 7332, 13288 Marseille, France}} }
\date{\today}

\maketitle

\begin{abstract}
We consider null infinity in the general case of a time-dependent conformal completion, which makes it an expanding horizon, and describe the special case that makes it an inverted Rindler horizon.
We review various asymptotic symmetry groups that have been proposed, and show how to derive them in a systematic way from a hierarchy of boundary conditions, or equivalently, of universal structures. 
As a new result, we give the definition and explicit expressions of the gBMS and BMSW groups in time-dependent conformal completions. We then compare the symmetry groups of null infinity with the ones found for null hypersurfaces at finite distance, and explain the similarities, in spite of the different dynamics and universal structures. 
For the special case of linear perturbations around Kerr, we provide a general flux formula relating the change of BMS charges to the dynamical entropy of the perturbed horizon.
Finally, we introduce a new symmetry group at null infinity whose universal structure describes rest-frame Bondi spheres (RBS), relevant to asymptotically flat spacetimes that satisfy a certain late-time stationarity condition, and to the study of generalised angular momentum with Diff(S) super-rotations. 
\end{abstract}

\tableofcontents

%--------------------------------------------------------------
\section{Introduction}
%--------------------------------------------------------------

Asymptotic gravitational symmetries at null infinity $\scri$ are typically introduced following two alternative procedures. One is to fix a coordinate system and posit fall-off conditions, as in the original Bondi-van der Burg-Metzner-Sachs (BMS) papers \cite{Bondi:1962px,Sachs:1962zza}. The asymptotic symmetries are then defined as the residual diffeomorphisms compatible with the fall-off conditions. These fall-off conditions make reference to a background structure (the asymptotic Minkowski metric) that is common to every solution within the class considered. This \emph{universal} background structure is the starting point for the second procedure, where the asymptotic symmetries are defined as those boundary diffeomorphisms that preserve the universal structure \cite{Geroch:1977jn,Ashtekar:1981hw,Ashtekar:1981bq}. 
While the first derivation is by far the most common in the literature, the second presents a certain number of advantages, most notably the fact that the symmetry groups can be characterized in a coordinate-independent way, and this is helpful when checking covariance and background-independence of the quantities under consideration,
notably in the context of identifying radiation and associating charges and fluxes to the symmetries.
The equivalence of the two procedures is known for BMS, as well as the gBMS group of \cite{Campiglia:2014yka}, but not for the BMSW group of \cite{Freidel:2021yqe}, for which the universal structure has not been identified in the literature.

Another advantage of the second procedure is that it makes it manifest that the \emph{Bondi condition}, namely time-independence of the induced (`unphysical') metric at $\scri$, is \emph{not} necessary for asymptotic flatness, but just a choice of conformal completion. If it is imposed, $\scri$ is a non-expanding horizon, and more precisely a weakly isolated horizon \cite{Ashtekar:2024mme,Ashtekar:2024bpi,Ashtekar:2024stm}.
If it is not imposed, one obtains a more general description of $\scri$ as an expanding horizon, with the special properties that: $(i)$ its shear and Hajicek 1-form vanish, 
$(ii)$ its inaffinity is proportional to the expansion. 
That is, Bondi time  is not an affine parameter for $\scri$ when the Bondi condition is not imposed.
Working with an expanding $\scri$ can be useful for the relation to spatial infinity \cite{Ashtekar:1978zz,Grant:2021sxk,Ashtekar:2023wfn,Ashtekar:2023zul}, or to have a more compact description of specific solutions such as the Robinson-Trautman metric \cite{Robinson:1960zzb,Barnich:2026wpw}. 
Compactifications satisfying the Bondi conditions are also known as divergence-free \cite{Ashtekar:1978zz,Ashtekar:2014zsa}. Given the identification between the expansion and the inaffinity, and the usefulness of the affinity for the inertial interpretation of asymptotic observers, it seems best to use the term \emph{affine compactifications}, which makes their geometric meaning manifest.

Since the choice of conformal compactification is pure gauge, one would expect that the symmetry groups are the same regardless of whether one chooses the Bondi condition or not. 
This is known to be the case for the BMS group \cite{Barnich:2010eb,Barnich:2016lyg,Grant:2021sxk}, but it has not been explicitly shown for gBMS and BMSW, which have so far been defined and considered 
only assuming the Bondi condition.
The first motivation for this paper is to provide a comprehensive review of the symmetry groups considered at $\scri$, allowing for a generic expanding $\scri$.
In doing so we prove both the equivalence of the two procedures for every group, and the independence from the Bondi condition: Any symmetry group that has been considered at $\scri$ can be equivalently described whether $\scri$ is expanding or not. The only difference is in the explicit coordinate description of the symmetry vector fields, and which can be completely determined just using the relation between expansion and inaffinity at $\scri$. 
This shows in particular that the defining condition of the BMSW group is preserving the tangent vector and the inaffinity of $\scri$, regardless of whether the latter is set to zero or not.
This is also a property of the gBMS group, but there is no need to include it in its definition, because it is automatically implied by preservation of the tangent vector and volume form. Our analysis is based on the anomaly operator \cite{Hopfmuller:2018fni,Chandrasekaran:2020wwn,Freidel:2021cjp,Rignon-Bret:2024gcx}, and offers a systematic way to derive all the groups, exposing a clear hierarchy of boundary conditions, or equivalently universal structures. 
The hierarchy is summarized in Table~\ref{TableGscri}, and the definitions will be given in Sections \ref{SecUS} and \ref{secG}.

\begin{table}[H]
{\small{\renewcommand{\arraystretch}{1.25}
\begin{center}\begin{tabular}{|l|l|l|l|}\hline
$\scri$  & group & boundary conditions& universal structure \\\hline 
& $\Diff(\scri)$ & $\d n_\m=0$ & $\{n_\m\sim\om n_\m\}$ \\
NU & $\Diff(S)\ltimes\Diff(\R)^S$ & $\d n_\m=\d n^\m=0$ & $\{(n_\m,n^\m)\sim(\om n_\m,\om^{-1}n^\m)\}$ \\
BMSW & $(\Diff(S)\ltimes\R^S_W)\ltimes\R^S_T$ & $\d n_\m=\d n^\m=\d k=0$ & $\{(n_\m,n^\m,k)\sim(\om n_\m,\om^{-1}n^\m,\om^{-1}(k+\pounds_n\ln\om))\}$ \\
gBMS & $\Diff(S)\ltimes\R^S_T$ & $\d n_\m=\d n^\m=\d \eps_\scri=0$ & $\{(n_\m,n^\m,\eps_\scri)\sim(\om n_\m,\om^{-1}n^\m,\om^3\eps_\scri)\}$ \\
BMS & $\SL\ltimes\R^S_T$ & $\d n_\m=\d n^\m=\d q_{\m\n}=0$  & $\{(n_\m,n^\m,q_{\m\n})\sim(\om n_\m,\om^{-1}n^\m,\om^2 q_{\m\n})\}$\\\hline
\end{tabular}\end{center}
}}
\caption{\label{TableGscri} \emph{\small{Hierarchy of boundary conditions on $\scri$, their corresponding universal structures and groups. }}}
\end{table}

This initial analysis is purely geometric. To properly talk of any of these boundary groups as \emph{symmetries} as opposed to gauge, one should also check that they are non-degenerate directions of the symplectic 2-form. This can be preliminarily assessed without committing to any choice of boundary condition, whose role is to reduce the allowed boundary transformations, regardless of whether they are considered gauge or not.
In general relativity, the symplectic flow of any diffeomorphism is a surface term that depends at most on the first derivatives of the vector field \cite{Iyer:1994ys}. This suggests that on any hyperbolic space-like
hypersurface intersecting $\scri$, arbitrary vector fields at the cut with arbitrary normal derivatives span non-degenerate directions. 
Furthermore,
 one such hypersurface is only a partial Cauchy slice, with no
complete information on the phase space. Varying the intersection with
$\scri$, or alternatively considering the symplectic 2-form pulled-back
on $\scri$ (or any finite region of it), shows that \emph{any} tangent
vector field is a non-degenerate direction, and has thus the potential
of being a relevant symmetry, if the boundary conditions allowing them are physically justified. 
The difficulty with this conclusion is that some boundary conditions may lead to an ill-defined symplectic structure.
For instance, the standard covariant phase space symplectic 2-form diverges at $\scri$, for any fall-off conditions weaker than the BMS ones.
This is not a problem per se, because it has been shown that it can be `renormalized', in the sense that one can use the freedom to add corner terms to the symplectic 2-form to extract a finite contribution \cite{Compere:2018ylh,Freidel:2021yqe,McNees:2024iyu}. The open question is whether this renormalization can be done in a way that preserves \emph{covariance}.
Namely, the result should associate flows to physical trajectories that are independent of background fields such as choices of conformal compactifications or coordinates.
More specifically, the fluxes and charges should be moment maps realizing the symmetry algebra, in particular, without the field-dependent 2-cocycles that often appear in the literature. The covariance property has  been established a long time ago for the BMS group \cite{Ashtekar:1981bq,Geroch:1977jn,Dray:1984gz}, and only recently \cite{Rignon-Bret:2024gcx} for the extended BMS (eBMS) group of \cite{Barnich:2010eb,Barnich:2010ojg}, that has the same algebra as the BMS group but with singular conformal Killing vectors allowed.  It is an open question whether it is possible to achieve covariance for the larger groups, that unlike BMS and eBMS require the renormalization of the symplectic 2-form. A potential obstruction has been pointed out in \cite{Flanagan:2019vbl}. A way to answer the question is to follow  \cite{Odak:2022ndm,Rignon-Bret:2024wlu}, where we proposed a general procedure, based on a generalization of the Wald-Zoupas prescription for the BMS group \cite{Wald:1999wa}, that can be systematically applied to any boundary, with any boundary conditions. If the procedure can be completed, one is guaranteed to have a covariant realization of the symmetry in the phase space. 

Following this line of thought, the second motivation of this paper is to take a first step in the application of the generalized Wald-Zoupas prescription to gBMS and BMSW. Specifically, we identify a key feature of the gBMS and BMSW groups that hinders the identification of a conformally invariant symplectic potential, and needs to be addressed before a physical prescription for charges and fluxes can be given. 
The problem arises from a combination of the divergences of the symplectic structure, introduced by the relaxed boundary conditions, and the angle dependence of the allowed Weyl rescalings in the symmetry groups. The latter introduce anomalies that depend on the \emph{angular} divergences of the symplectic structure. These are usually overlooked because they do not enter the pull-back of the symplectic potential, which is the only component that is usually renormalized, but it is necessary to treat them as well, and renormalize them in a way that preserves covariance, in order to satisfy the generalized Wald-Zoupas prescription. 
Stated in other terms, conformal invariance requires that all components of the symplectic potential at $\scri$ be finite, and not just the one entering the pull-back. 
While waiting to see if a covariant renormalization of the angular components is possible, we introduce a new symmetry group, with the same parameters as the gBMS group (in particular, smooth Diff(S) super-rotations) but different algebra, for which this difficulty does not arise. We study the boundary conditions and universal structure associated to the new group. For affine compactifications, this group coincides with the subgroup of BMSW of constant dilations, and has the property of preserving round spheres, while allowing the induced metric on $\scri$ to change. For conformal compactifications in which $\scri$ is expanding, the new group is \emph{not} a subgroup of BMSW, the key difference being that it does not preserve the inaffinity, while BMSW does. A simple and appealing universal structure can nonetheless be associated to the new group in \emph{any} compactification, and thus allows us to characterize it covariantly: it is the presence of a preferred normal vector to $\scri$, hence of a preferred frame. This universal structure can be associated to asymptotically flat spacetimes that have late-time boundary conditions selecting a preferred frame, such as the time-translation Killing vector of collapses and coalescences leading to a stationary black hole as final state. For these reasons, we call the new group rest-frame Bondi spheres (RBS).
We also study natural subgroups of the RBS group, and show in particular that it contains the Carroll group of \cite{Duval:2014uva} for round sphere compactifications.
In a companion paper \cite{RBScharges}, we will prove that it is possible to construct a symplectic potential for RBS that satisfies the prescription of \cite{Odak:2022ndm}, and present the associated charges and fluxes. The fluxes are free of field-dependent cocycles, and the charges have a time-independent one, in agreement with the general result of \cite{Rignon-Bret:2024wlu}.

An interesting aspect of the hierarchy of boundary conditions and groups summarized in Table~\ref{TableGscri} is that it can be suggestively put in direct comparison with the finite-distance case, namely a null hypersurface $\cN$ in the physical spacetime. Symmetries for spacetime horizons, and more general null hypersurfaces, have been studied at length (see e.g. \cite{Donnay:2016ejv,Chandrasekaran:2018aop,Adami:2021nnf,Chandrasekaran:2021hxc,Ashtekar:2021wld,Ashtekar:2021kqj,Chandrasekaran:2023vzb,Odak:2023pga,Ciambelli:2023mir}). A covariant classification in terms of a hierarchy of universal structures was studied in \cite{Odak:2023pga}, establishing also the equivalence of the two procedures based on boundary conditions and universal structures. We summarize it in Table~\ref{TableGnull}, where to avoid confusion with the previous Table, we denote $l$ the normal at finite distances. More definitions and acronyms will be explained in Section~\ref{secFinite}.

\begin{table}[H]
{\small{\renewcommand{\arraystretch}{1.3}
\begin{center}\begin{tabular}{|l|l|l|l|}\hline
$\cN$ & \emph{ group} & \emph{boundary conditions} & \emph{universal structure} \\\hline
& $\Diff(\cN)$  & $\d l_\m=0$ & $\{l_\m\sim A l_\m\}$ \\
$\Diff(\cN)_l$ & $\Diff(S)\ltimes\Diff(\R)^S$ & $\d l_\m=\d l^\m=0$ & $\{(l_\m,l^\m)\sim(A l_\m,A l^\m)\}$ \\
CFP & $(\Diff(S)\ltimes\R^S_W)\ltimes\R^S_T$ & $\d l_\m=\d l^\m=\d k=0$ & $\{(l_\m,l^\m,k)\sim(A l_\m,A l^\m,A(k+\pounds_l\ln A))\}$ \\
AKKL & $(\SL\ltimes\R)\ltimes\R^S_T$ & CFP and $\th=\s_{\m\n}=k=0$ & $\{([\os{l}],\os{q}_{\m\n})\sim(\om^{-1}[\os{l}],\om^2\os{q}_{\m\n})\}$\\\hline
\end{tabular}\end{center}
}}
\caption{\label{TableGnull} \emph{\small{Hierarchy of boundary conditions on a physical null hypersurface $\cN$, and their corresponding universal structures and symmetry groups. }}}
\end{table}

At finite distance there is no issue with divergences, and all these diffeomorphisms are non-degenerate directions of the symplectic 2-form pulled back on the null hypersurface. %the symplectic structure, and these groups as symmetries is clear. 
We have the analogue of the NU group, namely the `little group' preserving the null geodesic congruence generated by $l$, and the analogue of the BMSW group, namely the Chandrasekaran-Flanagan-Prabhu (CFP) group \cite{Chandrasekaran:2018aop}, preserving also the inaffinity. 
A similar restriction where the inaffinity is tied to the expansion leads to a field-dependent symmetry group, but has the interesting feature of a purely radiative symplectic structure.
Since the induced metric is dynamical, there are no kinematical groups analogous to the gBMS and BMS groups. Smaller groups only appear if one restricts the dynamical data. A simple example are boundary conditions whose induced metric admits isometries, e.g. spherical or axi-symmetric isolated horizons \cite{Ashtekar:2001is}, and in this case we have a finite-dimensional symmetry group. 
More interesting is when the boundary data describe a non-expanding horizon (NEH) \cite{Ashtekar:2021wld}. In this case there is an infinite-dimensional symmetry group, proposed by Ashtekar-Khera-Kolanowski-Lewandowski (AKKL) \cite{Ashtekar:2021wld,Ashtekar:2021kqj}. 
%We show here that this group can be obtained with a further restriction of the CFP boundary conditions. 
The AKKL group is the direct product of the BMS group with constant dilations. Its action captures one aspect of a gBMS-like group at finite distances, in the sense that it transforms the metric while preserving the area form, however the algebra is different, and in particular, only conformal Killing vectors of the cross-sections are allowed.

The third motivation for this paper is to present a new derivation of the AKKL group as a special restriction of the CFP boundary conditions, and also to explain why the BMSW and CFP boundary conditions give rise to the same groups, in spite of the different properties of $\scri$ and physical null hypersurfaces -- in particular, the different nature of the equivalence classes. The answer lies in the results previously discussed, namely that the expansion of $\scri$ can be directly interpreted as inaffinity, and that the BMSW group is defined for any value of the inaffinity, provided it preserves it. The different nature of the equivalence classes (boosts versus conformal transformations) only shows up in the details of the action of the group.

Finally, we use the canonical identifications of $\scri$ and horizon symmetries possible for the Kerr metric in order to introduce a new first law for arbitrary first order perturbations, which links the Bondi energy and angular momentum at $\scri$ to the \emph{dynamical entropy} recently considered in \cite{Rignon-Bret:2023fjq,Hollands:2024vbe,Visser:2024pwz}. We derive both the passive and the physical-process versions of the new law, which provides a generalization of the results of \cite{Rignon-Bret:2023fjq,Hollands:2024vbe,Visser:2024pwz} to include quantities at $\scri$ as opposed to quantities at spatial infinity. In its physical-process version, the new law can be used in numerical relativity.

We refer the reader to \cite{Geroch:1977jn,Ashtekar:2014zsa,Grant:2021sxk} for more details about the BMS universal structure, and to \cite{Barnich:2010eb,Campiglia:2014yka,Compere:2018ylh,Flanagan:2019vbl,Freidel:2021yqe,Freidel:2024jyf} for the extensions.
Various parts of this paper contain review material, and that is intentional in that we for our purposes we find it useful to give a unified perspective on various results already known. The main new results include the universal structures beyond affine compactifications, the introduction of the RBS group, and the relation between dynamical entropy and Bondi observables. The minor new results include the equivalence of the universal structure versus boundary conditions approach to symmetry groups, the new derivation of the AKKL group, the comment on the radiative symplectic potential at finite distance, 
the coordinate-independent renormalization of the symplectic structure with BMSW boundary conditions.

We use mostly-plus spacetime signature. Greek letters are spacetime indices, and we will sometimes denote scalar products by a dot. 
When needed, lower case latin letters $a,b,...$ are hypersurface indices at $\scri$, and upper case latin letters $A,B,...$ are indices for  2d cross-sections of the hypersurface.
For quantities that are well defined both in spacetime and on $\scri$, such as the induced metric and tangent vector, we will privilege greek indices when spacetime quantities are also involved, and hypersurface indices when only quantities at $\scri$ are involved.
In all cases, $(,)$ denotes symmetrization, $\la,\ra$ trace-free symmetrization, and $[,]$ antisymmetrization. 
An arrow under a $p$-form means pull-back, and $\eqons$ means equality valid on-shell of the field equations. 
We use units $ G=c=1$.

%--------------------------------------------------------------
\section{Asymptotically flat spacetimes at null infinity}  
%--------------------------------------------------------------

In this Section we review some basic facts about future null infinity $\scri^+$, or $\scri$ for short, that will be needed in the rest of the paper. Specifically, that $\scri$ is  a shear-free null hypersurface in the `unphysical' spacetime, with vanishing Hajicek 1-form, and expansion equal to twice its inaffinity.
And that it becomes a non-expanding horizon, and more precisely an extremal weakly isolated horizon \cite{Ashtekar:2024bpi},
if one chooses a completion with a divergence-free conformal frame. This choice is equivalent to assuming the Bondi condition, and implies the two distinct properties that the expansion of $\scri$ vanishes and that Bondi time provides an affine coordinate on $\scri$. The reader already familiar with these facts can skip this Section.

In the literature one can find two different approaches to asymptotically flat spacetimes at null infinity. The Bondi-Sachs approach \cite{Bondi:1960jsa,BMS,Sachs:1962wk,Sachs:1962zza}, based on a bulk gauge fixing and asymptotic expansion of the metric, and the Penrose approach, based on a conformal compactification of the physical spacetime \cite{Penrose:1964ge,Geroch:1977jn,Ashtekar:1978zz,Ashtekar:2014zsa}.
They are to some extent complementary, and it is useful to take advantage of both perspectives in our review.
This will in particular allow us to fix our notation, and to highlight how the inaffinity of $\scri$, or `temperature', is related to the expansion of $\scri$ via the Einstein's equations; how these two quantities are \emph{universal} in asymptotically flat spacetimes, and how they are preserved not only by the standard BMS group but also by the gBMS and BMSW enlargements, regardless of their value. We will use the general description of $\scri$ without imposing the Bondi condition, thus providing a derivation of the symmetry group valid for an expanding $\scri$ and generalizing some of the results in the literature, notably for the BMSW group.

In the Bondi-Sachs approach, we start from a coordinate patch $(u,r,x^A)$, where $A=1,2$ are coordinates on topological 2-spheres, and require that the level sets of $u$ are null, that $r$ is a parameter along the null geodesics on the hypersurfaces of constant $u$, and that $x^A$ are Lie dragged along these null geodesics. This implies that 
\be
g^{uu}=g^{uA}=0 \quad \Leftrightarrow \quad g_{rr}=g_{rA}=0.
\ee
These 3 gauge-fixing conditions can be referred to as partial Bondi gauge (e.g. \cite{DePaoli:2017sar,Geiller:2022vto,Geiller:2024amx}).
We parametrize the partially gauge-fixed metric as
\begin{align}\label{gBondi}
& g_{\mu\nu}= \left(\begin{matrix} -V e^{2\exb}+\g_{AB} V^A V^B & -e^{2\exb} & -\g_{AB}V^B \\ & 0 & 0 \\
&& \g_{AB}\end{matrix}\right), \qquad 
 g^{\mu\nu}= \left(\begin{matrix} 0 & -e^{-2\exb} & 0 \\ &V e^{-2\exb} & -e^{-2\exb}V^A \\
&& \g^{AB}\end{matrix}\right),
\end{align}
with determinant
\be
\sqrt{-g}=e^{2\exb}\sqrt\g.
\ee
We fix the remaining gauge freedom requiring $r$ to be the area radius of the 2-spheres:
\be\label{Bg3}
\p_r(\sqrt{\g}/r^2)=0.
\ee 
This defines the Bondi (aka Bondi-Sachs) coordinates.\footnote{A common alternative is to fix the fourth condition requiring instead $g^{ur}=-1$ which makes $r$ an affine parameter for the null geodesics at constant $u$. This defines the Newman-Unti coordinates. The two radial coordinates differ at two subleading orders, $r_{\sscr NU}=r_{\sscr B}+O(r_{\sscr B}^{-1})$.}

In the original formulation, the condition that the metric be asymptotically flat was imposed requiring that it matches the Minkowski metric at leading order in $r\to\infty$.
This is achieved taking
\begin{align}\label{BSfalloffs}
g_{uu}=-1+O(r^{-1}), \quad g_{ur}=-1+O(r^{-1}), \quad g_{uA}=O(1), \quad g_{AB} = r^2 \os{q}_{AB} +O(r),
\end{align}
where $\os{q}_{AB}$ is the metric of a unit-radius round sphere. The null asymptote at $r\to\infty$ is denoted $\scri$.
One inconvenient feature of this analysis is that the boundary conditions used are manifestly coordinate-dependent, since different metric components scale differently. 
A second one is that it is not clear if these fall-off conditions are general, or can be further relaxed. For instance, the usual coordinate description of the Robinson-Trautman solution \cite{Robinson:1960zzb} violates these conditions. Both shortcomings can be resolved using the second approach, the conformal completion. 
In the conformal completion approach, 
a spacetime $(M,g_{\m\n})$ is defined to be asymptotically flat if there exists a function $\Om(x^\m)$ such that the unphysical spacetime $(\hat M,\hat g_{\m\n})$ has a boundary at $\Om=0$ and $\hat g_{\m\n}:=\Om^2 g_{\m\n}$ is smooth at the boundary. This boundary is $\scri$.
Furthermore, we require that $(i)$ $\p_\m\Om\neq 0$ at $\scri$, $(ii)$ $\scri=\R\times S$ where the cross sections have sphere topology, and $(iii)$ the Einstein's equations are satisfied with matter energy-momentum tensor $T_{\m\n}=O(\Om^2)$.

Condition $(i)$ implies that $n_\m:=\p_\m\Om$ can be used as normal to $\scri$, and $\Om$ as a (`inverse-radial') coordinate in a neighbourhood of the boundary. Condition $(ii)$ is modelled on the global structure of Minkowski's asymptotes, and leads to various results based on the sphere cohomology. 
Condition $(iii)$ implies that $\scri$ is a null hypersurface when the cosmological constant vanishes, and various other restrictions that we will describe below.
Notice that these conditions don't guarantee that $\scri$ is affinely complete as a null hypersurface. A famous example of asymptotically flat metric with incomplete $\scri$ is the $C$-metric \cite{Ashtekar:1981ar}. Completeness must be added as an extra condition, and spaces for which $\scri$ is also complete were called asymptotically Minkowskian in \cite{Ashtekar:2014zsa}.\footnote{\label{footlogs}
Some of these conditions can be relaxed or modified. The sphere topology entering $(ii)$ is changed to planar or cylinder in the study of `super-rotations' of the extended BMS (eBMS) group \cite{Barnich:2010eb,Barnich:2011mi}, other singularities can be allowed to include NUT and dual charges \cite{ashtekar1982nut,Godazgar:2019dkh,Godazgar:2018qpq,Oliveri:2020xls}.  The smoothness assumption can also be relaxed to allow the partial violations of the peeling theorem suggested by post-Minkowskian perturbation theory \cite{Damour:1984rbx,Boschetti:2026ogm}, and this leads to additional logarithmic terms in the Bondi asymptotic expansion that have been studied for instance in \cite{Bieri:2023cyn,Geiller:2024ryw}. We will not explicitly consider these extensions in the rest of the paper. Aspects of our analysis still apply, although which ones depend on the precise modifications considered and requires a dedicated analysis. 
}

To link the two approaches, we start from \eqref{gBondi} and change the radius coordinate for the inverse-radius $\Om=1/r$. Then, we define a new manifold $\hat M$ given by the original spacetime $M$ with the points at $\Om=0$ added. Finally, we define the conformally rescaled (aka `unphysical') metric $\hat g_{\m\n}:=\Om^2 g_{\m\n}$. 
The pair $(\hat M, \hat g_{\m\n})$ is the conformal completion of the physical spacetime, and $\scri$ denotes its boundary at $\Om=0$.
Using $\Om$ as a coordinate, we have
\begin{align}\label{gOmcoord}
& \hat g_{\mu\nu}= \left(\begin{matrix} -V \Om^2 e^{2\exb}+ \hat q_{AB} V^A V^B & e^{2\exb} & -\hat q_{AB}V^B \\ & 0 & 0 \\
&& \hat q_{AB}\end{matrix}\right), \quad
& \hat g^{\mu\nu}= \left(\begin{matrix} 0 & e^{-2\exb} & 0 \\ &\Om^2V e^{-2\exb} & e^{-2\exb}V^A \\
&& \hat q^{AB}\end{matrix}\right).
\end{align}
Requiring the unphysical metric to be smooth at $\scri$ implies that
\begin{subequations}\label{falloffs}\begin{align}
& V=\Om^{-2}V^{\sscr (-2)} + \Om^{-1}V^{\sscr (-1)} + V^{\sscr (0)} +\Om V^{\sscr (1)}+O(\Om^2), \\
& \exb= {\exb}^{\sscr (0)}+\Om \exb^{\sscr (1)} + \Om^2 \exb^{\sscr (2)}+O(\Om^3), \\
& V^A = {V}^{{\sscr (0)}A} +\Om V^{{\sscr (1)}A}+\Om^2 V^{{\sscr (2)}A}+O(\Om^3), \\
& \hat q_{AB} = q_{AB} +\Om C_{AB} + \Om^2D_{AB}+O(\Om^3),
\end{align}\end{subequations}
where $q_{AB}$ is now completely arbitrary. 
The bulk gauge determinant condition \eqref{Bg3} imposes
\be
q^{AB}C_{AB}=0, \qquad D_{AB}=\f14q_{AB}C_{CD}C^{CD},
\ee
(while $D_{\la AB\ra}=0$ follows from smoothness) and similar relations on the lower orders of the expansion. 
The leading coefficients ${\exb}^{\sscr (0)}$ and $V^{\sscr (0)}{}^A $ depend on the coordinates we use on $\scri$, and are related to the normal to $\scri$ via
\be\label{natscri}
\nG^\m:=\hat g^{\m\n}\nG_\n = e^{-2\exb}(1,\Om^2V,V^A)=e^{-2\exb^{\sscr (0)}}(1,0,V^{{\sscr (0)}A})+O(\Om).
\ee
We can always choose them such that 
${\exb}^{\sscr (0)}=V^{\sscr (0)}{}^A =0$, so to have 
\begin{align}\label{gScri}
& d\hat s^2 \eqonS 2dud\Om+q_{AB}dx^Adx^B, \qquad n\eqonS\p_u.
\end{align}
The first equation shows explicitly that $\scri$ is a flat null hypersurface, and the second that the Bondi coordinates induce special coordinates on $\scri$ in which the null geodesic generator is simply $\p_u$, the equivalent of a `temporal gauge' for the $u$ foliation of $\scri$.
Then, the asymptotic Einstein's equations with $\L=0$ give (see e.g. \cite{Barnich:2010eb,Geiller:2024amx,McNees:2024iyu})
\begin{align}\label{AEE1}
& V^{\sscr (-2)} \eqons 0, \qquad V^{\sscr (-1)} \eqons \p_u\ln\sqrt q,\qquad 
 V^{\sscr (0)} \eqons \f\cR2, \qquad \dot q_{AB}\eqons q_{AB} \p_u\ln\sqrt q,
 \\ & {\exb}^{\sscr (1)}\eqons 0, \qquad {\exb}^{\sscr (2)}\eqons\bb:= -\f1{32}C_{AB}C^{AB}, \qquad V^{\sscr (1)}{}^A \eqons 0, \qquad 
 U^A := V^{\sscr (2)}{}^A \eqons -\f12\Dd^BC_{AB},\label{AEE2}
\end{align}
where $\Dd_A$ is the covariant derivative of $q_{AB}$, and $\cR$ its curvature. Notice from \eqref{gScri} that the induced metric $q_{AB}$ determines the frame of the inertial observers at $\scri$. Accordingly, we will refer to it as the conformal frame.
If the conformal frame is time-independent, $\dot q_{AB}=0$, we say that the asymptotic expansion satisfies the \emph{Bondi condition}. If furthermore it is a round sphere, we say that it is in a \emph{Bondi frame}. In the latter case, $q_{AB}=\os{q}_{AB}$ and $\cR(\os{q})=2$, and we are back to \eqref{BSfalloffs}.

The conformal picture allows us to have all components reach the flat metric at the same order in $\Om$, as in \eqref{gScri}, and to use smoothness (or partial smoothness as described in footnote~\ref{footlogs}) as a precise criterion to identify general fall-off conditions. 
Reverting to $r$ as a coordinate, we find
\begin{align}\label{BSfalloffs1}
g_{uu}\eqons -\p_u\ln\sqrt{q}\, r - \f{\cR}2+O(r^{-1}), \quad g_{ur}\eqons-1+O(r^{-1}), \quad g_{uA}\eqons O(1), \quad g_{AB} = r^2 q_{AB} +O(r).
\end{align}
These are the most general fall-off authorised by the smoothness assumption.
We thus learn that any metric in Bondi gauge that admits a choice of conformal factor that puts it in the form \eqref{gOmcoord} with fall-offs  \eqref{BSfalloffs1}, 
is in fact asymptotically flat at null infinity,
since it satisfies the broader definition given in \cite{Penrose:1964ge,Geroch:1977jn,Ashtekar:2014zsa}. This generalizes the original fall-offs \eqref{BSfalloffs}, and shows  in particular that the Robinson-Trautman is indeed asymptotically flat, satisfying  \eqref{BSfalloffs1} with a specific time-dependent frame. 
It is then possible to perform a conformal transformation to put the metric in Bondi form with a Bondi frame. This is guaranteed by the construction just described, and it is explicitly studied in \cite{Barnich:2026wpw}.

There is an important caveat when using Bondi coordinates without the Bondi condition: the Bondi time $u$ is no longer an affine parametrization of the null geodesics, and the metric $q$ is no longer a round sphere. 
In this sense, only the original Bondi coordinates, with fall-offs \eqref{BSfalloffs}, are associated to asymptotic inertial observers.
Furthermore, when $u$ is not affine, it is not guaranteed that $u\in\R$ covers the whole of $\scri$. A simple example is constant inaffinity, which introduces a bifurcation surface on $\scri$ and the necessity of two independent $u$ patches. We will come back to this below.
For these reasons, it may be better to refer to the coordinates with fall-offs \eqref{BSfalloffs1} as generalized, or inaffine, Bondi coordinates. We will however refrain from this additional specification, and specify instead whether the coordinates used satisfy the Bondi condition or not.

The discussion about the frames can also be done from the perspective of the conformal factor.
The scalar field $\Om$ is a background structure with no physical meaning, and plays a 
double role: it places the location of the boundary $\scri$, but also determines the conformally rescaled metric, and through it, the asymptotic frame \eqref{gScri}. Hence one can refer to $\Om$  as a choice of conformal frame. Now, for any given asymptotically flat spacetime, there is an infinite freedom in choosing the conformal frame: given one, any other $\Om'=\om\Om$ with $\om$ nowhere vanishing on $\scri$ is an equally valid choice. Since $\Om$ can be used as an (inverse-radial) coordinate, the change of compactification can be generated as a (radial) diffeomorphism, and the different choices of $q_{AB}$ (whether time-dependent, time-independent or simply round), can be understood as different choices of conformal factors. The $\om$ freedom
can be exploited to always restrict attention to so-called \emph{divergence-free frames}, namely to set $\hat g^{\m\n}\hat{\nabla}_\m \nG_\n\eqonS 0$.
This is on-shell equivalent to the Bondi condition $\dot q_{AB} \eqonS 0$, as should already be clear from the form of \eqref{gOmcoord} and the first of \eqref{AEE1}, and will be made manifest below. 
The residual freedom in choosing divergence-free frames is limited to time-independent conformal transformations, 
namely 
\be\label{Lnom}
\pounds_\nG\om=0. 
\ee
Finally, since every 2d metric is conformally equivalent to a round sphere of unit radius, it is further possible to choose $\om$ such that $q_{AB}=\os{q}_{AB}$, thus working with Bondi frames. The residual freedom in choosing Bondi frames is limited to conformal isometries of a round sphere, namely Lorentz boosts
\be
\om(\theta, \phi)= \frac{1}{\gamma(1 - \mathbf{v} \cdot \mathbf{n})}, \qquad \mathbf{n} = (\sin{\theta} \cos{\phi}, \sin{\theta} \sin{\phi}, \cos{\theta})
\ee
where $\gamma = \frac{1}{\sqrt{1 - \mathbf{v}^2}}$ is the usual time dilation factor and $\mathbf{v}$ is the direction and speed attached to the boost transformation.

To emphasize the geometric aspects, we will refer to divergence-free compactifications, or equivalently asymptotics satisfying the Bondi condition, as \emph{affine compactifications}.

The conformal picture is also useful to understand the geometry of null infinity, which is strongly constrained by the Einstein's equations, and to derive the lowest orders of \eqref{AEE1} in a short and elegant way without any reference to bulk coordinates, as we now review following \cite{Geroch:1977jn,Ashtekar:2014zsa}.

%--------------------------------------------------------------
\subsection{The geometry of null infinity}
%--------------------------------------------------------------

In the conformal completion, $\scri$ is a proper hypersurface, and we can take as its normal
\be\label{nG}
\nG:=d\Om.
\ee
We raise indices with the unphysical metric, and denote $n^\m=\hat g^{\m\n}n_\n$.
Using conformal transformations, the Einstein equations for $\hat g_{\m\n}$ can be written as
\be
\hat S_{\m \n} := \hat{R}_{\m \n} - \frac{1}{6} \hat{g}_{\m \n} \hat{R} 
\eqons - 2 \Omega^{-1} \hat{\nabla}_\m \nG_\n + \Omega^{-2} \nG^2 \hat{g}_{\m \n} +O(\Om^2),
\label{EE}
\ee
where $\hat \na_\m$ is the covariant derivative of $\hat g_{\m\n}$, $\hat S_{\m\n}$ its Schouten tensor, and we assumed that $T_{\m\n}=O(\Om^{2})$.
Smoothness of $\scri$ requires
\be\label{divn}
\nG^2\eqonS 0, \qquad \hat{\nabla}_{\la \m} \nG_{\n\ra}\eqonS 0.
\ee 
This means that $n$ is null at $\scri$, and shear-free.
Since it is null and hypersurface orthogonal, it is also tangent to $\scri$ and geodetic: $\nG^\m\hat \na_\m \nG^\n \eqonS k\nG^\n$. The inaffinity $k$ is however not necessarily zero, and it is related to the first order extension of the norm, $k\eqonS \Om^{-1}\nG^2$, since $n$ is the gradient of a scalar. This allows one to derive an equation for the expansion $\th$ of $\scri$ from the trace of \eqref{EE}:
\be\label{divntr}
\hat{\nabla}_\m \nG^\m = \pounds_\nG\ln\sqrt{-\hat g} \eqonS \th+2 k \eqons 2\th.
\ee 
We could add subscripts $k_\scri=k$ and $\th_\scri=\th$ to specify that these are the inaffinity and expansion of $\scri$ itself, but we refrain from doing so to keep the notation light, since these will be the only such quantities considered in most of the paper. 
The relations
\be\label{2kth}
2k\eqonS\th\eqonS \f{2 \nG^2}\Om 
\ee
play an important role, and show that choosing a conformal factor that makes $n$ null at first order implies that $\scri$ is not expanding, and that the Bondi coordinate $u$ is affine. 
We remark the role played by the Einstein's equations in relating a quantity which is intrinsic to $\scri$ such as the expansion, to an extrinsic quantity such as the inaffinity, which depends on the first-order extension of the metric off of $\scri$. The proportionality between $k$ and $\th$ in any conformal frame may look surprising at first sight, but notice that under a conformal transformation\footnote{When computing the conformal transformation of the inaffinity, it is convenient to start from $n^\m\na_\m n_\n$ (instead of $n^\m\na_\m n^\n$), so that the conformal shift of the connection vanishes. Also, recall that since indices are raised with the unphysical metric, $n^\m\to\om^{-1}n^\m$.}
\be\label{komconf}
\Om'=\om\Om, \qquad n'=\om n+\Om d\om, \qquad k'=\om^{-1}(k+\pounds_n\ln\om), \qquad \th'=\om^{-1}(\th+2\pounds_n\ln\om).
\ee
To connect the on-shell results \eqref{divn} and \eqref{2kth} with the ones obtained in the Bondi parametrization \eqref{falloffs}, it suffices to use \eqref{natscri}. The lowest orders of \eqref{AEE1} then follow directly from \eqref{EE} and \eqref{divn}.
We also remark that the purely gauge nature of $\th$ is also consistent with the fact that the Raychaudhuri equation at $\scri$ is trivially satisfied for any conformal factor, thanks to \eqref{2kth} and to $\hat R_{uu}=-\dot\th$.

Since $\scri$ is null, it is ruled by the integral curves of $n^\m$, and the pull-back of $\hat g_{\m\n}$ on $\scri$ 
is a degenerate metric with null eigenvector $n^\m$:
\be\label{defq}
q_{\m\n}:\eqonS \pbi{\hat g_{\m\n}}, \qquad q_{\m\n}n^\n=0, \qquad \pounds_\nG q_{\m\n} \eqons \th q_{\m\n}.
\ee
The conformal time dependence of the induced metric follows from the on-shell shear-free condition \eqref{divn}.
We can define a volume form $\eps_\scri$ on $\scri$ starting from the conformal spacetime volume form $\hat\eps$, first writing
$\hat\eps= -n\w \eps_n$, which defines $\eps_n$ as an equivalence class of 3-forms up to terms proportional to $n$, and then taking the pull-back at $\scri$,
\be\label{epsscri}
\eps_\scri :\eqonS \pbi{\eps_n} = \sqrt{-\hat g}\big|_{\scri}\, d^3x.
\ee
From this we obtain also the space-like area 2-form,
\be\label{epsS}
\eps_S=i_n\eps_\scri, \qquad i_n \eps_S=0, \qquad d\eps_S =\th\eps_\scri.
\ee

To further discuss the geometry of $\scri$, it is convenient to introduce an auxiliary null form $l_\m$, defined by $l^2\eqonS0$ and $l\cdot n\eqonS-1$.
This allows us to introduce a 2d space-like projector $\g_{\m\n}\eqonS\hat g_{\m\n}+2l_{(\m}n_{\n)}=2m_{(\m}\bar m_{\n)}$. The basis $(l,n,m,\bar m)$ provides a Newman-Penrose (NP) tetrad at $\scri$. We stress that this is a null tetrad \emph{only} at $\scri$, since  $n$ is not null outside of $\scri$, not even at first order if we don't impose the Bondi condition. It should also be remarked that this is a Newman-Penrose tetrad for the unphysical spacetime, but we refrain from hatting it to keep the notation light. 
The auxiliary vector can be used to decompose the Weingarten map of $\scri$ as follows,
\be\label{defW}
W_\m{}^\n :=\hat\na_{\pbi\m} \nG^\n = -(\eta_\m+k l_\m)n^\n +\g^{\n\r}(\s^{\sscr\scri}_{\m\r}+\f\th2 \g_{\m\r}),
\ee
where the new quantity appearing is 
\be
\eta_\m:=\g_\m^\n l_\r\na_\n \nG^\r,
\ee
and it is often referred to as twist, or as Hajicek 1-form.
On-shell of the  Einstein's equations \eqref{EE}, we have
\be
W_\m{}^\n \eqons \f12 \th \d_{\pbi{\m}}^\n+O(\Om).
\ee
Hence not only the shear $\s^{\sscr\scri}_{\m\n}$ vanishes as previously shown, but also the Hajicek 1-form of $\scri$.

Summarizing, the Einstein's equations imply that $\scri$ is a null hypersurface in the conformally compactified spacetime, with vanishing shear and Hajicek 1-form. 
This is true for any choice of conformal factor.
It is furthermore non-expanding iff the conformal factor is divergence-free, which thanks to \eqref{divn} can be equivalently stated as choosing an extension that is null also at first order, or as assuming the Bondi condition.
Smoothness and topology further guarantee the peeling property of the Weyl tensor, hence the Riemann tensor of the asymptotically flat spacetime vanishes in the limit to $\scri$.

The auxiliary 1-form can be used to describe the asymptotic shear transverse to $\scri$, which carries information about the gravitational radiation. 
To do so 
it is necessary to fix the arbitrariness in the choice of $l$.
For instance in Bondi coordinates we can choose
\be\label{ldu}
l_\m \eqonS -\p_\m u, \qquad  l\eqonS -\p_\Om, 
\ee
raising indices with the unphysical metric. 
We then have
\be\label{liel}
\f12 \pounds_l \g_{\m\n} = \g^\r_\m \g^\s_\n\hat \na_\r l_\s = -\f12\d^A_\m\d^B_\n( C_{AB}+\f12q_{AB}C)+O(\Om).
\ee
Here $C:=q^{AB}C_{AB}$ is the expansion of $l$ evaluated at $\scri$, and we refer to it as the transverse expansion of $\scri$. While the expansion of $\scri$ is controlled by changing the conformal factor at $\scri$, the transverse expansion is controlled by the second-order extension of the conformal factor. It can always be set to zero using the freedom to change the conformal factor at second order via $\om^{\sscr (2)}$, without changing the frame and whether it is divergence-free or not. We will do so in the following, consistently with Bondi and Newman-Unti coordinate gauges, which indeed have a traceless $C_{AB}$. 
With $C=0$, \eqref{liel} is the asymptotic shear along the $u$ foliation intersecting $\scri$, 
\be
\s_{\m\n} = \g^\r_{\la\m} \g^\s_{\n\ra}\hat \na_\r l_\s = -\f12 C_{AB}\d^A_\m\d^B_\n+O(\Om).
\ee
It follows that $C_{AB}$ is the shear of (the foliation associated with) $2du$, while $\s_{AB}$ is the shear of $-du$.

More in general, one could take any null $l$ such that $\nG\cdot l\eqonS -1$, and for each such choice there is an associated asymptotic shear. The freedom of changing $l$ is an internal transformation of the NP tetrad known as class-II transformation.
The pull-back of the chosen 1-form $l$ to $\scri$ provides a horizontal direction in the fiber bundle structure of the null hypersurface.
Within the class-II freedom, the special choice \eqref{ldu} is hyper-surface orthogonal and Lie dragged by $\nG$ at $\scri$, and unique for each Bondi coordinate system fixed. The subset of hyper-surface orthogonal and Lie dragged auxiliary 1-forms is spanned by the super-translation freedom of maps $l\to l'=-du'$ where
\be
u'=u+T, \qquad \p_u T=0.
\ee
Notice that by consequence of a vanishing Hajicek, the non-Lie dragging of $l$ coincides with the NP coefficient $\t$ for the unphysical tetrad, 
\be
-\t\bar m_\m+cc=\t_\m:=\g_\m^\r\nG^\n\hat\na_\n l_\r =\g_\m^\n \pounds_n l_\n.
\ee
Since hypersurface-orthogonality of $l$ is controlled by the NP coefficient $\im(\rho)$, we conclude that setting $\im(\rho)=\t=0$ for the unphysical spin coefficients identifies a unique asymptotic shear up to super-translations. Fixing a Bondi coordinate system and adapting $l$ to it, removes the remaining freedom. 

The auxiliary 1-form $l$ allows us also to parameterize an arbitrary tangent vector as
\be\label{xiparam}
\xi = f n + Y, \qquad l_\m Y^\m=0,
\ee
without explicit reference to a coordinate system. Picking a Bondi coordinate system and choosing $l=-du$ as in \eqref{ldu}, we have 
$f=\xi^u$, $Y^0=0$ and $Y^A=\xi^A$.
With this parametrization,
\be\label{LieVol}
\pounds_\xi \eps_\scri = \p_a(\xi^a\sqrt q)d^3x = (\pounds_n f+\th f+\Dd Y)\eps_\scri = (D_\m-\t_\m+k l_\m)\xi^\m\eps_\scri,
\ee
where in the last equality $D_\m$ is the rigging derivative, to be introduced next. From now on, we will assume Lie dragging of the auxiliary one-form.
We also remark that if $\pounds_n Y=0$, then \eqref{2kth} implies
\be\label{Yk}
\pounds_Y k\eqons \f12\pounds_n\Dd Y.
\ee

An important difference between a general expanding $\scri$ and a non-expanding one is the connection description of the radiative degrees of freedom.
It is in fact a well-known property of null hypersurfaces that the pull-back of the ambient connection does not define a hypersurface connection, unless the shear and the expansion of the hypersurface vanish. Therefore only for divergence-free completion it is possible to have a unique, canonical connection on $\scri$. And as can be seen from \eqref{liel}, the connection defined by the pull-back of the ambient conformal connection carries the radiative degrees of freedom, namely the shear.
More precisely, without having to rely on gauge choices such as $C=0$, it is the equivalence class of connections satisfying \eqref{liel} up to trace that carries the shear, and this is the remarkable Ashtekar description of the radiative phase space in terms of connections \cite{Ashtekar:1981hw}, see also \cite{Ashtekar:2024bpi,Ashtekar:2024stm}.
If $\scri$ is described as an expanding horizon, the ambient connection depends on the shear but also on the expansion,
\begin{align}\label{hatGamma}
\hat \G^u_{uu}\eqonS \f\th2, \qquad \hat \G^u_{uA}\eqonS 0, \qquad \hat \G^u_{AB}\eqonS -\f12C_{AB},
\qquad \hat\G^A_{uu}\eqonS0, \qquad \hat\G^A_{uB}\eqonS \f\th2\d^A_B, \qquad \hat\G^A_{BC}\eqonS\g^A_{BC}.
\end{align}
While this is not a valid connection on the hypersurface, it can be used to define a rigging-dependent connection (also called Carrollian connection in recent literature), via
\be
D_\m v^\n = \Pi_\m{}^\r\Pi_\s{}^\n \hat\na_\r v^\s, \qquad D_\m v_\n = \Pi_\m{}^\r\Pi_\n{}^\s \hat\na_\r v_\s, \qquad \Pi_\m{}^\n=\d_\m^\n+n_\m l^\n.
\ee
Because of the extra gauge dependence ($\th$ and rigging), describing the radiative degrees of freedom with the rigging connection is less straightforward.
See also \cite{Herfray:2021qmp,Fiorucci:2025twa} for other perspectives on the connection description of $\scri$.

%--------------------------------------------------------------
\subsection{Conformal transformation to affine coordinates}\label{SecAffine}
%--------------------------------------------------------------

The bulk Bondi coordinates endow $\scri$ with a special coordinate system in which \eqref{gScri} holds.
The system can be understood as a `temporal gauge' for the $2+1$ foliation of $\scri$ by the level sets of $u$, in the sense that the normal vector to this foliation is $\p_u$.
The Bondi time $u$ is however \emph{not} an affine parameter for the null geodesics on $\scri$, in general, but only if the Bondi condition holds and $\scri$ is a non-expanding horizon. Otherwise, we have $\th\eqons 2k\neq 0$. 
When Bondi time is not an affine parameter, it is always possible to introduce an auxiliary affine parameter, which will differ from Bondi time by a conformal rescaling. Let us discuss this procedure in detail, because it will be useful in the following.

Suppose that we are given a description of $\scri$ in a generic frame, with $k\neq 0$, so $\pounds_n q\neq 0$, and $u$ is not affine. In this case we can always introduce an affine coordinate $\l$ in two steps. First, we do a conformal transformation with
\be\label{ktoom}
k = \pounds_n\ln\om, \qquad 
\om=\om_0\exp\int kdu,
 \ee
so that 
\be\label{qaffine}
\os{q}_{ab} = \om^{-2}q_{ab}, \qquad \os{n}^a=\om n^a, \qquad  \os{k}=0
 \ee
 is a non-expanding frame. The integration constant in  \eqref{ktoom} can be fixed by  requiring the rescaled metric to match the original at a reference cross section, e.g. $u=0$ and then $\om_0=1$.
Second, we change coordinates to adapt them to the new foliation, by introducing an affine parameter $\l$,
so that
\begin{align}\label{uaffine}
& \p_{\l} :=\os  n =\om n = \om\p_u, \qquad \f{\p u}{\p \l}=\om.
\end{align}
 The differential equation \eqref{uaffine} can be integrated along each null geodetic to find the relation between the affine parameter and the original Bondi time,
\be\label{utoaff}
\l = \l_0 + \int_{u_0}^udu' e^{-\int_{0}^{u'}kdu''}.
\ee
Notice that depending on $k$, the full domain $u\in\R$ \emph{may not cover} $\l\in\R$: if this happens, even assuming affine completeness of $\scri$, the generalized Bondi coordinates without Bondi condition do not cover the whole of $\scri$, but only part of it.

Under the coordinate  transformation $x^a=(u,x^A)\to x'{}^a=(\l(x^a),x^A)$, we have
\be\label{p'}
\p_u=\om^{-1}\p_\l, \qquad \p_A=\p'_A+\p_A\l\, \p_\l, \qquad \p'_A=\p_A+\p'_Au\, \p_u,
\ee
where $\p'_A=\p_A\big|_\l$, and $\p'_Au=-\om\p_A\l$.
Consider then an arbitrary vector field, parametrized as in \eqref{xiparam} with $l=-du$
 in Bondi coordinates and general $k$. Changing to affine coordinates we find
\be\label{xitoaff}
\xi = f\p_u +Y^A\p_A = f_\circ \p_\l +Y_\circ^A\p_A',
\ee
where
\be\label{fcirc}
f_\circ=\om^{-1}f+Y^A\p_A\l, \qquad Y_\circ^A=Y^A,\qquad f=\om (f_\circ - Y[\l]),
\ee
and $\os l=-d\l=-\om^{-1} du-\p_A\l\, dx^A$.\footnote{This can be understood as a class III transformation to preserve $\os l\cdot \os n=-1$, followed by a class II to preserve Lie dragging with respect to the new normal $\os n$.}
This map between the adapted coordinate description of expanding and non-expanding frames will be useful in the following.

%--------------------------------------------------------------
\subsection{Null infinity as an inverted Rindler horizon}\label{secRindler}
%--------------------------------------------------------------

A notable case of conformal compactification with  $\scri$ an expanding horizon is constant $k$, which can be understood as describing asymptotic flatness from the perspective of Rindler observers, as opposed to inertial ones. As we now show, we can use two $u$ patches with the same constant $|k|$ but opposite signs, to endow $\scri$ with the structure of an inverted flat null cone, expanding near $i^0$ and contracting near $i^+$, and with a bifurcation surface at the finite boundary of each $u$ patch. 

A frame with constant non-zero $k$ and Bondi time $u$ can be mapped to an affine frame choosing in \eqref{ktoom} the conformal factor
\be
\om =e^{k u}.
\ee
With this choice, $d\l=e^{-ku}du$,
and we can use an affine reparametrization of $\l$ to write 
\be
n=\p_u=-k\l\p_\l = \om^{-1}\os n.
\ee
This vector field has  constant inaffinity $k$ and by \eqref{divntr}, $\th\eqons 2k$ is also constant. Compare this situation with an outgoing null cone in Minkowski, with $\l$ its affine parameter: $\p_\l$ has $k=0$ and $\th=2/\l$, whereas the vector $k\l\p_\l$ has exactly the property $\th=2k$.
This shows that in this compactification, $\scri$ is described by a flat null cone, and that the generalized Bondi coordinates behave like a Rindler time.
A non-trivial difference is the sign inversion in the affinity, with a past-pointing vector having positive inaffinity, contrary to the standard Rindler example. This is caused by the conformal transformation occurring at $\scri$, which changes the sign of the log shift in affinity.\footnote{See \eqref{uscN} and \eqref{usI2} below for a direct comparison making this relative sign difference manifest.}

The Rindler $u$ coordinate however does not cover the whole of $\scri$. To see that, we integrate the coordinate transformation, 
\be\label{ltou}
\l = \l_0+\int_{u_0}^udu' e^{-ku'} =\l_0 -\f{e^{-ku}}k\left(1-e^{k(u-u_0)}\right).
\ee
Since $\l$ is affine and we are assuming $\scri$ to be complete, $\l\in\R$ covers the whole of $\scri$. Conversely, Rindler Bondi time $u$ covers only a region starting at $i^0$ for positive $k$, and at $i^+$ for negative $k$. 
With a suitable choice of integration constants, we can cover the whole of $\scri$ with two patches of constant $|k|$ and opposite sign, so that 
$\l\in(-\infty,0)$ for $u\in\R$ in the first patch, with positive $k$, and $\l\in(0,\infty)$ for $u\in\R$ in the second patch, with negative $k$.
Notice again a sign inversion, with the affine parameter $\l$ semi-complete at \emph{minus} infinity for \emph{positive} $k$, opposite to the analogue relation between affine time and Rindler time in Minkowski. It is caused as before by the conformal transformation involved.

We conclude that choosing constant $k$ endows $\scri$ with the structure of a flat light cone, but it does not cover the whole of $\scri$. 
It is possible to cover the whole of $\scri$ using two patches, each with the same constant $|k|$ and opposite in sign. 
Combining these two patches, we arrive at a picture of $\scri$ as an inverted Rindler horizon, with 
the vertex of the null cone a bifurcation surface at the finite boundary of each $u$ patch.\footnote{If $\scri$ is complete, there are no caustics, like for the Rindler horizon and unlike for a flat light cone. Our analogy is based on this property as well as the behaviour of $k$ in the two cases, rather than on the expansion, which vanishes for a Rindler horizon.}

%--------------------------------------------------------------
\section{Universal structures at null infinity}\label{SecUS}
%--------------------------------------------------------------

In this section we discuss different universal structures that have been associated with null infinity. This will be useful to understand the hierarchy of different symmetry groups, their coordinate-independent description, and their applicability to expanding frames.

\subsection{Universal structure of asymptotically flat metrics}

The Einstein's equations impose that the induced metric on $\scri$ is degenerate and shear-free. It follows that it is the (possibly time-dependent) lift of a 2d space-like metric. But every 2d metric is conformally equivalent to a unit round sphere metric. We conclude that the equivalence class of induced metrics up to conformal transformations is the same for every asymptotically flat metric. 
It follows that also the null eigenvector is the same, up to rescaling. However, since we have fixed once and for all $\nG=d\Om$, its rescaling can only come from changes of the conformal factor itself, with no additional freedom. Therefore asymptotically flat spacetimes share the equivalence class 
\be\label{uBMSintr}
(q_{\m\n},n^\m)\sim(\om^2 q_{\m\n}, \om^{-1}n^\m).
\ee
This equivalence class is the \emph{intrinsic universal structure} of asymptotically flat metrics at $\scri$. Stated otherwise, every asymptotically flat metric induces the same pair $(q_{\m\n},n^\m)$ up to conformal transformations and changes of coordinates. 
The full universal structure contains also the conformal factor $\Om$, which provides an embedding of $\scri$ in $\hat M$ via the identification
$n=d\Om$. 
We can make this explicit by defining the universal structure as
\be\label{uBMSec}
{\mathfrak u}^{\sscr BMS}:=\{(q_{\m\n},n^\m; n_\m)\sim( \om^2 q_{\m\n}, \om^{-1}n^\m; \om n_\m\}.
\ee
Because both $n^\m$ and $n_\m=n^\n \hat g_{\m\n}$ are universal, all four `longitudinal' components $n^\n \hat g_{\m\n}$ are universal. This includes one  \emph{extrinsic} component of the metric: the one with the index $\m$ not pulled-back, namely $n^\n \hat g_{\n\Om}$ in the adapted coordinate system. It follows from this and $n^2\eqonS 0$ that the determinant ${\hat g}:=\det \hat g_{\m\n}$ is also universal. As a consequence, also the volume form \eqref{epsscri}, the 
divergence \eqref{divn}, the inaffinity and the expansion, are all universal, since all these quantities are uniquely determined by $\hat g$ and $n$ at $\scri$.
We conclude that the full universal structure includes not only 
the equivalence class \eqref{uBMSec}, but also
\be\label{uBMSecextra}
(n^\m\hat g_{\m\n},k)\sim\big(\om n^\m\hat g_{\m\n}, \om^{-1}(k + \pounds_n \ln\om)\big),
\ee
where we used \eqref{komconf}.

The universality of \eqref{uBMSecextra} for asymptotically flat metrics is often left implicit in reviews, since as we have seen it is implied by \eqref{uBMSec}.
It is however important for us to state it explicitly, in order to facilitate the comparison with the smaller universal structures considered below.  In particular, \eqref{uBMSecextra} is an extrinsic part of the universal structure, in the sense that it refers to the 
components $n^\m \hat g_{\Om \mu}$ and $\p_\Om (n^\m n^\n\hat g_{\m\n})$ which are extrinsic.
We also stress  that the universality of the divergence \eqref{divntr} is true \emph{independently} of its value, in particular of whether we require it or not to vanish.
In other words, \eqref{Lnom} is \emph{not} part of the universal structure, but rather a choice that can always be made to select representatives of the universal structure.
This is consistent with the statement made earlier that we can always choose the Bondi condition without loss of generality.

The universal structure \eqref{uBMSec} involves seven out of the ten components of the conformal metric $\hat g_{\m\n}$ at $\scri$. 
The components left out from the discussion are the remaining  three in $\hat g_{\Om \m}$. These also transform like $\hat g_{\Om\m}\sim \om^2\hat g_{\Om\m}$ under a change of conformal factor, and furthermore can always be set to zero with a coordinate transformation (on the choice of first-order extension of the $\scri$ coordinates, we will see an explicit example shortly). 
Therefore they are also universal, namely the same for every asymptotically flat metric up to conformal and coordinate transformations.
This means that we can  add $\hat g_{\Om\m}\sim \om^2\hat g_{\Om\m}$ to \eqref{uBMSec}, and write the full universal structure as 
\be\label{uBMSec'}
{\mathfrak u}^{\sscr BMS{}'}:=\{(\hat g_{\m\n},n^\m)\sim(\om^2 \hat g_{\m\n}, \om^{-1}n^\m)\}.
\ee

It should be clear that the universal structure is a property that follows from the definition of asymptotic flatness, and it is completely independent of any use of bulk coordinates and gauge fixing, which are on the other hand heavily used in the Bondi-Sachs approach.
Let us nonetheless refer to it as `BMS universal structure', as opposed to `asymptotic flatness universal structure', to distinguish it from some `smaller' universal structures that have appeared in the literature in reference to the larger symmetry groups gBMS, BMSW and NU, and which we review next.
As far as we understand, these do not refer to weakening the notion of asymptotic flatness, which remains untouched.
Rather, it is the identification of the asymptotic metric 
up to coordinate transformations, that is weakened; so that metrics inducing the same boundary structure but in different coordinate systems can be treated as different points in the phase space. 
How many diffeomorphisms can be added in this way 
depends on how much we weaken the universal structure, or the boundary conditions. The weaker the universal structure, the larger the symmetry group.

Treating metrics that are distinguished by diffeomorphisms as distinct points in phase space may be questionable. There are however various reasons that motivate these investigations. One is the desire of extending to sub-leading terms \cite{Campiglia:2014yka,Campiglia:2015yka} Strominger's `IR triangle' result relating soft graviton theorems, BMS symmetries and memory effects \cite{Strominger:2013jfa,He:2014laa,Campiglia:2021bap}. 
Another is that having a larger symmetry group would allow a finer handle one can have on quantum gravity via representation theory \cite{Donnelly:2020xgu}.
Another is the Carrollian-fluid interpretation of gravity \cite{Ciambelli:2018wre,Fiorucci:2025twa}. Another is the construction of generalized angular momentum and spin \cite{Compere:2018ylh,Freidel:2024jyf}.
An independent motivation to relax the boundary conditions comes from looking at the non-degenerate directions of the symplectic 2-form, which have been shown to include more diffeomorphisms than the BMS ones \cite{Compere:2018ylh,Flanagan:2019vbl,Compere:2019bua,Freidel:2021yqe,Ciambelli:2022cfr,
Geiller:2022vto,Campoleoni:2023fug,
McNees:2024iyu}. This argument relies on a \emph{corner improvement} of the symplectic 2-form, necessary in order to remove divergences that occur when the boundary metric $q_{\m\n}$ is allowed to fluctuate. Specifically, the renormalized symplectic 2-form is obtained from the standard one as
\be\label{omRen}
\om^{\sscr R}=\pbi{\om} - \d d\vth^{\sscr R}, \qquad \vth^{\sscr R}=\Om^{-1} \s^{ab}\d q_{ab} \eps_S.
\ee
We provide an independent proof of this result in Appendix~\ref{AppRen}. 

The meaning of relaxing the boundary conditions can also be discussed in the context of the role of the observer in gravity. In particular, we could think of equipping the asymptotes with a family of observers, one per null geodetic and all causally disconnected, and each equipped with a choice of local orientation.
Integrability of this set of local orientations would then provide the preferred coordinate system associated to the family of observers.

We now present the various ways to relax the boundary conditions, and their associated smaller universal structures, that can and have been considered in the literature.

%--------------------------------------------------------------
\subsection{Smaller universal structures}
%--------------------------------------------------------------

The symmetries of the generalised BMS (gBMS) group \cite{Campiglia:2014yka,Campiglia:2015yka} are obtained reducing the universal structure to the longitudinal part of the metric and the volume form only, so that
the conformal class of the space-like 2d metric is no longer considered as universal, but rather as a dynamical field in the phase space. Accordingly, we define
\be\label{ugBMSec}
{\mathfrak u}^{\sscr gBMS}:=\{(\eps_\scri,n^\m; n_\m)\sim(\om^3 \eps_\scri, \om^{-1}n^\m; \om n_\m)\}.
\ee
One thing to notice is that this universal structure implies universality of the Bondi condition and inaffinity, as can be immediately seen from \eqref{divn}. Therefore  \eqref{uBMSecextra} is still part of the extrinsic universal structure associated with the gBMS conditions. 
We also remark that the same universal structure can be described replacing the volume equivalence class with the area one $\eps_S\sim \om^2\eps_S$, thanks to \eqref{epsS}.

For the BMSW group \cite{Freidel:2021yqe} (see also \cite{Barnich:2010eb,Flanagan:2023jio}),  the longitudinal part of the metric is 
still considered universal, but the volume form is  included in the phase space.
This has the immediate consequence that  the inaffinity is no longer automatically universal. 
In \cite{Freidel:2021yqe}, it was set to zero via the Bondi condition and required to be preserved. 
As we will see below, the Bondi condition is not required in order to define the BMSW group, but its universality is. Therefore we define the BMSW universal structure as
the equivalence class 
\be\label{uBMSWec}
{\mathfrak u}^{\sscr BMSW}:=\{(n^\m; n_\m, k) \sim  \big(\om^{-1}n^\m; \om n_\m, \om^{-1}(k + \pounds_n \ln\om)\big) \}.
\ee
In other words, BMSW relaxes the intrinsic universal structure to include only the tangent vector; but the extrinsic universal structure \eqref{uBMSecextra} is left untouched.

Following the logic of investigating what happens when the universal structure is made smaller, one can consider the two additional steps of removing the inaffinity and the longitudinal metric,
\begin{align}\label{unec}
& {\mathfrak u}^{n}:=\{(n^\m; n_\m) \sim  (\om^{-1}n^\m; \om n_\m) \}, \\\label{uNec}
& {\mathfrak u}^{\scri}:=\{ n_\m \sim  \om n_\m \}.
\end{align}
In all cases, we are free to add the $\hat g_{\Om \m}$ components to the universal structure,
in analogy with what was done for the BMS case in going from \eqref{uBMSec} to \eqref{uBMSec'}. 
This is always possible without changing the solution space 
thanks to the freedom in choosing how to extend the  coordinates at first order off $\scri$.

%--------------------------------------------------------------
\subsection{Universal structures as boundary conditions}
%--------------------------------------------------------------

We now recall how to map the universal structures to boundary conditions on the fields. This is useful to connect the purely geometric approach based on universal structures to the coordinate approach based on fall-off conditions. 
First, let us consider the conformal factor $\Om$. It is a background field, 
hence it remains constant while taking variations in the phase space: $\d\Om=0$.
As a consequence, $\d n_\m=0$. On the other hand, the vector field $n^\m=\hat g^{\m\n}n_\n$ depends on the metric, so $\d n^\m$ does not vanish a priori. If we want it to be universal, namely the same at every point in the phase space, we can add the boundary condition $\d n^\m\eqonS 0$  to the metric field space.
Next, we know that $\d n_\m=\d n^\m\eqonS 0$ implies $\d k \eqonS \p_\Om(n^\m n^\n \d \hat g_{\m\n})\eqonS \p_\Om \, \d n^2$, as it follows from the result valid on general null hypersurfaces \cite{Chandrasekaran:2018aop,Odak:2023pga}.
Therefore the boundary condition $\d k\eqonS 0$ can be added as an independent requirement, and corresponds to adding the inaffinity to the universal structure,
\emph{regardless} of whether $k=0$ or not.
Finally, one can obtain the gBMS universal structures adding the  boundary condition 
$\d \eps_\scri \eqonS 0$, and BMS adding $\d q_{\m\n}\eqonS 0$.

The list of boundary conditions corresponding to the universal structures defined above is thus:
\begin{subequations}\label{ustobc}\begin{align}
& {\mathfrak u}^{\scri}: \hspace{1.3cm} \d n_\m\eqonS 0.\label{uBMSWe2} \\
& {\mathfrak u}^{n}: \hspace{1.4cm} \d n_\m=\d n^\m\eqonS 0,\label{uBMSWe1}\\
& {\mathfrak u}^{\sscr BMSW}: \qquad \d n_\m=\d n^\m =\d k\eqonS 0,\label{uBMSW}\\
& {\mathfrak u}^{\sscr gBMS}: \qquad \ \d n_\m=\d n^\m =\d k=\d\eps_\scri \eqonS0, \label{ugBMS}\\
& {\mathfrak u}^{\sscr BMS}: \qquad\ \ \d n_\m=\d n^\m =\d k=\d q_{\m\n} \eqonS 0, \label{uBMS}
\end{align}\end{subequations}
In the last two lines, the condition on the inaffinity is redundant, but we have included it in order to facilitate the comparison with the rest.
In the BMS case, the second and fourth are {intrinsic} boundary conditions, since they concern the pull-back $q_{\m\n}$ and the tangent vector $n^\m$, whereas the 
first and third are extrinsic boundary conditions, since they concern the embedding $\Om$, the inaffinity of $n$, and a component of the metric not pulled back. In the gBMS case, we remark that the condition $\d\eps_\scri=0 $ can be equivalently replaced by $\d\eps_S=0 $, thanks to \eqref{epsS}.
Finally, it is possible to complete any of (\ref{uBMS}--\ref{uBMSWe2}) adding the remaining extrinsic metric components,
\be
{\mathfrak u}^{\sscr ext}: \hspace{1.3cm} 
\d\hat g_{\Om\m}\eqonS 0. \label{uext}
\ee
These boundary conditions can be imposed without loss of solutions thanks to the freedom in choosing how to extend the  coordinates at first order off $\scri$.

The correspondence \eqref{ustobc} between universal structures and boundary conditions requires some care, because the former contain information about the conformal  transformation in the equivalence classes, which is not explicit in the latter, and needs to be supplemented. 
One should keep in mind that the boundary is a null hypersurface, hence the boundary field configuration is anyways only defined up to a choice of rescaling of the normal, namely a change of conformal factor. 
In other words, implementing the boundary conditions on $\scri$ 
necessarily refers to an equivalence class, and not just to a representative.

The boundary conditions impose the following behaviour of the metric components,
\begin{center}\begin{tabular}{rcll}
$n^\m \d\hat g_{\m\n}\eqonS 0$ & \ $\Rightarrow$ \ & $ \d\hat g_{uu}=\d\hat g_{uA}=\d\hat g_{u\Om}=O(\Om)$, &
$\d g_{uu}=\d g_{uA}=O(r),\ \d g_{ur}=O(r^{-1})$ \\
$\d k \eqonS 0$ & $\Rightarrow$ & $ \d\hat g_{uu}=O(\Om^2)$, & $\d g_{uu}=O(1)$ \\
$\d q_{ab} \eqonS 0$ & $\Rightarrow$ & $ \d\hat g_{ab}=O(\Om),$ & $\d g_{ab} =  O(r)$.
\end{tabular}\end{center}
These are further suppressed by the asymptotic Einstein's equations,  as we have seen in \eqref{BSfalloffs}, to
\begin{center}\begin{tabular}{cc}
$\d\hat g_{uA}=\d\hat g_{u\Om}\eqons O(\Om^2)$ &\qquad  $\d g_{uA}\eqons O(1), \ \d g_{ur}\eqons O(r^{-2})$,
\end{tabular}\end{center}
and furthermore $\d\hat g_{uu}\eqons O(\Om^3)$ if $\d q_{ab} \eqonS 0$.

%--------------------------------------------------------------
\section{Symmetry groups}\label{secG}
%--------------------------------------------------------------

We have seen that one can describe the behaviour of asymptotically flat metrics in terms of universal structures, as in \eqref{uBMSec}, or equivalently in terms of boundary conditions, as in \eqref{ustobc}. Similarly, one can derive the associated symmetry groups either as the isometries of the
universal structure, or as phase space transformations that preserve the boundary conditions.
The equivalence of the two derivations is already known for most symmetry groups. We provide here a systematic analysis, completing the remaining open cases and generalizing previous results, and highlighting the convenience of the anomaly operator in the covariant phase space as a tool to prove the equivalence.
We will see explicitly how each boundary condition added leads to an additional restriction of the diffeomorphisms, and this for arbitrary conformal completions. 

%--------------------------------------------------------------
\subsection{Field space transformations and anomalies}
%--------------------------------------------------------------

We use the covariant phase space to study the symmetry transformations in field space. 
We use the notation of \cite{Freidel:2021cjp,Speziale:2025lkm},
 where $\d$ is the exterior derivative, $I_V$ the internal product with a vector field $V$, and $\d_V = I_V \d+\d I_V$ the field-space Lie derivative. 
Together with their spacetime counterparts $(d,i_v,\pounds_v)$, they define a bi-variational complex which we assume to be commutative, $[d,\d]=0$.
The field-space vector field of a diffeomorphism is $V_\xi=\int d^4x \pounds_\xi \phi \f{\d}{\d\phi}$, where $\phi$ is any dynamical field (in the rest of this paper $\phi=g_{\m\n}$), and we use $\d_{V_\xi}=\d_\xi$ for short. By construction, the field-space and spacetime Lie derivatives match when acting on dynamical fields, $\d_\xi g_{\m\n}=\pounds_\xi g_{\m\n}$. They may not match when acting on background fields, however. Denoting a background field with $\eta$, we have $\d\eta=0$ 
since it is not dynamical, hence $\d_\xi \eta=I_\xi\d\eta=0$. On the other hand, $\pounds_\xi \eta$ may not be zero. This motivates the introduction of the anomaly operator \cite{Hopfmuller:2018fni} (see also \cite{Chandrasekaran:2020wwn,Freidel:2021cjp,Odak:2022ndm}), defined by its action on a general functional $F(\phi,\eta)$ of both dynamical and background fields as
\be\label{defDxi}
\D_\xi F:= -\f{\p F}{\p\eta}\pounds_\xi\eta = (\d_\xi-\pounds_\xi)F.
\ee
The anomaly operator captures the mismatch between field-space and spacetime Lie derivatives.\footnote{In this paper we restrict attention to field-independent diffeomorphisms. If one considers field-dependent diffeomorphisms, there is an additional term $-I_{\d\xi}F$ when acting on field-space forms. In this case the anomaly operator no longer coincides with the Lie derivative mismatch. In this case our considerations about covariance apply to the mismatch, and not to the anomaly operator, see discussions in \cite{Odak:2022ndm,Odak:2023pga,Rignon-Bret:2024gcx}.}
The mismatch signals that $F$ has a background dependence seen by the diffeomorphisms, hence also by the residual ones that constitute the boundary symmetry group.

In the present context, there are two background fields that we should consider:
the conformal factor $\Om$, and the auxiliary 1-form $l$, or alternatively the parameter $u$ providing a foliation of $\scri$. Both fields are non-dynamical, hence $\d\Om=\d u=0$.
For an arbitrary diffeomorphism, the anomaly of the conformal factor is
$\D_\xi\Om = -\pounds_\xi\Om = -\xi\cdot n = -\xi^\Om$, with the last equality valid in the coordinate system using $\Om$. We restrict attention to diffeomorphisms that preserve the boundary, that is vector fields $\xi$ tangent to $\scri$, and
we write
\be\label{xiext}
\xi^\m =\xi^\m{|_\scri} +\Om\bar\xi^\m +O(\Om^2), \qquad n\cdot\xi\eqonS 0.
\ee
For tangent diffeomorphisms,
\be
\D_\xi\Om = -\bar\xi^\Om \Om+O(\Om^2), \qquad \f{n\cdot\xi}\Om\eqonS \bar\xi^\Om.
\ee
This equation states that the conformal factor has conformal weight 1, with generator $-\bar\xi^\Om$.
The minus sign here is conventional, and follows from the definition \eqref{defDxi}.
In other words, the anomaly transformation corresponds to a linearized conformal transformation with $\om\simeq 1-\bar\xi^\Om$.
In agreement with this interpretation, the anomaly of the unphysical metric picks up its conformal weight 2, since for any tangent diffeomorphism,
\be
\D_\xi \hat g_{\m\n} = 2\Om^{-1}\D_\xi\Om\, \hat g_{\m\n}\eqonS -2\bar\xi^\Om\, \hat g_{\m\n}.
\ee
From these two equations we determine that the conformal anomalies of the normal 1-form and tangent vector are respectively
\be\label{anonn}
\D_\xi n_\m = -\pounds_\xi \p_\m \Om \eqonS -\bar\xi^\Om\, n_\m, \qquad
\D_\xi n^\m = (\D_\xi \hat g^{\m\n}) n_\n + \hat g^{\m\n}\D_\xi n_\n \eqonS \bar\xi^\Om\, n^\m.
\ee 
Notice how the conformal weights derived in this way correctly reproduce the ones of the universal structure \eqref{uBMSec},\footnote{And how they are opposite to each other, unlike in the finite distance case where they match, see below. This is a straightforward consequence of the fact that the induced metric is dynamical at finite distance, and anomalous at $\scri$. }
and how they hold for arbitrary tangential diffeomorphisms.
We also note
\be\label{anoforms}
\D_\xi \eps_S = -2\bar\xi^\Om\eps_S, \qquad \D_\xi \eps_\scri= -3\bar\xi^\Om\eps_\scri,
\ee
and
\be\label{anok}
\D_\xi k = - (\pounds_n - k)\bar\xi^\Om,
\ee
which follows from (the linearization of) \eqref{uBMSecextra}.

These anomalies are sufficient to derive all symmetry groups of the universal structures discussed earlier, because those universal structures only make reference to choices of normal and induced metric. For the sake of completeness, let us recall that there are also anomalies induced by the choice of foliation, or of auxiliary vector field, for which we have
\be
\D_\xi u = -\pounds_\xi u=-\xi^u, \qquad \D_\xi l = -d\D_\xi u = d\xi^u.
\ee
While these will not play a role in the following, they are very useful because they allow one to deduce the phase space transformation laws of all the phase space variables $\d_\xi M$, $\d_\xi C_{AB}$ etc, without the need of asymptotic expansions \cite{Rignon-Bret:2024gcx}. Doing so provides a geometric understanding 
of the somewhat mysterious results found with the asymptotic expansion, which date back to \cite{Sachs:1962zza}, see e.g. \cite{Compere:2018ylh,Freidel:2021yqe} for recent reviews.

%--------------------------------------------------------------
\subsection{Equivalence of the symmetry group derivations}
%--------------------------------------------------------------

Thanks to the behaviour under conformal transformations just derived, it is immediate to show that defining boundary symmetries as isometries of the universal structure or as residual diffeomorphisms compatible with the boundary conditions gives the same result. 
Let us start with the second definition. This 
consists in applying the operator $I_\xi$ to the boundary conditions, 
thereby turning $\d$ into $\d_\xi$, since the boundary conditions all refer to field-space scalars. Applying this procedure to (\ref{uBMS}--\ref{uBMSWe2}) we obtain
\begin{align}\label{dxi0}
& \d_\xi n_\m  = (\pounds_\xi -\bar\xi^\Om) n_\m=0, \\\label{dxi1}
& \d_\xi n^\m  = (\pounds_\xi+\bar\xi^\Om)n^\m=0, \\\label{dxik0}
& \d_\xi k= \pounds_\xi k  -(\pounds_n-k)\bar\xi^\Om =0, \\\label{dxiepsV}
& \d_\xi\eps_\scri = (\pounds_\xi -3\bar\xi^\Om)\eps_\scri = 0,\\\label{dxiBMS}
& \d_\xi q_{ab} = (\pounds_\xi -2\bar\xi^\Om)q_{ab} = 0,\\\label{dxigext}
& \d_\xi\hat g_{\Om\m} = \pounds_\xi \hat g_{\Om\m} - 2\bar\xi^\Om \hat g_{\Om\m}= 0.
\end{align}
Solving these equations for $\xi$ determines the  diffeomorphisms allowed by the boundary conditions. In the first equality of each equation above we used $\d_\xi=\pounds_\xi +\D_\xi$ and the explicit formulas \eqref{anonn}, \eqref{anoforms} and \eqref{anok} for the anomalies.
Notice that doing so produces precisely the (infinitesimal) isometries of the equivalence classes (\ref{uBMSec}--\ref{uext}) corresponding to the same boundary conditions. This proves that the two definitions of boundary symmetries give the same results. 

We now review how one can solve these equations and derive the symmetry groups, without any reference to bulk coordinates and bulk gauge-fixing, and without assuming the Bondi condition. We will do so hierarchically, starting from the weakest requirement, \eqref{dxi0}, and adding more conditions one by one.

%--------------------------------------------------------------
\subsection{Diff($\scri$) }
%--------------------------------------------------------------

The condition $\d_\xi n_\m=0$ is satisfied by any tangential diffeo, without restriction. To see this, notice that for tangent diffeomorphisms $\pounds_\xi n_\m = n_\n\p_\m (\xi^\n)=\bar\xi^\Om n_\m\equiv\D_\xi n_\m$, 
so the equation is identically satisfied.
The symmetry group of $\mathfrak{u}^\scri$ in \eqref{uBMSWe2} is thus the full Diff$(\scri)$.
Using the Lie-dragged $l$ to parametrize the tangent vectors as in \eqref{xiparam}, we have 
\be
[\xi_1,\xi_2]\eqonS \xi_{12}, \qquad
f_{12} = Y_1[f_2] + f_1 \pounds_n{f}_2 - \swap, \qquad Y_{12}= f_1\pounds_n Y_2-\swap + [Y_1, Y_2],
\ee
with the short-hand notation $Y[T]:=\pounds_Y T=Y^A\p_A T$, and $[Y_1,Y_2]$ is the Lie bracket on the cross sections. 
From these structure constants we deduce that the group can be endowed with a bi-crossed product structure based on the choice of horizontal direction provided by $l$,
\be\label{DiffN}
\Diff(\scri)=\Diff(S)^\R\bowtie \Diff(\R)^S,
\ee
where $\Diff(S)^\R$ are the time-dependent diffeomorphisms of the cross-section and $\Diff(\R)^S$ are the angle-dependent vertical diffeomorphisms.

%--------------------------------------------------------------
\subsection{Newman-Unti group}
%--------------------------------------------------------------

We add the condition $\d_\xi n^\m=0$, and this leads to the first restriction of the tangent diffeomorphisms. Using the coordinate-independent parametrization \eqref{xiparam} for $\xi$, with a Lie-dragged $l$, we can write
\be
\pounds_\xi n^\m = -\pounds_n \xi^\m = -(\pounds_n f)n^\m -\pounds_n Y^\m.
\ee
Inserting this in \eqref{dxi1}, using the formula \eqref{anonn} for the anomaly, and projecting along the NP basis, we find
\begin{align}\label{xiunec}
\bar\xi^\Om=\pounds_n f, \qquad \pounds_n Y^\m=0.
\end{align}
The first equation fixes the perpendicular first-order extension of the symmetry vector fields, and thus the anomaly, in terms of the symmetry parameters. The second equation restricts the symmetry vector fields to have constant cross-sectional components.\footnote{The projector $\g^{\m}_{\n}$ that would appear here can be dropped thanks to the choice of Lie-dragged $l$.} 
As a result, the structure constants are
\be\label{NUsc}
f_{12} = Y_1[f_2] + f_1 \pounds_n{f}_2 - \swap, \qquad Y_{12}= [Y_1, Y_2].
\ee
We now have a semi-direct product structure, and the vector fields generate the group 
\be\label{Gn}
G^{\rm n}=\Diff(S)\ltimes\Diff(\R)^S,
\ee
of time-independent diffeomorphisms of the cross-sections and vertical diffeomorphisms (or `super-translations with arbitrary time dependence' with some abuse of language). The vertical diffeomorphisms form an ideal subalgebra, since $[\xi_{(f_1,0)},\xi_{(f_2,Y_2)}]\eqonS \xi_{(f_{12},0)}.$
This is the symmetry group of ${\mathfrak u}^{\rm n}$ in \eqref{uBMSWe2}, and it can be thought of as the `little group' of $\Diff(\scri)$ preserving the null geodesic congruence spanned by $n^a$, hence the name $G^{\rm n}$.
In the literature it is also referred to as Newman-Unti group \cite{PenroseRindler2}, and as group of Carrollian diffeomorphisms \cite{Ciambelli:2018xat}.

We may remark the importance of allowing an arbitrary perpendicular extension $\bar\xi^\Om$ in order to derive this group. Had we assumed that the vector fields were tangent to second order, namely $\bar\xi^\Om=0$, then $\pounds_\xi n^\m=0$ and $\pounds_n f=0$, leading to a smaller group.
Notice also that $\d_\xi n_\m=\d_\xi n^\m=0$ is equivalent to
\be
n^\m \d_\xi \hat g_{\m\n}=n^\m\pounds_\xi \hat g_{\m\n} - 2\bar\xi^\Om n_\n= 0.
\ee
Hence the residual diffeomorphisms can be equivalently derived as conformal isometries of the longitudinal part of the unphysical metric at $\scri$.

%--------------------------------------------------------------
\subsection{BMSW group in arbitrary frames}
%--------------------------------------------------------------

We add the condition $\d_\xi k=0$, see \eqref{dxik0}.
Using $\pounds_\xi k = f\pounds_n k +\pounds_Y k$ from \eqref{xiparam}, and $\bar\xi^\Om=\pounds_n f$ from the previous condition \eqref{xiunec},
we obtain 
\be\label{dxik2}
\pounds_n^2 f-\pounds_n(fk)-\pounds_Y k=0.
\ee
Preserving the inaffinity thus requires the second Bondi time derivative of $f$ to be fixed in terms of the inaffinity. If $k=0$, we have $\pounds^2_n f=0$, whose solution is 
\be\label{BMSW0}
f=T+u W, \qquad \dot T=\dot W=0, \qquad\xi =(T+u W)\p_u+Y^A\p_A.
\ee
These can be recognized as the conditions for the BMSW group, that was introduced in \cite{Freidel:2021yqe} assuming $\d k=k=0$.
It is composed of super-translations labeled by an arbitrary function of the sphere $T(x^A)$, arbitrary Weyl transformations labelled by $\dot{f} = W(x^A)$, and arbitrary diffeomorphisms of the sphere labeled by $Y^A(x^B)$.
The structure constants are
\be\label{BMSWsc}
T_{12} = Y_1[T_2] +T_1 W_2 - \swap, \qquad W_{12}=Y_1[W_2] - \swap, \qquad Y_{12}= [Y_1, Y_2].
\ee
The group has the semi-direct product structure
\be
G^{\sscr BMSW}=\big(\Diff(S)  \ltimes \mathbb{R}_W^{S}\big) \ltimes \mathbb{R}_T^{S}.
\ee
Here the notation $\R^S=C^\infty(S)$ is short-hand for smooth functions on the sphere, and the labels $T$ and $W$ are there to keep track of the nesting.
From the structure constants we see that $W$ transforms like a scalar under $\Diff(S)$, while $T$ transforms as a $\Diff(S)$ scalar and as a Weyl density of weight 1. 
The super-translations alone, as well as combined with Weyl transformations, are both ideal  sub-algebras, hence normal subgroups after exponentiation. The sub-algebra of sphere diffeomorphisms on the other hand does not form an ideal, and there are infinitely many Diff$(S)$ subgroups of the BMSW group: one per choice of cut and per choice of frame.

We now show that the same group arises also if $k\neq 0$. To solve \eqref{dxik2} for arbitrary $k$, we use the coordinate transformation \eqref{xitoaff} to affine $\l$, so to relate the solution to the simple form \eqref{BMSW0} it has in affine coordinates. The derivative of \eqref{fcirc} gives 
\be
\p_\l f_\circ =\om\pounds_n f_\circ = \pounds_n f - f\pounds_n\ln\om - Y^A\p_A\ln\om,
\ee
where we used $\pounds_n Y^A=0$ and $\pounds_n\l=\om^{-1}$. The second derivative gives
\be
\p^2_\l f_\circ =\om\pounds_n (\pounds_n f - f\pounds_n\ln\om - Y[\ln\om])=\om(\pounds_n^2f-\pounds_n(fk)-\pounds_Y k),
\ee
where we used $k=\pounds_n\ln\om$. It follows that \eqref{dxik2} implies $\p_\l^2f_\circ=0$. The solution with arbitrary $k$ can thus be written using \eqref{fcirc}  with $f_\circ=T+\l W$ and $\p_\l T=\p_\l W=0$ in the affine coordinate $\l$. 
Since $T$ and $W$ are scalars, this also implies $\dot T=\dot W=0$ in the non-affine coordinate $u$. 
Therefore, the BMSW symmetry vector fields in an arbitrary frame, or in other words, in asymptotically flat spacetimes not satisfying the Bondi condition, are
\be\label{xiBMSWk}
\xi  = f\p_u+Y^A\p_A=(T+\l W)\p_\l+Y^A\p'_A,
\ee
where
\be\label{fBMSW}
f=\om\left(T+\l W-Y[\l]\right),\qquad \pounds_n T=\pounds_n W=\pounds_n Y^A=0,
\ee
and $\om,\l$ are given respectively by \eqref{ktoom} and \eqref{utoaff}. 

The structure constants are given by the expression \eqref{NUsc} but where now the $f$'s are constrained to be of the form \eqref{fBMSW}. 
For $k=0$, they reduce immediately to \eqref{BMSWsc}. For general $k$, one can easily check that $Y_{12}=[Y_1,Y_2]$ is unchanged, and $f_{12}$ has the form \eqref{fBMSW} with $T_{12}$ and $W_{12}$ given by \eqref{BMSWsc}. 
We conclude that the group is the same, for any $k$.
The fact that the BMSW group does not require $k=0$ could have been deduced also from \eqref{dxik0}:
once the condition $\d n^\m=0$ is imposed, $\d_\xi k$ is conformally invariant, hence we can solve the equation in any frame, in other words, for any value of $k$. 
This result is also a consequence of the more general property explained in \ref{SecAffine}, that the description in non-affine Bondi coordinates  can always be mapped to an affine one by a coordinate transformation adapted to the new normal.
The vector fields are the same, just in a different coordinate system, as the second equality in \eqref{xiBMSWk} makes manifest.

We have shown that BMSW does not require the condition $k=0$, but only $\d k=0$. It can be thus defined as the symmetry group of the universal structure ${\mathfrak u}^{\sscr BMSW}$ in \eqref{uBMSWec}. 
Changing $k$ we obtain different coordinate expressions of the symmetry vector fields, but their algebra is the same.

%--------------------------------------------------------------
\subsection{gBMS group in arbitrary frames}
%--------------------------------------------------------------

We add the condition $\d_\xi\eps_\scri=0$, see \eqref{dxiepsV}. Since the normal is already preserved, this is equivalent by \eqref{epsS} to preserving the area 2-form, namely
\be\label{dxiepsS}
\d_\xi\eps_S = (\pounds_\xi -2\bar\xi^\Om)\eps_S = 0.
\ee
For the first term, we use $\pounds_\xi \eps_S= (\th f+ \Dd Y)\eps_S$, which follows from \eqref{epsS} and the time-independence of $Y$.\footnote{Otherwise, using $i_l Y=0$, we have $di_Y\eps_S=\Dd Y \eps_S +(i_{[n,Y]}-\th i_Y)\eps_\cN$, and then
\[
\pounds_\xi \eps_S =di_\xi\eps_S+\th i_\xi\eps_\cN=di_Y\eps_S+\th f\eps_S+\th i_Y\eps_\cN =(\th f+ \Dd Y)\eps_S +i_{[n,Y]}\eps_\cN.
\]}
For the second term, we use \eqref{xiunec}. The solution then requires
\be\label{LiefgBMS}
\pounds_n f= \f12(\Dd Y+\th f).
\ee
For $\th\eqons 2k =0$, we obtain $W=\Dd Y/2$ and
\be\label{xigBMSaff}
\xi= \left(T+\f u2\Dd Y \right)\p_u+Y^A\p_A.
\ee
These vector fields span the generalized BMS (gBMS) group introduced in \cite{Campiglia:2014yka}, with  structure constants 
\be\label{gBMSstru}
T_{12} = Y_1[T_2] +\f12 T_1 \Dd Y_2 - (1\leftrightarrow 2), \qquad Y_{12}= [Y_1, Y_2],
\ee
and semi-direct product structure 
\be
G^{\sscr gBMS}=\Diff(S)  \ltimes \mathbb{R}^{S}.
\ee
Super-translations form an ideal sub-algebra.

The action $\d_\xi$ of this symmetry group is such that the change of area 2-form caused by an arbitrary diffeomorphism of the sphere is compensated by a Weyl rescaling, so to keep the unphysical area 2-form fixed, as required by the universal structure \eqref{ugBMS}.  As a consequence, even though the area element $\sqrt q$ appears explicitly in the RHS of \eqref{gBMSstru}, we still have structure constants, and a proper Lie algebra. Conversely, since the BMSW group does not preserve the area element $\sqrt q$, \eqref{gBMSstru} is not a sub-algebra but a sub-algebroid of the BMSW group \cite{Freidel:2021yqe}. 

To solve \eqref{LiefgBMS} for arbitrary $\th$, we replace on the LHS the value of $f$ given by \eqref{fBMSW}, finding
\be
%\pounds_n f= 
fk+Y[\ln\om]+W = \f12(\Dd Y+\th f).
\ee
Going on-shell $\th\eqons 2k$, and the equation is solved by
\be\label{WgBMS}
W=\f12\Dd Y-\pounds_Y\ln\om.
\ee
We see that preserving the volume or area form removes the freedom of independent Weyl rescalings in the symmetry group. 
The resulting symmetry vectors are
\be\label{xigBMS}
\xi= \left(\om(T+\f\l2\Dd Y)-Y[\l\om]\right)\p_u+Y^A\p_A, 
\ee
with $\l$ still given by \eqref{utoaff}, and reduce to \eqref{xigBMSaff} for $k=0$.The structure constants can be written in the form \eqref{NUsc} with $T_{12}$ and $Y_{12}$ given by \eqref{gBMSstru}. 

As before, notice that the expression in an arbitrary frame can be obtained performing the inverse coordinate transformation \eqref{fcirc} from an affine frame:
\be
\xi=\left(T+\f\l2\os\Dd Y\right)\p_l+Y^A\p'_A = \om\left(T+\f\l2\os\Dd Y-Y[\l]\right)\p_u + Y^A\p_A,
\ee
and using 
\be
\Dd Y=\os\Dd Y + 2Y[\ln\om],
\ee
we recover \eqref{xigBMS}.

We have thus shown that the gBMS group is a symmetry of the universal structure \eqref{ugBMS} in any conformal compactification.
When discussing the hierarchy of universal structures, we pointed out that at this level, $\d k=0$ becomes redundant. Accordingly, we expect that the inaffinity is automatically preserved by the gBMS group. Indeed, we can check explicitly that $\d_\xi n_\m=\d_\xi n^\m = \d_\xi\eps_S=0$ imply $\d_\xi k=0$: applying $\pounds_n$ to \eqref{LiefgBMS} we obtain
\be
\pounds^2_n f = \f12\pounds_n (\Dd Y+\th f)\eqons \pounds_Yk+\pounds_n (kf),
\ee
where we used $\pounds_n Y=0$ and $\th\eqons 2k$. Therefore \eqref{dxik2} is automatically satisfied.

%--------------------------------------------------------------
\subsection{BMS group in arbitrary frames}
%--------------------------------------------------------------

We add the condition $\d_\xi q_{ab}=0$, see \eqref{dxiBMS}. We use \eqref{xiparam}  to write
\be\label{liexig}
\pounds_\xi q_{ab} = (f\th+\pounds_Y)q_{ab},
\ee
where $\pounds_Y$ here  means the 2d Lie derivative on cross-sections.
Using this and the previous conditions \eqref{xiunec} for the anomaly, \eqref{dxiBMS} becomes
\be\label{dxig1}
(f\th-2\pounds_n f+\pounds_Y)q_{ab}=0.
\ee
Taking the trace, or directly using \eqref{LiefgBMS}, 
the terms proportional to $\th$ cancel, and the equation simplifies to
\be
(\pounds_Y - \Dd Y)q_{ab}=2\Dd_{\la a}Y_{b\ra}=0. 
\ee
The solution is to restrict $Y$ to be a conformal Killing vector of the spheres, and notice that it is independent of the Bondi condition.
Since any 2-sphere is conformally equivalent to a unit round 2-sphere, the equation always admits solutions, given by the conformal isometries of the unit round 2-sphere.\footnote{For the proof, simply write $q_{AB}=e^{2\Phi}\os{q}_{AB}$ in terms of a unit round sphere metric $\os{q}$, and then
\be\nn \pounds_Y q_{AB} = (2\pounds_Y\Phi+\os{\Dd}Y)q_{AB} = \Dd Y q_{AB}.\ee
} These form the group $\SL$, which is the double cover of the (proper, orthochronous) Lorentz group.\footnote{The symmetry group can be naturally restricted to the proper, orthochronous Lorentz group $\SO^+(3,1)$ requiring preservation of the orientation of the sphere.}
Taking into account this restriction, the vector fields have the same form \eqref{xigBMS} in arbitrary frames, and \eqref{xigBMSaff} if $k=0$.
Once again, different compactifications provide simply different coordinate expressions for the same vector fields, which close under the Lie bracket with the same structure constants \eqref{gBMSstru}. They span the BMS group
\be
G^{\sscr BMS}=\SL \ltimes \mathbb{R}^{S}.
\ee
Super-translations are an ideal sub-algebra, and normal subgroup.

By allowing only conformal isometries of the sphere, it is possible to compensate their action on the metric with a corresponding and inverse Weyl transformation, hence keeping the whole unphysical metric fixed. This is the mechanism that allows the BMS group to preserve the universal structure \eqref{uBMS}.

%--------------------------------------------------------------
\subsection{Fixing the symmetry vector field extension}
%--------------------------------------------------------------

The last condition \eqref{dxigext} gives four equations that depend algebraically on the first-order extension $\bar\xi^\m$ (one of which is already contained in $\d_\xi n_\m=\d_\xi n^\m=0$), and  can always be solved fixing these components of $\xi$ in terms of $\xi|_\scri$. 
This boundary condition has thus only the effect of fixing the first-order extension of the symmetry vector fields, and does not reduce the symmetry group tangent to the null boundary.

\bigskip 

The results of this Section are summarized in Table~\ref{TableScri}. Notice that one can express the universal structure and symmetry vector field equations in terms of the expansion $\th$ instead of the inaffinity $k$, thanks to \eqref{2kth}. The interest in using $k$ is to make manifest the parallel with physical null hypersurfaces, where \eqref{2kth} no longer holds. 

\begin{table}[H]
\renewcommand{\arraystretch}{1.3}
\begin{center}\begin{tabular}{|l|l|l|}\hline
\emph{boundary conditions} & \emph{restriction on vector fields} & \emph{resulting group}\\\hline&&\\
$\d_\xi n_\m  = (\pounds_\xi -\bar\xi^\Om) n_\m=0$ \qquad\qquad\qquad& {\rm any\ tangent\ vector} & Diff$(\scri)$ \\
$\d_\xi n^\m  = (\pounds_\xi+\bar\xi^\Om)n^\m=0$ & $\bar\xi^\Om=\pounds_n f,\quad \pounds_n Y^\m=0$ & $\Diff(S)\ltimes\Diff(\R)^S$ \\
$\d_\xi k= \pounds_\xi k  -(\pounds_n-k)\bar\xi^\Om =0$& $\pounds_n^2 f =\pounds_Y k+ \pounds_n(kf)$ \qquad \qquad& $\big(\Diff(S^2)  \ltimes \mathbb{R}_W^{S}\big) \ltimes \mathbb{R}_T^{S}$\\
$\d_\xi\eps_\scri = (\pounds_\xi -3\bar\xi^\Om)\eps_\scri = 0$ & $\pounds_n f= \f12\Dd Y+k f$ & $\Diff(S)  \ltimes \mathbb{R}^{S}$\\
$\d_\xi q_{\m\n} = (\pounds_\xi -2\bar\xi^\Om)q_{\m\n} = 0$ & $ \Dd_{\la \m}Y_{\n\ra}=0$ & $\SL \ltimes \mathbb{R}_T^{S^2}$\\
$\d_\xi\hat g_{\Om\m} = \pounds_\xi \hat g_{\Om\m} - 2\bar\xi^\Om \hat g_{\Om\m}= 0$ & $\bar\xi^\m=\bar\xi^\m(\xi_{|_\scri})$ & same, with extension fixed \\\hline
\end{tabular}\end{center}
\renewcommand{\arraystretch}{1}
\caption{\label{TableScri}\emph{\small{Restrictions on the symmetry vector fields coming from the different boundary conditions or universal structures. 
The third condition from the top becomes redundant the moment the fourth is added, which is manifest using $2\pounds_Y k\eqons\pounds_n \Dd Y.$
We recall that $\bar \xi^\m=\Om^{-1}n_\m\xi^\m|_\scri$ denotes the first-order of the bulk extension of the symmetry vector field.
}}}
\end{table}

Summarizing, one obtains the same abstract groups NU, BMSW, gBMS and BMS, regardless of the conformal compactification chosen, be it non-expanding or expanding. The reason is that the groups are determined by the boundary conditions, and these can be expressed in a covariant way, independently of the compactification chosen (as well as of the coordinates and foliations). 
In particular, the Lie bracket of the vector fields is the same regardless of the compactification, and so are also the field-space transformations induced. The only difference when changing the conformal factor is the explicit coordinate representation of the vector fields.

%-----------------------------------------------------
\subsection{Finite actions}
%-----------------------------------------------------

The various symmetry groups considered so far act as finite diffeomorphisms on $\scri$, globally defined if we assume affine completeness of $\scri$.
To write this finite action, it is convenient to work in affine coordinates with $n\eqonS\p_u$.
Then, the finite action of the Newman-Unti group is
\be
G^{\rm n} :\quad \left\{\begin{array}{l}
u'=\varphi(u,x^A) \\ [4pt] x'{}^A=\varphi{}^A(x^B)\end{array}\right.,
\ee
where $\varphi$ is the diffeomorphism generated by $f$, and $\varphi^A$ by $Y^A$.
For the BMSW group, acting sequentially from the right of the semi-direct product, 
\be
G^{\sscr BMSW} :\quad \left\{\begin{array}{l}u'=e^{W(x^A)}\big(u + T(x^A)\big) \\ [4pt] x'{}^A=\varphi^A(x^B)\end{array}\right..
\ee
It can be seen as a subgroup of the NU group that preserves the affinity.
Let us denote $\eps'_S = \om_\varphi^2(x^A) \eps_S$ the finite conformal transformation of the area 2-form induced by $\varphi^A$. Then for the gBMS group we have
\be
\left\{\begin{array}{l}
u'=  \om_\varphi(x^A) \big(u+ T(x^A)\big) \\ [4pt] x'{}^A=\varphi^A(x^B) \end{array}\right.,
\ee
where the time scaling is chosen so that the Weyl transformation induced by the action of the symmetry compensates the conformal rescaling of the area 2-form.
It can be seen as a subgroup of the BMSW group stabilizing a reference area 2-form.
For the BMS group we have the same finite expression but $\varphi^A$ is a conformal isometry, so that the whole metric is preserved by the action and not just the area 2-form. See \cite{Flanagan:2023jio} for more details on the finite actions.

%-----------------------------------------------------
\section{The new universal structure: rest-frame Bondi spheres}
%-----------------------------------------------------

The new universal structure we wish to consider is 
\be\label{uRBS}
{\mathfrak u}^{\sscr RBS}:=\{(n^\m;n_\m)\sim(\om^{-1}n^\m;\om n_\m)\}, \qquad \p_\m\om =0.
\ee 
The induced metric is not assumed to be universal, as in the BMSW case; on the other hand, the freedom of conformal transformations is restricted to \emph{global} scale transformations only. This restriction means that the conformal compactification is picking up a preferred frame,
which we interpret as the rest-frame of certain observers,  since a preferred choice of compactification also selects a preferred normal. Furthermore, the resulting symmetry group has the characteristics that even though it does not preserve the metric at $\scri$, it preserves its \emph{roundness}, as we will show below. We thus refer to the new universal structure as \emph{rest-frame Bondi spheres} (RBS). 

The RBS universal structure \eqref{uRBS} can be motivated in the context of the recent discussions on the role of the observer in quantum gravity, see e.g. \cite{Chandrasekaran:2022cip,Ciambelli:2023mir,DeVuyst:2024fxc,Giesel:2024xtb,Speranza:2025joj}. In our case the observers provide a preferred family of (un-normalized) clocks, one per null geodesic, and a preferred family of local orientations inducing coordinates of the sphere. The preferred clocks make the conformal transformations no longer universal, while the sphere coordinates make the choice of metric no longer universal, as already discussed at the end of Section~\ref{SecUS}.
If the clocks are normalized, we can remove the global rescaling freedom, and the universal structure is no longer an equivalence class, but a specific choice of  pair 1-form/vector:
\be\label{uRBS0}
{\mathfrak u}^{\sscr RBS_0}:=\{n^\m;n_\m\}. 
\ee 

RBS observers can be naturally introduced if we assume that the
solution space is restricted to systems that are at late times
stationary, in the sense of possessing a time-translation Killing vector in a
neighbourhood of $\scri$ at late times.\footnote{The solutions satisfying the stationarity
late-time boundary condition are only a subset of all asymptotically
flat metrics, hence from this perspective the RBS universal structure
corresponds to this subset.  It is a subset of physical relevance, as
stationarity at late times is a common assumption for many physical
processes. It is for instance satisfied by numerical simulations of
coalescence.
}  
We then take the late-time metric as reference stationary solution for the \emph{full} spacetime, and choose the compactification factor such that the
normal $n$ is identified with the time-translation Killing field of the reference stationary spacetime. 
Since it can be proven that a time-like Killing field must be a global Poincar\'e time translation once restricted to $\scri$, the asymptotic observers generating its flow are inertial, and the construction produces a completion satisfying the Bondi condition; Furthermore, a normal that can be identified as the generator of global time translations implies a choice of conformal factor such that the cross sections are round spheres.\footnote{Choosing $n^\m=\xi^\m$ where $\xi^\m$ is a time-translation Killing vector implies $\hat\na_\m n^\m=0$, since $\hat \na_\m\xi^\m=\na_\m \xi^\m+4\pounds_\xi\ln \Om=0$. The first term vanishes because of the Killing equation, and the second because there is no boost, hence $\bar\xi^\Om=0$. 
Furthermore, we are requiring the global time translation to correspond to the BMS parameter $T=1$, and this can only be realized in round spheres. Therefore, the compactification must be done with a Bondi frame, namely a round sphere.} 
Finally, the freedom to rescale the Killing vector by a constant leads to the
residual freedom of constant scale transformations in the universal
structure \eqref{uRBS}.
If the late-time Killing vector is normalized with respect to the physical metric, we can remove global rescalings, and use the RBS$_0$ universal structure.

It is also interesting to consider preferred late-time observers that are not inertial, for instance the Rindler observers of Section~\ref{secRindler}, or observers associated with a conformal Killing vector, such as those arising in the light-cone thermodynamics of \cite{DeLorenzo:2017tgx}. 
This means allowing compactifications with $k\neq 0$ in the new universal structure. As we will explain below, allowing arbitrary $k$ but only constant anomalies implies that the inaffinity cannot be universal. 
With this motivation in mind, we formulate the RBS and RBS$_0$ universal structures allowing non-zero $k$ and not including the inaffinity in the universal structure. 
We can on the other hand freely include the extrinsic metric components $\hat g_{\Om\m}$, as in \eqref{uext}, which as in the previous analysis will only have the effect of completely fixing the first-order extension of the symmetry vector fields.

In terms of boundary conditions, the RBS and RBS$_0$ universal structures read just like \eqref{uBMSWe1}, the only difference being in the nature of the equivalence class, or equivalently, of the anomalies allowed. To make that explicit, we write:
\begin{align}
& {\mathfrak u}^{\sscr RBS}: \qquad \d n_\m=\d n^\m\eqonS 0,\qquad \p_\m w_\xi=0, \\
& {\mathfrak u}^{\sscr RBS_0}: \qquad \d n_\m=\d n^\m\eqonS 0,\qquad w_\xi=0.
\end{align}
The boundary conditions do not include $\d k=0$, according to the motivations given above, and can be freely supplemented with \eqref{uext}.

We now discuss the symmetry groups of these new universal structures.
Because the universal structure is no longer an equivalence class, the symmetry group will depend explicitly on which normal is chosen, in sharp contrast with what we have seen until now.

%--------------------------------------------------------------
\subsection{The RBS and RBS$_0$ symmetry groups}
%--------------------------------------------------------------

The asymptotic symmetries of the new universal structure can be determined as the isometries of \eqref{uRBS}, namely 
\be\label{LieRBS}
\pounds_\xi n^\m=-w_\xi n^\m,\qquad \pounds_\xi n_\m = w_\xi n_\m,\qquad \p_\m w_\xi =0,
\ee
or equivalently as the phase space transformations preserving the boundary conditions,
\be\label{dxiRBS1}
\d_\xi n^\m=\d_\xi n_\m = 0,
\ee
with constant anomaly. The solution is, with $w_\xi=C$ a constant,
\be\label{xiRBSgen}
\xi^\m =f n^\m + Y^\m, \qquad l_\m Y^\m=0, \qquad 
\pounds_nY^\m=0,\qquad \pounds_nf= C,\qquad C\in\R.
\ee 

In the `temporal gauge', provided for instance by Bondi coordinates, we have
\be\label{xiRBS}
\xi = (T+uC)\p_u+Y^A\p_A, \qquad \dot T=\dot Y^A=\p_a C=0.
\ee
The structure constants read
\begin{align}\label{RBSsc}
	T_{12} = Y_1[T_2] +T_1 C_2 - (1\leftrightarrow 2), \qquad C_{12}=0, \qquad
	Y_{12}= [Y_1, Y_2], 
\end{align}
and the finite action is
\be
{\rm G}^{\sscr RBS} :\quad \left\{\begin{array}{l}
u'=e^C\big(u + T(x^A)\big) \\ x'{}^A=\vphi{}^A(x^B)\end{array}\right.
	\label{GRBS}
\ee

At first sight, this looks just like a special case of the BMSW group, with constant dilations. However, there is a key difference: the RBS vector fields take the form \eqref{xiRBS} in \emph{any compactification}, whether $k=0$ or not. Whereas the BMSW vector fields (with constant dilations) only have that form for $k=0$:
\be
\label{RBSvsBMSW}
\begin{array}{|c|c|c|}
\hline
& k=0 & k\neq 0 \\
\hline
\text{BMSW} & (T+uW)\p_u+Y
& \om(T+\ell W-Y[\ell])\p_u+Y \\
\text{RBS} & (T+uC)\p_u+Y
& (T+uC)\p_u+Y \\
\hline
\end{array}
\ee
The reason for this is that the RBS group depends on the specific normal chosen, up to constant rescalings which cannot change a non-zero value of the inaffinity, as opposed to the full equivalence class that occurs in the definition of the BMSW group. Therefore, we have a different group for any choice of normal beyond constant rescaling, and in particular for different values of $k$ not related by a constant rescaling. Since changing $k$ can be obtained by a boundary-condition-violating diffeomorphism (aka non-preserving, for brevity), the  groups associated with different normals are related by conjugation, hence isomorphic. Therefore we can still talk about \emph{the} RBS group, in the abstract sense. In the BMSW case on the other hand, the groups associated with different representatives in the equivalence class are not just isomorphic, they are actually equal. In other words, the BMSW vector fields are the same in any $k$, since they can be related by a coordinate transformation, whereas the RBS vector field are different in every $k$, since they have the same expression even though the coordinates are different.

This property of the RBS group follows of course from the chosen universal structure, whose symmetry group depends on the compactification chosen, up to global conformal transformations. Recall that the motivation was to have a family of preferred observers: indeed, the RBS group cannot change the frame of the observer, since the Lorentz boosts don't enter the vertical part of the vector field. This means in particular that \emph{the Poincar\'e boosts of flat spacetime are not part of the RBS boundary symmetry group}.  The physical applicability of the new boundary structure is thus limited to spacetimes with a preferred frame, again in agreement with the motivations.

To make the dependence of these groups on the choice of normal $n$ manifest, we write the semi-direct structure implied by \eqref{RBSsc} as
\begin{align}
& {\rm G}^{\sscr RBS}:=	(\Diff(S) \times \mathbb{R}) \ltimes^{(n)} \mathbb{R}^{S},   %:
	\label{GRBS}
\end{align}
composed of arbitrary diffeomorphisms of the sphere, global dilations, and super-translations.
Dilations and super-translations form an ideal sub-algebra. Furthermore, also constant vertical diffeomorphisms form an ideal. This can be compared with the case of the BMS group, where both super-translations and all four global translations form ideals, and the case of the gBMS and BMSW groups, where only super-translations form an ideal, and none of the global ones. 

The comparison \eqref{RBSvsBMSW} makes it also clear that RBS is a subgroup of BMSW (for constant dilations) only for $k=0$.\footnote{A group that is isomorphic to a subgroup of a given group (such as RBS for $k\neq 0$ to RBS for $k=0$) is not necessarily itself a subgroup of that group.}
The fact that RBS for arbitrary compactifications is not a subgroup of the BMSW group can also 
be understood looking at the non-universal behaviour of the inaffinity. With the RBS conditions \eqref{xiRBSgen} and \eqref{xiRBS}, we have
\be\label{dxiRBSC}
\d_\xi k = \pounds_\xi k +Ck,
\ee
which does not vanish for any $k\neq 0$. 
The RBS group thus preserves only $k=0$, unlike the BMSW group, that as we clarified earlier, preserves any value of $k$. 
In fact, for the RBS group we have  $\pounds_n^2 f=0$ for any $k$, and it follows from restricting the Weyl transformations to constant scale transformations, whereas for the BMSW group this condition holds only for $k=0$, and it follows from the preservation of the inaffinity.

Another difference is that super-translations and Weyl transformations are canonically defined in the BMSW group, and can be identified as the $T$ and $W$ parameters in affine coordinates. Whereas in RBS, the parameters $T$ and $W$ do not have a universal meaning, but depend on the specific choice of $n$ made. For affine completions, we have the usual geometric interpretation of the symmetry parameters. But for Rindler completions for instance, $T$ is not a global super-translation on all of $\scri$, but only on the patch covered by the $u$ coordinate. In other words, the cross section at $u\to\infty$, which corresponds to a finite affine time $\l$, is \emph{not} moved by an RBS super-translation $T$.

The corresponding formulas for the RBS$_0$ group are obtained setting $C=0$ above, with structure constants
\begin{align}\label{RBS0sc}
	T_{12} = Y_1[T_2] - (1\leftrightarrow 2), \qquad	Y_{12}= [Y_1, Y_2], 
\end{align}
and the semi-direct product structure
\be
{\rm G}^{\sscr RBS_0}:=	\Diff(S) \ltimes^{(n)} \mathbb{R}^{S}.  %:
\ee
Again the group depends on the normal chosen, this time including constant rescalings, so that we have a different group for any compactification, even if they just differ by a constant rescaling. Again, all these groups are isomorphic, because we can realize these changes with non-preserving diffeomorphisms.

Most considerations of RBS apply also to RBS$_0$, one noticeable difference is that $RBS_0$ is a subgroup of BMSW (for vanishing Weyl transformations) for any constant $k$, not only for $k=0$. This can be directly seen setting $C=0$ in \eqref{dxiRBSC}. Notice however that for non-vanishing constant $k$, the super-translations of RBS$_0$ are actually the Weyl transformations of BMSW, as can be seen from \eqref{RBSvsBMSW} using the fact that at constant $k$, $\p_u\propto \l\p_\l$.

It is also interesting to compare RBS$_0$ to gBMS, since they have exactly the same number of generators, but are not isomorphic as Lie algebras.
At any given cross section $S$, we can match the symmetry vector fields using a super-translation (which sets $u=0$ at $S$), then the brackets are related by
\be \label{gbmsbracket}
[\xi_1, \xi_2]_{\sscr gBMS} = [\xi_1, \xi_2]_{\sscr RBS_0} + \f12( T_1 \Dd Y_2 - T_2 \Dd Y_1) \p_u.
\ee

We now discuss two interesting properties of the RBS group: the way it preserves round spheres, and the way it decouples angular divergences.

%-----------------------------------------------------
\subsection{Preserving roundness}
%-----------------------------------------------------

The RBS group includes arbitrary non-trivial transformations of the induced metric -- just like the BMSW group. 
It has however the special property that if the metric describes a round sphere, it will remain round after transformation -- and this is not the case for BMSW, nor gBMS. To see this, let us consider the transformation laws of the induced metric, and of its scalar curvature $\cR$.
Starting from an arbitrary tangent diffeomorphism, with arbitrary anomaly, we have
\begin{align}
& \d_\xi q_{ab} = f\pounds_{n} q_{ab} +\pounds_Y q_{\m\n}+ \D_\xi q_{ab} \eqons 2\Dd_{(a}Y_{b)} +2(kf-\bar\xi^\Om)q_{ab},\\
\label{dxiR} & \d_\xi\cR =f \pounds_n \cR+\pounds_Y\cR +\D_\xi\cR \eqons \pounds_Y\cR +2(\Dd^2+\cR)(\bar\xi^\Om-2kf),
\end{align}
where we used \eqref{defq} and the transformation of the 2d Ricci scalar under conformal transformations.\footnote{One should also keep in mind that the scalar curvature depends also on the foliation, encoded in the anomaly via the commutator $[\D_\xi,\Dd_A]V=(\Dd_Af)\pounds_nV$, see \cite{Rignon-Bret:2024gcx}.}
Specializing these equations to $\bar\xi^\Om$ being $W$, $\Dd Y/2$ and $C$,  we obtain respectively the relevant formulas for BMSW, gBMS and RBS. 
If we restrict attention to Bondi frames, namely we take $q_{ab}=\os q_{ab}$ to be a round sphere of radius $r_\circ$, then $\cR_\circ=2/r^2_\circ$ and $k=0$, and the transformations simplify to 
\begin{align}\label{dxiqround}
& \d_\xi\os q_{ab}  \eqons 2\os\Dd_{(a}Y_{b)} - 2\bar\xi^\Om \os q_{ab},\\
\label{dxiR2} & \d_\xi\cR_\circ  \eqons 2\left(\Dd^2+\f2{r^2_\circ}\right)\bar\xi^\Om.
\end{align}
For BMSW and gBMS the right-hand side of \eqref{dxiR2} is an arbitrary function, whereas for RBS it is constant: the sphere remains round, only its radius can change. For RBS$_0$, the right-hand side vanishes, and the radius is preserved as well.
For BMS on the other hand, both right-hand sides \eqref{dxiqround} and \eqref{dxiR2} vanish, as a consequence of the conformal Killing equation.

We conclude that the RBS group at $k=0$ \emph{preserves round spheres}, unlike full BMSW and gBMS. 
Notice that it does so while transforming the induced metric (to another round sphere metric), with super-rotations in the Diff(S) sense still allowed. 
The situation can be compared with the BMS group, which also preserves round spheres, but in the stricter sense that it preserves a given round sphere without transforming the induced metric, and $Y$ is restricted to be a conformal Killing vector.

The special property of RBS of preserving roundness motivates the reference to spheres in the name of the group. In fact, we were initially led to this group precisely studying the solution space to $\d_\xi \cR=0$ with $\d_\xi q_{ab}\neq 0$, and in our first seminars on these topics (more than two years ago now...) as well as in \cite{Rignon-Bret:2024wlu}, we referred to it as RBS for Round Bondi Spheres. However as we have explained earlier, the group is defined on arbitrary frames, not only round spheres, nor only those satisfying the Bondi condition. In the general case however, the RBS group does not preserve the curvature, and does not coincide with the constant Weyl subgroup of the BMSW group. What characterizes the group in arbitrary frames is rather the existence of a preferred normal, hence including rest-frames in the name seems more appropriate to us.

%-----------------------------------------------------
\subsection{Decoupling angular divergences}
%-----------------------------------------------------

Following the prescription of \cite{Odak:2022ndm}, charges and fluxes for any symmetry group at $\scri$ should be realized selecting a symplectic potential $\th$ that satisfies
\be\label{thcov}
(\d_\xi-\pounds_\xi)\pbi\th=0.
\ee
This implements covariance and guarantees that the Noether currents realize the algebra free of field-dependent cocycles \cite{Rignon-Bret:2024wlu}. Satisfying \eqref{thcov} for the BMS and eBMS groups  is possible \cite{Rignon-Bret:2024gcx}, but for the gBMS and BMSW groups it is currently not known. One difficulty lies in the necessity to renormalize the symplectic structure, a procedure that could break covariance in a non-recoverable way. As we have mentioned earlier, $\pbi\th = \f12\th_{uAB}du\w dx^A\w dx^B$ can be renormalized for both gBMS and BMSW. However, that is not sufficient to attempt implementing \eqref{thcov}, because the Lie derivative can bring in other components of the 3-form $\th$, such as the angular components $\th_{\Om uA}$,\footnote{We refer to them as `angular', because their dual Hodge vector is $\th^A$, as opposed to $\th^\Om$ being dual to $\pbi\th$.} and these can still be diverging after renormalization of $\pbi\th$.

Divergent angular components also imply that the pull-back does not commute with the Lie derivative, even though $\xi$ is tangent to $\scri$. In fact,
\be
\pbi{\pounds_\xi\th} - \pounds_\xi\pbi{\th} = \f12 \eps^{abc}\th_{\Om ab}\p_c\xi^\Om \eps_\scri.
\ee
Since $\xi$ is tangent to $\scri$, this term vanishes, \emph{unless there are divergences}, since in this case the subleading orders of $\xi$ enter the equation. This is precisely the situation with gBMS and BMSW, where both $\th_{\Om uA}$ and $\th_{\Om AB}$ diverge as $\Om^{-1}$. Since $\xi^\Om=\Om\bar\xi^\Om+O(\Om^2)$, with $\bar\xi^\Om=W$ and $\dot W=0$ for the BMSW group, only the angular components contribute, and we have
\be\label{obst2}
\pbi{\pounds_\xi\th} - \pounds_\xi\pbi{\th} =\Om \eps^{BC}\th_{\Om u B}\p_C W\eps_\scri.
\ee
This is $O(1)$, thus hindering the identification of a covariant symplectic potential. Until a solution is found, the RBS group provides a natural work-around, since restricting to constant Weyl transformations, \eqref{obst2} vanishes.
Therefore the RBS group has the special feature that it decouples angular divergences. This could be stated in an alternative but equivalent way that by selecting a preferred frame up to constant rescaling, we only care about covariance under global scale transformations, and this simplifies the task. Indeed as anticipated in \cite{Rignon-Bret:2024wlu} and presented in detail in \cite{RBScharges}, it is possible -- albeit far from trivial, to find a covariant symplectic potential \eqref{thcov} for RBS.

%--------------------------------------------------------------
\subsection{Subgroups of the RBS  group: SRBS and isoRBS}
%--------------------------------------------------------------

We have seen in Section~\ref{secG} that the BMSW boundary conditions can be strengthened to gBMS and BMS, leading to smaller symmetry groups. One may ask whether a similar strengthening can be performed starting from the RBS boundary conditions, and what symmetry group would emerge.

The first restriction we consider is $\d k=0$. Using a constant anomaly $C$ and \eqref{Yk}, it leads to 
\be\label{dxikRBS2}
\d_\xi k=(\pounds_\xi +C)k \eqons \pounds_n\left(kT+\f12\Dd Y\right)+C k =0.
\ee
This equation cannot be solved in a $k$-independent way. 
For vanishing $k$, there is no restriction on the symmetry parameters. For constant but non-zero $k$, the only restriction is $C=0$. For more general $k$, the parameters become field dependent.  To keep universality, or field-independence,  of the residual diffeomorphisms, we restrict attention from now on to constant $k$ and $C=0$. That is, we take RBS$_0$ as symmetry group of constant expansion compactifications, preserving the actual value of the expansion and acting with vanishing anomaly.

The next condition that we consider is to make the volume form  universal:
\begin{align}\label{uuniRBS}
& {\mathfrak u}^{\sscr SRBS}:=\{\eps_\scri,n^\m;n_\m\},\qquad\Leftrightarrow\qquad \d n_\m=\d n^\m =\d\eps_\scri= w_\xi=0.
\end{align}
Since there is no anomaly, the universal structure is preserved by the RBS vector fields with
\be\label{xieps}
\pounds_\xi \eps_\scri=0.
\ee
If we were on a non-null hypersurface, where there is a canonical volume form, this equation would lead to the group of volume-preserving diffeomorphisms.
But on a null hypersurface, the volume form is only defined up to reparametrizations of the normal, specifically conformal transformations in the case of $\scri$. Therefore the volume-preserving diffeomorphism subgroup is the gBMS group, and what we are doing here instead is to select the diffeomorphisms that preserve a \emph{specific} representative of the volume form associated with the given normal. The subgroup so identified is thus normal-dependent.
Notice also that \eqref{xieps} implies
\begin{align}
 (\pounds_\xi\th)\eps_\scri= \pounds_\xi(\th\eps_\scri)=\pounds_\xi\pounds_n\eps_\scri = \pounds_n\pounds_\xi\eps_\scri+\pounds_{[\xi,n]}\eps_\scri =0,
\end{align}
where we used $[\xi,n]=-(\pounds_n f) n$ and $\pounds_n f=0$ from the condition of vanishing anomaly. 
Therefore we are back to the previous discussion for $\d k=0$, that we should restrict to constant $k\eqons \th/2$ in order to derive properties not heavily dependent on the specific point in phase space chosen.\footnote{The same conclusion is reached initially allowing $\d k\neq 0$ and $C\neq 0$. In this case
\begin{align}\nn
 (\pounds_\xi\th+C\th)\eps_\scri = \pounds_\xi(\th\eps_\scri)=\pounds_\xi\pounds_n\eps_\scri  =\pounds_n\pounds_\xi\eps_\scri+\pounds_{[\xi,n]}\eps_\scri =C\th\eps_\scri-C\th\eps_\scri=0,
\end{align}
 and we arrive at the same equation as \eqref{dxikRBS2}.
}
Having done so, \eqref{xieps} gives
\be\label{TtoY1}
kT =-\f1{2} \Dd Y.
\ee
Both sides are time independent. It is also straightforward to check that the algebra closes, with structure constants \eqref{RBS0sc} restricted to satisfy \eqref{TtoY1}.
For $k=0$, we are restricting the sphere diffeomorphisms to the area-preserving ones, which we denote SDiff$(S)$, and the super-translations are arbitrary. For constant but non-zero $k$, we interpret \eqref{TtoY1} as an equation determining $T$ so that even if any $\Diff(S)$ is allowed, the super-translation off-sets the deformation and restores the original volume form of the given normal. In other words, the equation provides a non-trivial (and field-dependent) embedding of Diff$(S)$ in Diff$(S)\ltimes\R^S$. 

Finally, we can add the universality of the induced metric
\begin{align}\label{uCarr}
{\mathfrak u}^{\sscr isoRBS}:=\{q_{\m\n},n^\m;n_\m\} \qquad \Leftrightarrow \qquad \d n_\m=\d n^\m = \d q_{\m\n} = w_\xi=0.
\end{align}
Preserving these conditions requires 
\be
\pounds_\xi q_{ab}=0,
\ee
namely isometries of the induced metric, hence the label `iso'. The last equation can be written using \eqref{liexig}, and splitting it into trace and trace-free parts. 
The trace part gives again \eqref{TtoY1}, while the trace-free part gives
\be
\Dd_{\la a}Y_{b\ra}=0.
\ee
The solutions are thus conformal Killing vectors constrained to satisfy \eqref{TtoY1}.
For $k=0$, the solution is the Killing group of the induced metric (that is, SO(3) if $q$ is round, and SO(2) if it is axially symmetric), with super-translations left arbitrary. 
This can be recognized as the Carroll group studied in \cite{Duval:2014uva}. Therefore \eqref{uCarr} with $k=0$ provides a notion of universal structure whose symmetry group is the Carroll group.
For constant but non-zero $k$, the same group $\SL$ of conformal Killing vectors is embedded non-trivially in Diff$(S)\ltimes\R^S$. 

The resulting groups are thus:
\be
    \centering
    \renewcommand{\arraystretch}{1.5}
    \begin{tabular}{|c|c|c|}
        \hline
        Group & $k=0$ & $k=\mathrm{const.}\neq 0$ \\
        \hline
        SRBS
        & $\mathrm{SDiff}(S^2)\ltimes\mathrm{ST}$
        & $\mathrm{Diff}(S^2)$ \\
        isoRBS
        & $\SO(3)\ltimes\mathrm{ST}$
        & $\SL$ \\
        \hline    \end{tabular}
\label{SRBS}   \ee
Notice that they are not isomorphic. The reason why the RBS groups for different $k$ are isomorphic but the SRBS and isoRBS subgroups are not, is that a non-preserving 3d diffeomorphism $u\to u'$ can be used to change $k$, but it is not sufficient to change also the volume form or induced metric, which requires an independent conformal transformation. 

The results of this Section are summarized in Table~\ref{TableRBS}.

\begin{table}[H]
\renewcommand{\arraystretch}{1.3}
\begin{center}\begin{tabular}{|l|l|l|l|}\hline
\emph{restriction} & \emph{solution} & \emph{resulting group} & \emph{name used in the text}\\\hline&&&\\
$\pounds_\xi n_\m  = 0$ \qquad\qquad\qquad& {\rm any} & Diff$(\scri)$ & \\
$\pounds_\xi n^\m  = 0$ & $\bar\xi^\Om=\pounds_n f = \pounds_n Y^\m=0$ & $\Diff(S)\ltimes\R^S$ & RBS$_0$ \\
$\pounds_\xi k =0$& $\p_ak=0$ \qquad \qquad& $\Diff(S)\ltimes\R^S$ & RBS$_0$\\
$\pounds_\xi \eps_\scri = 0$ & $ \f12\Dd Y+k T=0$ & see \eqref{SRBS} & SRBS \\
$\pounds_\xi q_{ab} = 0$ & $ \Dd_{(a}Y_{b)}=0$ & see \eqref{SRBS} & isoRBS \\
$\pounds_\xi\hat g_{\Om\m} = 0$ & $\bar\xi^\m=\bar\xi^\m(\xi_{|_\scri})$ & extension fixed & \\\hline
\end{tabular}\end{center}
\renewcommand{\arraystretch}{1}
\caption{\label{TableRBS}\emph{\small{Restrictions on the symmetry vector fields coming from the different boundary conditions if we require vanishing anomaly, namely actual isometries as opposed to conformal ones.
}}}
\end{table}

\begin{figure}[h!]
\centering 

\begin{tikzpicture}[
  >=stealth,
  node distance=1.5cm and 2cm,
  every node/.style={draw=none, anchor=center, align=center},
  every path/.style={->}
]

% First row
\node (nmu) at (0, 2) {$[n_\mu, n^\mu, k]$};
\node (bmw) [right=of nmu] {BMSW};
\node (rbs) [right=of bmw] {RBS};
\node (nmuc) [right=of rbs] {$[n_\mu, n^\mu]_c$};
\node (nmuonly) at ($(nmu) + (0,1.8)$) {$[n_\mu, n^\mu]$};
\node (diff) at ($(bmw)!0.5!(rbs) + (0,3)$) {Diff($\scri$)};
\node (nu) at ($(bmw)!0.5!(rbs) + (0,1.8)$) {NU};

% Second row
\node (gbs) [below=of bmw] {gBMS};
\node (uni) [below=of rbs] {SRBS};
\node (epsi) [left=of gbs] {$[n_\mu, n^\mu, \epsilon_{\scri}]$};
\node (rbs0) at ($(rbs)!0.5!(uni) + (1,0)$) {RBS$_0$};
\node (nmu_rbs) [right=1cm of rbs0] {$n_\mu, n^\mu$};
\node (epsi2) [right=of uni] {$n_\mu, n^\mu, \epsilon_{\scri}$};

% Third row
\node (bms) [below=of gbs] {BMS};
\node (carroll) [below=of uni] {isoRBS};
\node (qab) [left=of bms] {$[n_\mu, n^\mu, q_{ab}]$};
\node (qab2) [right=of carroll] {$n_\mu, n^\mu, q_{ab}$};

% New arrows
\draw[->] (diff) -- (nu);
\draw[->] (nu) -- (bmw);
\draw[->] (nu) -- (rbs);

% Original arrows
\draw[->] (bmw) -- (gbs);
\draw[->] (gbs) -- (bms);
%\draw[->] (bms) -- (carroll);
\draw[->] (rbs) -- (uni);
\draw[->] (uni) -- (carroll);
\draw[->] (rbs) -- (rbs0);
\draw[->] (rbs0) -- (uni);

% Dashed arrows
\draw[->,dashed, red] (bmw) -- (rbs);
\node[above] at ($(bmw)!0.5!(rbs)$) {\textcolor{red}{$k=0$}};

\draw[dashed, red] (gbs) -- (uni);
\node[above] at ($(gbs)!0.5!(uni)$) {\textcolor{red}{$k=0$}};

\draw[dashed, red] (bms) -- (carroll);
\node[above] at ($(bms)!0.5!(carroll)$) {\textcolor{red}{$k=0$}};

\end{tikzpicture}
\caption{\label{Figschema}
\small{\emph{Chains of group relations. The relations of the downward arrows are obtained strengthening the universal structures as shown on the side
(recall that $k$ is automatically universal when the volume form is added). The relations of the red, dashed arrow correspond to strengthening the universal structure from the ones on the left to the ones on the right, for $k=0$. }} }
\end{figure}
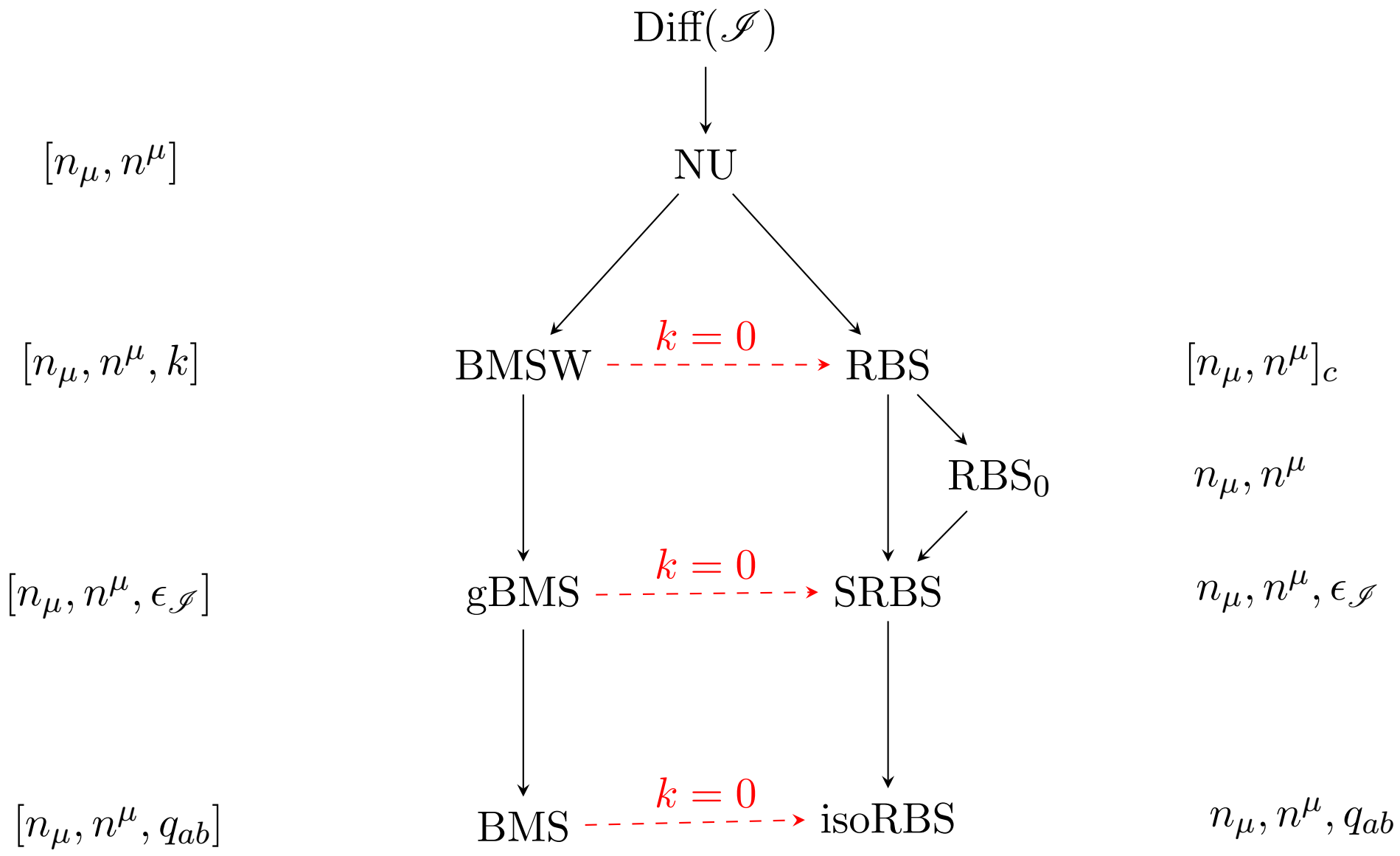

%-----------------------------------------------------
\section{Comparison with physical null hypersurfaces and horizons}\label{secFinite}
%-----------------------------------------------------

Writing the universal structures in the form of the boundary conditions (\ref{uBMS}--\ref{uBMSWe2}) makes it very simple to draw a parallel with the corresponding analysis done for general null hypersurfaces in the physical spacetime, where similar boundary conditions have been studied, see e.g. \cite{Donnay:2015abr,Donnay:2016ejv,Chandrasekaran:2018aop,Grumiller:2019fmp,Adami:2021nnf,Odak:2023pga,Chandrasekaran:2023vzb}.
Some care is however needed, because (\ref{uBMS}--\ref{uBMSWe2}) hides the precise nature of the equivalence class, which is different in the two cases: at finite distance we rescale only the normal, whereas at $\scri$ we rescale the normal and the induced metric in tandem.
There are nonetheless matching symmetry groups, with the same algebra but different action. 
In this section we explain why this is the case, and also why the matching holds only for the first three levels of (\ref{uBMS}--\ref{uBMSWe2}), whereas the analogue of the gBMS group cannot arise for physical null hypersurfaces. We then conclude with a derivation of the AKKL group for the special case when the null hypersurface is a non-expanding horizon.

Let us denote the normal in the finite distance case $l_\m$, to mark the distinction with $\scri$, and let us parametrize it 
as $l_\m=\p_\m\Phi$, where $\Phi=0$ locates the null hypersurface in the physical spacetime.\footnote{We make this choice for simplicity of comparison with $\scri$, but everything in the following holds also for the most general parametrization $l_\m=N\p_\m\Phi$, with $\bar\xi^\Phi $ replaced by the anomaly $w_\xi =\bar\xi^\Phi -\D_\xi \ln N$, and the extension is fixed by $\bar\xi^\Phi=-\pounds_l f+\d_\xi\ln N$.}
This field is non dynamical, hence $\d\Phi=0$ and the anomaly is now $\D_\xi\Phi = -\pounds_\xi\Phi=\xi^\Phi.$ We restrict to tangent diffeomorphisms, and denote as before with a bar the first-order extension of the vector fields: $\D_\xi l_\m = -\pounds_\xi l_\m = -\bar\xi^\Phi l_\m$ is the anomaly of the normal, and corresponds to the infinitesimal version of the behaviour under the rescaling $l_\m\to Al_\m$. In the finite distance case conformal transformations don't occur, and the relevant notion associated with $A$ is that of a \emph{boost weight}.

The main difference with $\scri$ is that a reparametrization of $\Phi$, or a rescaling of $l_\m$, do not change the induced metric, hence the covariant and contravariant normals change in the same way. This affects also the transformation of the inaffinity under rescaling:
\begin{align}\label{uscN}
& (l_\m,l^\m,k)\to \big(Al_\m,Al^\m,A(k+\pounds_l \ln A)\big), \\
& \label{anoN}
\D_\xi l_\m = -  \bar\xi^\Phi \, l_\m, \qquad \D_\xi l^\m = -  \bar\xi^\Phi \, l_\m, \qquad \D_\xi k = -(\pounds_l +k)\bar\xi^\Phi.
\end{align}
Let us compare these transformations to the ones at $\scri$, which we report here for convenience, 
\begin{align}\label{usI2}
& (n_\m,n^\m,k)\to \big(\om n_\m, \om^{-1}n^\m,\om^{-1}(k+\pounds_n\ln\om)\big), \\
& \D_\xi n_\m = - \bar\xi^\Om \, n_\m, \qquad \D_\xi n^\m = \bar\xi^\Om \, n_\m, \qquad \D_\xi k = -(\pounds_n - k)\bar\xi^\Om.
\end{align}
Mathematically, the only difference is in two minus signs. Conceptually, the difference is that at finite distance we have full rescaling freedom, or boost freedom,\footnote{As it is the result of a Lorentz boost of the NP tetrad along the $l$ direction.} whereas at $\scri$ the boost freedom is completely fixed choosing the gradient of the conformal factor as preferred normal, a procedure which however introduces the conformal freedom. 

The equivalence of deriving the finite-distance symmetry groups using boundary conditions or universal structures was already established in \cite{Chandrasekaran:2018aop,Odak:2023pga}, and we will go quickly over it, referring to those papers for more details. Our main goal here is just the comparison with $\scri$. 
From \eqref{uscN} we see that the analogue at finite distance of (the last three entries of) the hierarchy of boundary conditions \eqref{ustobc} is
\begin{subequations}\label{usN}\begin{align}
& {\mathfrak u}^{\cN}:= \{l_\m \sim Al_\m\} \hspace{4.9cm}\quad : \quad   \d l_\m\eqonN 0.\label{usN0} \\
& {\mathfrak u}^{l}:= \{(l_\m,l^\m)\sim(Al_\m,Al^\m)\}  \hspace{3.25cm}\quad : \quad   \d l_\m=\d l^\m\eqonN 0,\label{usN1}\\
& {\mathfrak u}^{\sscr CFP}:= \{(l_\m,l^\m,k)\sim(Al_\m,Al^\m,A(k+\pounds_l \ln A)\} \quad : \quad  \d l_\m=\d l^\m=\d k\eqonN 0,\label{usN2}
\end{align}\end{subequations}
where the label $l$ stands for `little group of the null-geodesic congruence spanned by $l$', and CFP for \cite{Chandrasekaran:2018aop}.
Using the anomalies \eqref{anoN}, we find 
\begin{align}
& \d_\xi l_\m  = (\pounds_\xi -\bar\xi^\Phi) l_\m=0, \\
& \d_\xi l^\m  = (\pounds_\xi-\bar\xi^\Phi)l^\m=0, \\ 
& \d_\xi k= \pounds_\xi k  -(\pounds_l+k)\bar\xi^\Phi =0.
\end{align}
Written in this way, it is easy to see that the diffeomorphisms that preserve the boundary conditions can be also derived as the conformal isometries of the universal structure \eqref{uscN}. Next, we quickly review the solutions.
The first equation is trivial for tangential diffeomorphisms, hence the symmetry group is the full Diff($\cN$). For the second, we introduce a dual rigging vector, this time denoted $n_\m$, and decompose as before
\be\label{xiCFP}
\xi=fl+Y, \qquad n_\m Y^\m=\pounds_l n_\m=0.
\ee
The second equation is then solved by  
\be\label{dxiN2}
\bar\xi^\Phi = -\pounds_l f \qquad \pounds_l Y^\m=0,
\ee
whose solutions describe the `little group' of diffeomorphisms preserving the $l$ congruence, namely $G^{l}=\Diff(S)\ltimes\Diff(\R)^S$. This is also called group of Carrolian diffeomorphisms \cite{Duval:2014lpa,Ciambelli:2018xat}. Notice that it is the same as the NU group at $\scri$: indeed, \eqref{dxiN2} are the same conditions found at $\scri$, the only difference being that the `perpendicular' first-order extension is fixed with an opposite sign, which has no impact on the nature of the symmetry group. The third equation gives, using \eqref{dxiN2},
\be\label{dxikN}
\pounds_l^2 f + \pounds_l(fk) + \pounds_Y k=0,
\ee
whose solutions span the CFP group $G^{\sscr CFP}=\big(\Diff(S^2)  \ltimes \mathbb{R}_W^{S}\big) \ltimes \mathbb{R}_T^{S}$.
Comparing with the analogue equation at $\scri$, given by \eqref{dxik2}, we see that it is the same up to a flip in the sign of $k$ flipped. 
This however does not lead to any difference in the solutions, because it is the same different sign that appears in the map to affine vectors, 
\be\label{ktoA}
k=-\pounds_n \ln A, \qquad k=\pounds_n\ln\om.
\ee
Therefore the solution of the equation is exactly \eqref{fBMSW}, with $\om$ replaced by $A$ satisfying \eqref{ktoA}.
We conclude that the CFP symmetry group with arbitrary $k$ is the same as the BMSW group at $\scri$ on time-dependent frames.
This conclusion could also have been anticipated observing that the solutions are manifestly the same for $k=0$, and that the $k\neq 0$ case can be achieved with a field-independent rescaling of the normal. Then the homogeneous equations $\d n_\m=\d n^\m=0$ and $\d n_{\circ \m}=\d n_\circ^\m=0$ are obviously equivalent, and 
$\d k=0$ is also equivalent to $\d k_\circ=0$ if $\d n^\m=0$.

We have shown that the first three layers of boundary conditions at $\scri$ can also be imposed on physical null hypersurfaces, in the form \eqref{usN}, and give exactly the same symmetry groups. 
The reason for the equality is that these boundary conditions are purely kinematical, that is, they can always be implemented via coordinate choices, on any null hypersurface.
The group \emph{action}, on the other hand, is different. 
The next sets in the hierarchy at $\scri$ involve the induced volume and induced metric. But at finite distance these are dynamical quantities, and cannot be fixed without significantly restricting the solution space. In fact, even if one consider smaller solutions spaces, there is no equivalent of the gBMS group as a universal symmetry group.

%-----------------------------------------------------
\subsection{No gBMS at finite distances}
%-----------------------------------------------------

To investigate the possibility of smaller symmetry groups at finite distance, let us first recall some details about geometric relations on a physical null hypersurfaces. Following the conventions of \cite{Odak:2023pga}, we have 
\be\label{volN}
d\eps_S=\th\eps_\cN, \qquad i_l\eps_\cN=\eps_S,\qquad \pounds_l\eps_\cN=\th\eps_\cN,
\ee
from which we deduce the following useful identities\footnote{These can all easily be derived using exterior calculus. Possibly the only one that may require some care, or help from an explicit coordinate expression, is 
\begin{align}\nn
di_Y\eps_S&=\p_v(Y^C\eps_{CB})dv\w dx^B+\p_A(Y^C\eps_{CB})dx^A\w dx^B = -\th i_Y \eps_\cN+\Dd Y\eps_S,
\end{align}
where in the first equality we used $l=\p_v$, $\eps_\cN=\f12\sqrt qdv\w dx^A\w dx^B$ and $i_l\eps_S=0$, and in the second
$\p_vY^C=\pounds_l Y^C=0$.}
 for \eqref{xiCFP}:
\begin{align}\nn
& \pounds_\xi\eps_\cN = (\th f+\pounds_l f+\Dd Y)\eps_\cN, \qquad \pounds_\xi \eps_S= (\th f+\Dd Y)\eps_S, 
\qquad i_\xi\eps_\cN = f\eps_S+n\w i_Y\eps_S, \qquad i_\xi\eps_S = i_Y\eps_S,\\
& \pounds_Y\eps_\cN = \Dd Y\eps_\cN, \qquad \pounds_Y \eps_S= \Dd Y\eps_S, \qquad
i_Y\eps_\cN = -n\w i_Y\eps_S.
\end{align}
We also recall the anomalies of these quantities,
\be\label{anoVolN}
\D_\xi\eps_S = 0, \qquad \D_\xi\eps_\cN = w_\xi\eps_\cN, \qquad \D_\xi\th = -w_\xi\th.
\ee

At finite distance we no longer have the on-shell proportionality of $k$ and $\th$. The inaffinity remains a kinematical quantity (not to be confused with the surface gravity, more on this in Section~\ref{}), but the expansion is a dynamical and independent quantity. Restricting it would require an additional boundary condition, which cannot be universal, given the dynamical nature of $\th$. Similar non-universal boundary conditions could be imposed on the volume or area forms, in a similar spirit to what is done for the gBMS group at $\scri$. As we see from \eqref{volN}, the main independent variation is $\d\eps_\cN$, and $\d\th$ and $\d\eps_S$ are determined from it and $\d l^\m=0$. So let us first consider the possibility of strengthening the CFP boundary conditions adding 
\be\label{dvoldarea}
\d\eps_\cN=0 \quad \Rightarrow\quad \d\eps_S=\d\th=0.
\ee
The diffeomorphisms preserving this boundary condition have to satisfy
\be
\d_\xi \eps_\cN = (\th f+\pounds_l f+\Dd Y+w_\xi)\eps_\cN=0,
\ee
and using \eqref{dxiN2} we conclude that
\be\label{thfDY}
\th f+\Dd Y=0.
\ee
These are the volume-preserving diffeomorphisms (namely, the Lie derivative preserves the volume form up to a rescaling of the normal).
They close under Lie bracket and form a group, but \emph{field-dependent}. In other words, the group changes as we change configuration in the phase space.
Furthermore, because $\th$ is independent of $k$ in the physical spacetime, one has to check compatibility of this equation with the one coming from $\d_\xi k=0$. Consider first \eqref{thfDY} alone, with $f$ arbitrary. In the phase space points with $\th=0$, the group is SDiff$(S)\ltimes \Diff(\R)^S$, and adding $\d_\xi k=0$, it reduces to the area-preserving CFP group $\big({\rm SDiff}(S^2)  \ltimes \mathbb{R}_W^{S}\big) \ltimes \mathbb{R}_T^{S}$, again field-dependent.
For $\th\neq 0$, the area element is already changing with a vertical diffeomorphism $f$, and the equation selects the non-area-preserving diffeomorphism $\Dd Y=-\th f$ compensating this change. In this configuration, a solution satisfying also $\d_\xi k=0$ may not exist.
We conclude that there is no analogue of the universal gBMS group that can be identified at finite distances, and if symmetry groups exist in specific cases, they are $\th$-dependent.

Replacing $\d\eps_\cN=0$ with $\d\eps_S=0$ or $\d\th=0$ leads to similar conclusions. In fact, $\d_\xi\eps_S=0$ gives the same equation \eqref{thfDY} because of the time-independence of $Y$ imposed by the boundary conditions on the normal, and $\d_\xi\th=0$ gives the slightly weaker $\pounds_l(\th f+\Dd Y)=0$, as can be easily seen using the anomaly of $\th$ and $\pounds_l\Dd Y=Y[\th]$, so again field-dependent solutions.

A similar field-dependence occurs if we replace the boundary condition $\d k=0$ with a Robin-type 
\be\label{Robin}
\d( \th+\a k) = 0, \qquad \a\in\R.
\ee
The diffeomorphisms preserving this boundary condition must satisfy
\be
\d_\xi(\th+\a k)=(\pounds_\xi-w_\xi)(\th+\a k)-\a \pounds_l w_\xi =0,
\ee
which is manifestly field-dependent. An exception occurs if we work in a specific fixed gauge, such that $\th+\a k=0$. In this case the solution is 
$\pounds_l w_\xi=-\pounds_l^2 f=0$, which is `universal', in the sense of being the same in the whole phase space, but only thanks to a field-dependent fine-tuning of the coordinates. It follows that the vector fields always have the form
\be
\xi = (T+vW)\p_v+Y,
\ee
regardless of whether $v$ is affine or not: all that matters is that the inaffinity of $\p_v$ matches $-\th/\a$. This construction therefore reproduces one key feature of the RBS group at finite distances, namely $\ddot f=0$ regardless of the value of $k$, and corresponding to having a preferred representative.

Continuing with the investigation of boundary conditions restricting the dynamics, one could consider also $\d q_{ab}=0$. Since $q_{\m\n}$ is fully dynamical and anomaly-free, a symmetry group exists only if $q_{ab}$ is isometric. This is the case studied for instance in axi-symmetric isolated horizons \cite{Ashtekar:2001is}. There exists however an interesting intermediate situation in which the dynamics is restricted to describe ``stationary" null hypersurfaces, namely with no radiation crossing them, but arbitrary radiation in a neighbourhood, and still there is an infinite-dimensional symmetry group: the AKKL group, that we discuss next.

\subsection{Radiative symplectic potential from conformal polarization}

Taking the value $\a=2$ in \eqref{Robin} has a special connotation. In this case the universal structure is
\be
 {\mathfrak u}^{\sscr rad}:= \{(l_\m,l^\m,2k+\th)\sim(Al_\m,Al^\m,A(2k+\th+2\pounds_l \ln A)\}  \qquad : \quad   \d l_\m=\d l^\m = \d(\th+2k)\eqonN 0,\label{usNalt}\\
\ee
and with these boundary conditions,
\be
\pbi{\th}^{\sscr EH}=\f1{16\pi}\s^{ab}\d q_{ab} \eps_\cN+\f1{16\pi}\d(\th\eps_\cN),
\ee 
namely one gets a purely-radiative spin-2 symplectic 2-form
\be
\pbi{\om}^{\sscr EH}=\f1{16\pi}\d(\s^{ab}\eps_\cN)\cw\d q_{ab}. 
\ee
We can select a preferred symplectic potential that satisfies the stationarity condition :
\be\label{thrad}
\th^{\sscr rad}=\f1{16\pi}\s^{ab}\d q_{ab} \eps_\cN,
\ee 
and it corresponds to the $(b=0,c=1)$ conformal polarization of \cite{Odak:2023pga}. 

We also remark that \eqref{thrad} can be obtained also starting from the $(b=2,c=2)$ Dirichlet polarization and adding the gauge fixing condition $\th+2k=0$.
This is the `dressing time' construction of \cite{Ciambelli:2023mir}, where the anomaly in the charges associated with the $b=2$ choice is dealt with by working in a fixed gauge once and for all.

From the perspective of comparing the physics of $\scri$ with that of a null hypersurface in the bulk, the interesting feature of \eqref{thrad} is to reproduce on a physical null hypersurface the property of the Ashtekar-Streubel symplectic potential at $\scri$, which is also purely radiative:
\be
\th^{\sscr AS}=-\f1{16\pi}N^{ab}\d \s_{ab} \eps_\scri.
\ee

%-----------------------------------------------------
\subsection{The AKKL group}
%-----------------------------------------------------

In this Section, we first review the original construction of the AKKL group \cite{Ashtekar:2021wld}, motivating the universal structure and resulting symmetry group, and then we show how it can be derived with our general procedure by specializing the CFP boundary conditions. 

In vacuum, a NEH is a null hypersurface with topology $\R\times S^2$ and vanishing shear and expansion.\footnote{In the presence of matter, the definition is slightly more restrictive than shear and expansion free, see \cite{Ashtekar:2021wld} for details.} As already discussed in Section~\ref{}, the induced metric on a shear-free null hypersurface is the pull-back of a 2d space-like metric, which is in turn conformally equivalent to a unit-round sphere. Vanishing expansion then implies that the conformal rescaling is time-independent. Therefore, the induced metric on a NEH can always be written as
\be
q_{ab}=e^{2\psi}\os q_{ab},
\ee
where $\pounds_l \psi=0$, and the curvature of $\os q_{ab}$ is $\cR_\circ=2$. 
Notice that there is an equivalence class of round spheres, $\os q_{ab}\sim\os\om^2\os q_{ab}$, where $\os\om$ is a conformal isometry.
The symmetry group of this equivalence class satisfies
\be\label{AKKLxi1}
\pounds_\xi \os{q}_{ab}=2\os\phi\, \os q_{ab}.
\ee
Thanks to the time-independence of the metric, the solution has arbitrary $f$, and $Y$ satisfying
\be
\pounds_l Y=\os\Dd_{\la a}Y_{b\ra}=0, \qquad \f12\os\Dd Y=\os\phi.
\ee
These are the conformal Killing vectors of the sphere, hence the resulting group so far is $\SL\ltimes \Diff(\R)^S$. 
This is not yet the AKKL group, which is smaller, and motivated restricting the choice of normals, as follows. 

The Hajicek 1-form $\eta_a$ of a NEH with affinely parametrized normal is constant in time: $\pounds_l \eta_a=0$, as can be immediately seen from the Damour equation. It is then possible to restrict the rescaling freedom of the normal requiring $k=0$ and a \emph{purely magnetic} $\eta_a$ (namely divergence-free, $q^{ab}\na_a\eta_b=0$ throughout the hypersurface). Since under class III we have $\eta_a\to\eta_a+q_a^b\p_b\ln A$, the only freedom left is \emph{constant} rescalings of the normal. Let us denote this restricted equivalence class by $[l^a]:=\{l^a\sim c l^a\}$, with $c\in\R^+$.
Constancy of $\eta_a$, and more in general of both intrinsic and extrinsic geometry of a NEH (in this sense, NEHs are `in equilibrium'), gives rise to an infinite set of conserved quantities, which can be conveniently described in terms of multipoles of the magnetic $\eta_a$ and of $\phi$.
Since any rescaling of the normal introduces an electric part in $\eta_a$, it is possible to fit both sets of multipoles in a unique $\os\eta_a$, the one associated with the rescaled vector 
\be\label{defosl}
\os l^a:=e^\psi l^a, \qquad \os\eta_a = \eta_a - q_a^b\p_b \psi=-\eps_a{}^b\p_b B+\p_b E,
\ee 
where $E$ and $B$ are the electric and magnetic components.\footnote{As shown in \cite{Ashtekar:2021wld}, both sets can be described in terms of an NP scalar of an adapted tetrad via
\be
\f\L6-\Psi_2=\f12\left(1+\os\Dd^2E + i\os\Dd^2B\right).
\ee
The constant $l=0$ mode of $\re\Psi_2$ is uniquely determined by the topology of $S$, and a similar term would appear in the imaginary part if we were to consider NUT charges as well.}
Notice that both $l^a$ and $\os l^a$ are affine.
The problem with this nice construction is that it is not preserved by arbitrary vertical diffeomorphisms. These mix the sets of multipoles in a way that makes it impossible to distinguish the shape from the angular momentum. The only diffeomorphisms that preserve the multipole decomposition are those that 
preserve the relation \eqref{defosl} between $\os l^a$ and the special $l^a$'s with  purely magnetic $\eta_\m$. Therefore, the only allowed transformations are those induced by $\psi$, up to a constant:
\be\label{AKKLxi2}
\pounds_\xi\os l^a=-(\os\phi+C)\os l^a, \qquad C\in\R.
\ee
With this additional restriction, we obtain 
\be
\pounds_{\os l} f=\os\phi+C, \qquad \pounds_{\os l}^2 f=0,
\ee
hence
\be\label{xiAKKL}
\xi = \left(\os T+\os v(\os\phi+C)\right)\os l +Y =  \left(T+\os v(\os\phi+C)\right)\os l +\os\eps^{AB}\p_B\os\chi - \os\Dd^A\os\phi,
\ee
where $\os l=\p_{\os v}$, and in the second equality we introduced the rotation and boost decomposition\footnote{There is a sign difference with \cite{Ashtekar:2021wld}, but this was a typo in that paper, later corrected in \cite{Ashtekar:2024bpi}.}
\be
Y^A = \os\eps^{AB}\p_B\os\chi +\os\Dd^A\b, \qquad \os\Dd Y=\os\Dd^2\b=-2\b=2\os\phi.
\ee
The vectors \eqref{xiAKKL} span the symmetry group of NEHs with a multipole decomposition,
\be\label{GAKKL}
G^{\sscr AKKL} = (\SL\ltimes \R)\ltimes\R^S_T.
\ee
Summarizing, the space of  solutions containing a NEH can be equipped with the universal structure
\be
{\mathfrak u}^{\sscr AKKL} : \{([\os{l}],\os{q}_{ab})\sim(\om^{-1}[\os{l}],\om^2\os{q}_{ab})\},
\ee
and the isometry group of this universal structure is the AKKL group \eqref{GAKKL}, whose vector fields satisfy \eqref{AKKLxi1} and \eqref{AKKLxi2}, and can be parametrized as in \eqref{xiAKKL}.

Before proceeding, let us notice that we can also rewrite \eqref{xiAKKL} in terms of $l=\p_v$. This can be done using the formulas \eqref{fcirc},  now specialized to the simpler case in which the conformal transformation is time-independent, and both initial and final coordinates are affine:
\be
\os l=\p_{\os v}=e^{\psi} l=e^{\psi}\p_{v}, \qquad \f{\p v}{\p\os v}=e^\psi, \qquad v=\os v e^\psi.
\ee
This gives
\be\label{Ypsi}
Y[v]=vY[\psi], \qquad Y[\psi] = \f12(\Dd Y-\os\Dd Y),
\ee
and
\be
f'=\om^{-1}f+Y[v] = e^\psi f+vY[\psi] = e^\psi T+v(\os\phi+C+Y[\psi]) = e^\psi T + v(\phi+C).
\ee
It follows that 
\be\label{xiAKKLell}
\xi = \left(e^\psi T+v\left(\f12\Dd Y+C\right)\right)l +Y,
\ee
in terms of the physical metric as opposed to the universal metric. The map is thus
\be\label{flips}
\xi = f l+Y=\os f\os l +Y,\qquad 
\pounds_{l} f =\pounds_{\os l} \os f+Y[\psi], \qquad \g\pounds_l Y= \os\g\pounds_{\os l}Y^a=0.
\ee

We now describe how the AKKL group fits in our general formalism, and can be derived `nesting' additional boundary conditions in the CFP universal structure.
The first step is to identify the boundary conditions. We take them to be in the CFP class, with the further specialization of being an affinely parametrized NEH, hence there exists a  universal $\os q_{ab}$:
\be\label{usAKKLbc}
{\mathfrak u}^{\sscr AKKL}:\qquad \d l_\m=\d l^a =\d k=\d \os q_{ab}=0, \qquad \s_{ab}=\th=k=0.
\ee
Notice that we do not require universality of $\os l$, in the light of \eqref{defosl}.
The second step is to identify the relevant anomalies. As pointed out earlier, 
%Notice that 
there is an equivalence class (under conformal isometries) of round spheres, hence $\psi$ is a functional of both the dynamical metric, and the background choice of round sphere metric. For this reason we expect it to have an anomaly, and this can in fact be easily computed. We start from the induced metric, which is fully physical hence has zero anomaly, and plug in its relation to $\os q_{ab}$, which is on the other hand a pure background field:
\be\label{DxiqNEH}
0= \D_\xi q_{ab} = 2\D_\xi \psi \, q_{ab} +e^{2\psi}\D_\xi\os q_{ab}= 2\D_\xi \psi \, q_{ab} - e^{2\psi}\pounds_\xi\os q_{ab},
\ee
where we used the boundary condition $\d_\xi \os q_{ab}=0$.
Taking the trace and using the time-independence of the round metric, we identify the anomaly
\be\label{anopsi}
\D_\xi \psi = \f12\os\Dd Y.
\ee
We could have equivalently arrived at \eqref{anopsi} from the field-space transformation of the metric, 
\be
\d_\xi q_{ab} = \pounds_\xi q_{ab} = 2\Dd_{(a}Y_{b)} = 2\d_\xi \psi\, q_{ab},
\ee
from which it follows that
\be
\d_\xi \psi = \f12\Dd Y = \pounds_\xi\psi +\D_\xi\psi = \pounds_Y\psi +\f12\os\Dd Y.
\ee
This equation confirms \eqref{anopsi}. It also allows us to derive the second of \eqref{Ypsi}, namely
%This means that
%\be
%Y[\psi] = \f12(\Dd Y-\os\Dd Y),
%\ee
%which is indeed what expected from 
the expected behaviour of the covariant derivative under conformal transformations.
We also see from these equations that
\be
\pounds_\xi q_{ab} = \Dd Y q_{ab}, \qquad \pounds_\xi \os q_{ab} = \os \Dd Y \os q_{ab},
\ee
%Whereas the trace-free part of \eqref{DxiqNEH} gives
whose trace-free parts give
\be
\Dd_{\la a}Y_{b\ra}=\os\Dd_{\la a}Y_{b\ra}=0.
\ee
This restricts the $Y$'s to be time-independent and CKVs. At this stage the symmetry group is $\SL\ltimes \Diff(\R)^S$.

It remains to restrict the vertical direction. The CFP boundary conditions with $k=0$ imply $\ddot f=0$, hence $\D_\xi l^a=\pounds_{l} f \, l^a$ is a time-independent rescaling, but otherwise arbitrary. As mentioned earlier, such diffeomorphisms do not preserve the multipolar decomposition of \cite{Ashtekar:2021wld}. In order to preserve it, we restrict them 
%\note{but this is probably not even necessary, the conditions are so strong that they will impose it automatically... anyways, let us assume it, for consistency. We know $\d_\xi l^a=0$ gives time-independence of $Y$, but this is already the case, so this condition is trivially satisfied. 
%}
%The problem is that such (time-independent but otherwise arbitrary) rescaling is that they spoil the electric/magnetic decomposition of $\eta_\m$, thereby preventing any meaningful identification of `shape' and `angular momentum' multipoles. The only way to preserve the multipole structure of \cite{Ashtekar:2021wld} is to restrict the allowed diffeomorphisms 
so that the only rescaling of $l^a$ is the one associated with conformal isometries, up to constants at most. That is, we require
\be\label{anolAKKL}
\D_\xi l^a=\pounds_{l} f \, l^a = \left(\f12\Dd Y+C\right)l^a.
\ee
It follows that $\pounds_l f = \f12\Dd Y+ C$, or equivalently $\pounds_{\os l}\os f = \f12\os\Dd Y+ C$, thanks to (the second of) \eqref{flips}.
Pairing this with the time-independence of $Y$ already established, we recover \eqref{AKKLxi2}, hence the vector fields \eqref{xiAKKL}, and the AKKL group. 

Equivalently, we could phrase the derivation in terms of $\os l$. From \eqref{anolAKKL} we have
\be\label{anoellnot}
\D_\xi \os l^a = \D_\xi \psi \os l^a +e^\psi \D_\xi l^a = (\f12\os\Dd Y + \f12\Dd Y+C)\os l^a,
\ee
and therefore
\be
\pounds_\xi \os l^a = \d_\xi \os l^a -\D_\xi \os l^a = \d_\xi \psi \, \os l^a - (\f12\os\Dd Y + \f12\Dd Y+C)\os l^a=
-(\f12\os\Dd Y +C) \os l^a,
\ee
which again matches \eqref{AKKLxi2}.

We have thus shown that the AKKL universal structure can be obtained from the CFP boundary conditions, as the special subcase corresponding to \eqref{usAKKLbc}, and that applying the general procedure to derive symmetry groups from field-space transformations preserving the boundary conditions, we obtain the AKKL group. Notice that it is \emph{not} a subgroup of the CFP group. The fact that we can obtain smaller groups which are not necessarily subgroups by strengthening the  boundary conditions is something we have already seen in the previous analysis on $\scri$.
Finally, we remark that the AKKL groups acts on the physical induced metric as
\be
\d_\xi q_{ab} = \Dd Y q_{ab},\qquad \d_\xi\eps_\cN = \Dd Y\eps_\cN.
\ee
This action is reminiscent of the gBMS group, hence it is fair to say that the AKKL group has some features of a `finite-distance gBMS group', however we should emphasise that the action is not universal, but only restricted to NEHs, and that only CKVs are allowed, and not arbitrary Diff$(S)$.

Let us summarize the results of this Section with a table analogue of \ref{TableScri} at $\scri$. 
\begin{table}[H]
\renewcommand{\arraystretch}{1.5}
\begin{center}\begin{tabular}{|l|l|l|}\hline
\emph{boundary conditions} & \emph{restriction on vector fields} & \emph{resulting group}\\\hline
$\d_\xi l_\m  = (\pounds_\xi -\bar\xi^\Phi) l_\m=0$ \qquad\qquad\qquad& {\rm any\ tangent\ vector} & Diff$(\cN)$ \\
$\d_\xi l^\m  = (\pounds_\xi - \bar\xi^\Phi)l^\m=0$ & $\bar\xi^\Phi=-\pounds_l f,\quad \pounds_l Y^\m=0$ & $\Diff(S)\ltimes\Diff(\R)^S$ \\
$\d_\xi k= \pounds_\xi k  -(\pounds_l+k)\bar\xi^\Phi =0$& $\pounds_l^2 f =-\pounds_Y k- \pounds_l(kf)$ \qquad \qquad& $\big(\Diff(S^2)  \ltimes \mathbb{R}_W^{S}\big) \ltimes \mathbb{R}_T^{S}$\\
$\d_\xi\eps_\cN = (\pounds_\xi + \bar\xi^\Phi)\eps_\cN = 0$ & $\Dd Y+\th f=0$ & $\th$-dependent \\
$\d_\xi q_{ab} = \pounds_\xi q_{ab} = 0$ & $ \Dd_{\la a}Y_{b\ra}=0$ & $q$-dependent \\
$\d_\xi g_{\Phi\m} = \pounds_\xi g_{\Phi\m} = 0$ & $\bar\xi^\m=\bar\xi^\m(\xi_{|_\scri})$ & same, with extension fixed \\\hline
\end{tabular}\end{center}
\renewcommand{\arraystretch}{1}
\caption{\label{TableN}\emph{\small{Restrictions on the symmetry vector fields coming from the different boundary conditions or universal structures. 
}}}
\end{table}

Symmetry group in common between $\scri$ and a non-expanding horizon comes from the fact that $\scri$ admits a non-expanding horizon structrue.
Or in other words, from the fact that both $\scri$ and NEH admit a universal class of round sphere metrics, to which one can associate a unique (or unique up to constant rescaling) normal.

%--------------------------------------------------------------------------------------
\section{Relating horizon symmetries to $\scri$: Bondi flux and dynamical entropy}\label{Sec1law}
%--------------------------------------------------------------------------------------

In this Section we first review some standard results about the relation between asymptotic and horizon symmetries for the Kerr spacetime, and then we extend them to obtain a new formula connecting the Bondi flux to the dynamical entropy for first-order perturbations. 

Even though the symmetry groups of horizons and $\scri$ share many similarities, they are, for a general spacetime, completely unrelated. 
In order to connect them, one would need a prescription to extend the symmetry vector fields away from each hypersurface and identify the symmetry parameters. 
A simple, well-known situation in which there is a canonical identification is for isometric spacetimes.\footnote{On general grounds, the maximal number of BMS symmetries can be extended to Killing vectors in the bulk is of course ten, but for radiative spacetimes it goes down to four, of which at most three Lorentz ones, and only time translations \cite{ashtekar1980null}.} 
 Consider for instance the Kerr metric: it has two Killing fields, which correspond to the BMS generators $\p_u$ and $\p_\phi$  in a Bondi compactification.
Among the 2-parameter family of their linear combinations, we consider the horizon generator
\be\label{xiKerr}
\chi = \p_u +\Om_{\sscr \cH}\p_\phi \stackrel{\cH}{=} \k V\p_V, \qquad \Om_{\sscr \cH}=\f a{2Mr_{\sscr \cH}}, \qquad \k=\f{\sqrt{M^2-a^2}}{2Mr_{\sscr \cH}},
\ee
where we took Kruskal's $V$ as  affine parameter along the horizon, which we recall is located at $r_{\sscr \cH}=M+\sqrt{M^2-a^2}$,
and $A=8\pi Mr_{\sscr \cH}$ is the horizon's area. At the horizon, we can choose $l=\p_V$ as normal. Its inaffinity vanishes, and the CFP boundary conditions $\d l_\m=\d l^\m=\d k=0$ are satisfied.
The second equality in \eqref{xiKerr} then shows that the horizon generator is the CFP symmetry vector field corresponding to a constant dilation.
More in general, for the full 2-parameter family we have
\be\label{xiKerr2}
\xi = c_1 \p_u +c_2 \Om_{\sscr \cH}\p_\phi \stackrel{\cH}{=} c_1 \k V\p_V +(c_2-c_1) \Om_{\sscr H}\p_\phi, 
\ee
hence the `horizon energy' corresponding to an asymptotic time translation with $c_1=1$ and $c_2=0$ is a dilation plus a rotation at the horizon.
Already these simple examples show that the identification of symmetry parameters between $\scri$ and the horizon is non-trivial.
It is also this identification that allows us to interpret the inaffinity, a kinematical quantity, as the surface gravity, a physical quantity.

Having mapped the symmetries, we can proceed to derive relations between charges, which for the Kerr example, leads to the Smarr formula. To that end, consider a space-like $\Si$ connecting a cut $C$ of $\scri$ with a cut $S$ of the horizon. Using Noether's theorem we have
\be\label{NKerr}
Q_\xi[C]-Q_\xi[S] \eqons \int_\Si j_\xi = 0,
\ee
where in the second equality we used the fact that $j_\xi = I_\xi\th$ is linear in $\pounds_\xi g_{\m\n}$, hence it vanishes for any Killing vector $\xi$.
Taking for $\th$ the standard Einstein-Hilbert symplectic potential \eqref{}, the charge is given by the Komar integrals, and we recall that for any sphere outside the Kerr horizon, $Q_{\p_t}=M/2$ and $Q_{\p_\phi}=-J$, where $J=aM$. Hence 
\be\label{KomarScri}
Q_\chi[C]=M/2-\Om_{\sscr \cH}J. 
\ee
For the horizon cut, the `traditional' approach \cite{Wald:1993nt,Iyer:1994ys} is to evaluate Komar at the bifurcation surface, and extend the result to an arbitrary cut via the conservation laws along the horizon \cite{Jacobson:1993vj}. A more modern approach is to use the CFP construction, which applies directly to an arbitrary cut. In fact, not only the boundary conditions satisfy the CFP requirements, but furthermore the horizon is not expanding, hence the CFP symplectic potential just matches the standard Einstein-Hilbert one, and the CFP charges match the Komar integrals. 
We can thus start from the general CFP expression \cite{Chandrasekaran:2018aop} (here in the notation of \cite{Odak:2023pga}),
\be\label{QCFP}
Q^{\sscr CFP}_\xi[S] = -\f1{8\pi}\int_S (T\th+W(\l\th-1)+Y^A\eta_A)\eps_S,
\ee 
in the parametrization \eqref{xiCFP} of the symmetry vector field. Specializing the latter to \eqref{xiKerr} and setting $\th=0$, we recover the standard Komar result
\be\label{KerrCFP}
Q_\chi[S]=\f{\k A}{8\pi},
\ee 
where we used the constancy of $\k$. Equating this to \eqref{KomarScri} we obtain immediately Smarr's formula. 
Following the same procedure with the general 2-parameter family \eqref{xiKerr2} we find 
\be
\f{c_1}2M-c_2\Om_{\sscr \cH}J \eqons c_1\f{\k A}{8\pi} +(c_1-c_2)\Om_{\sscr \cH}J_{\sscr \cH}.
\ee
Smarr's formula is recovered for $c_1=c_2=1$. Specializing to $c_1=0$ we get the angular momentum identification $J=J_{\sscr \cH}$, and the `horizon energy' is identified with
\be
E_{\sscr \cH} = \f{\k A}{8\pi} +\Om_{\sscr \cH}J_{\sscr \cH}.
\ee

\begin{figure}[H] 
\begin{center}  \includegraphics[width=8cm]{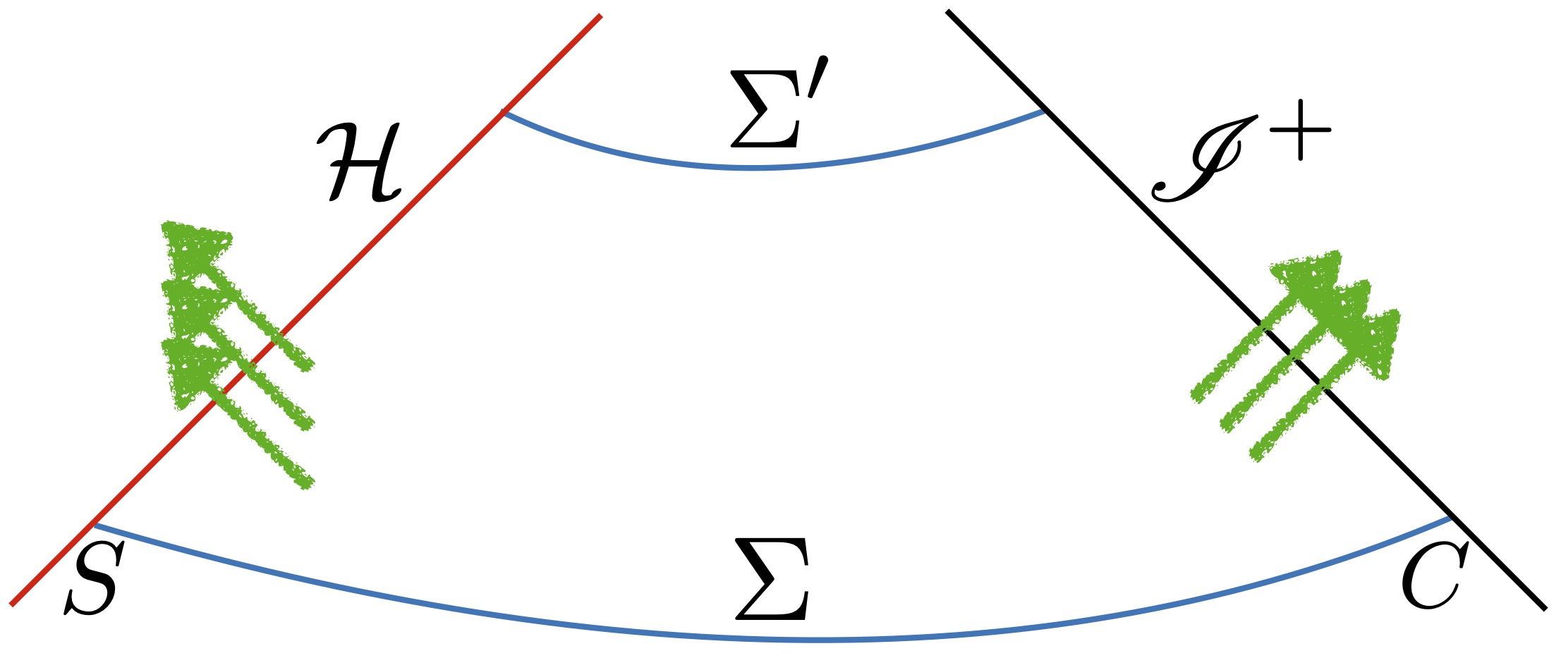}  
\end{center}
\caption{\label{FigBH}    {\small {\emph{Two space-like hypersurfaces $\Si$ and $\Si'$ joining cuts of the horizon to cuts of null infinity. If there is a background Killing, it can be used to relate the generators of the symmetries, and derive a dynamical first law for linear perturbations.}} }}
\end{figure}

 To go beyond these standard results about the Kerr spacetime and its charges, let us add matter and gravitational perturbations at first order.
From the Einstein's equations, we have
\be
h_{\m\n}\sim O(\eps), \qquad T_{\m\n}\sim O(\eps).
\ee
Thanks to the background Killing equation, the matter Noether current is on-shell conserved at first order:
\be
\na_\m (T^{\m\n}\xi_\n)\eqons T^{\m\n}\na_\m \xi_\n=O(\eps^2).
\ee
Integrating this quantity over the region in Fig.~\ref{FigBH} we obtain the conservation laws
\be\label{intTxi}
\int_{\Si}\!T^{\m\n}\xi_\n d\Si_\m+\int_{\D\scri}\hspace{-.4cm} T^{\m\n}\xi_\n d\Si_\m+\int_{\Si'} \hspace{-.2cm}T^{\m\n}\xi_\n d\Si_\m+\int_{\D\cH}\hspace{-.3cm}T^{\m\n}\xi_\n d\Si_\m \eqons O(\eps^2).
\ee
We now specialize the symmetry vector field to the horizon generator $\chi$ in \eqref{xiKerr}, and rewrite each contribution in terms of charges and fluxes.
On each of the two space-like hypersurfaces, we simply have the matter energy and angular momenta,
\be
\int_\Si T^{\m\n}\chi_\n d\Si_\m = E_{\sscr matter}(\Si) - \Om_{\sscr \cH}J_{\sscr matter}(\Si).
\ee

At $\scri$, we use the BMS flux-balance laws \cite{Ashtekar:1981bq} 
\be
\D Q^{\sscr BMS}_\xi \eqons -\f1{16\pi}\int N_{ab}\d_\xi\s^{ab}\eps_\scri -\int T_{\m\n}\xi^\m n^\n \eps_\scri,
\ee
where
\be
Q^{\sscr BMS}_\xi =\f1{8\pi}\int (2fM_{\sscr B} +Y^AJ^{\sscr B}_A)\eps_S
\ee
in the parametrization \eqref{xiparam} of the symmetry vector field, and where $M_{\sscr B}$ and $J^{\sscr B}_A$ are the mass and angular momentum aspects defined in \cite{Rignon-Bret:2024gcx}, and we added here the label $B$ for Bondi to distinguish them from the Kerr constants $M$ and $J$ used above.\footnote{For the background Kerr geometry, $M_{\sscr B}=M$ is Kerr's mass and  $J_A=(0,-3J\sin^2\th)$, so that $Q^{\sscr BMS}_\chi[C]=M-\Om_{\sscr \cH}J$. The `factor of 2' problem of Komar's formula \eqref{KomarScri} is resolved by the same corner improvement used at $i^0$.} Specializing $\xi$ to \eqref{xiKerr}, and using the fact that the gravitational flux is $O(\eps^2)$,
we obtain
%which lead to 
\be
\int_{\D\scri} T^{\m\n}\chi_\n d\Si_\m \eqons \D M_{\sscr B}  -\Om_{\sscr \cH}\D J_{\sscr B}  +O(\eps^2).
\ee

At the horizon, we use the CFP flux-balance laws,
\be
\D Q^{\sscr CFP}_\xi \eqons \f1{16\pi}\int (\s^{\m\n}\d_\xi \g_{\m\n}\eps_\cN - \th\d_\xi\eps_\cN ) + \int T_{\m\n}\xi^\m l^\n \eps_\cN,
\ee
with charges given by \eqref{QCFP}. Specializing $\xi$ to \eqref{xiKerr}, and using the fact that the gravitational flux is $O(\eps^2)$,\footnote{If we start from the 1-parameter family of polarizations considered in \cite{Odak:2023pga}, the flux reads
\[
I_\xi\th^{c}=\f1{16\pi}\big( (\s^{\m\n}\d_\xi \g_{\m\n}+(2-c)\d_\xi\th)\eps_\cN+(1-c)\th\d_\xi\eps_\cN \big).
\]
Since $\s\sim \th\sim\d_\xi\g\sim O(\eps)$, we see that only the CFP `Dirichlet' choice $c=2$ gives a vanishing gravitational flux at first order. The derivation works however with any $c$, in particular the EH one with $c=0$, thanks to the fact that the $O(\eps)$ term can be reabsorbed in a shift of the Komar charge, and this produces precisely the dynamical term $\th\eps_S$.}
we obtain
\be
\int_{\D\cH} T^{\m\n}\chi_\n d\Si_\m \eqons \D Q^{\sscr CFP}_\chi +O(\eps^2),
\qquad Q^{\sscr CFP}_\chi[S]=\f{\k}{8\pi}\left(A-V\f{dA}{dV}\right)=E_{\sscr \cH}-\Om_{\sscr \cH}J_{\sscr \cH},
\ee 
where we used  $\oint \th \eps_S = dA/dV$ and is $O(\eps)$. The quantity
\be
S_{\sscr D}:=\f{A_{\sscr D}}4:=\f14\left(A - V \frac{dA}{dV}\right)
\ee
is known as \emph{dynamical entropy} \cite{Rignon-Bret:2023fjq,Hollands:2024vbe,Visser:2024pwz}, and can be understood as the area of the dynamical (aka apparent) horizon \cite{Hollands:2024vbe,Visser:2024pwz,Ashtekar:2025qqa,Ashtekar:2026jdz}.

Collecting these results in \eqref{intTxi}, we find that at first order in perturbations,
\be\label{newlaw}
    \Delta E_{\sscr matter} - \Om_{\sscr \cH} \Delta J_{\sscr matter} = \Delta (M_{\sscr B} - E_{\sscr \cH}) - \Om_{\sscr \cH} \Delta (J_{\sscr B}-J_{\sscr \cH})= \D M_{\sscr B} - \Om_{\sscr \cH} \Delta J_{\sscr B} - \frac{\kappa}{8 \pi} \Delta \left(A - V \frac{dA}{dV}\right). 
\ee
The variation of the total matter energy and angular momentum is related to the variation of geometric quantities at infinity and at the horizon, as in Fig.\ref{FigBH}.
This is a new first law of mechanics for dynamical horizons in asymptotically flat spacetimes.

Let us add two remarks.
In the non-rotating case, $\Om_{\sscr \cH} = 0$ and the killing field $\chi = \p_t$ is null on both the background horizon and on null infinity. If we assume the null energy condition (NEC) for the bulk matter, 
\eqref{newlaw} implies
\be \label{inequality}
    \Delta M_{\sscr B} - \frac{\kappa}{8 \pi} \Delta A_{\sscr D}  \leq 0.
\ee
This inequality allows us to introduce a notion of free energy $F$, that decreases in any physical process:
\be \label{defF}
F:=M_{\sscr B} - \frac{\kappa A_{\sscr D}}{8 \pi}, \qquad \D F\leq 0.
\ee
Notice that here $\k$ is the background temperature, whereas $M_{\sscr B}$ and $A_{\sscr D}$ refer to the dynamical quantities. This is in perfect analogy with a classical thermodynamical system, where the free energy makes reference to the reservoir's temperature, while the dynamical system can be out of equilibrium and may not have a well-defined temperature.
Of course, in the gravitational context there is no background temperature at the classical level, but one is provided at the semi-classical level, where the black hole can be in thermal equilibrium with  quantum fields at the Hawking temperature $T_{\sscr H} = \frac{\kappa}{2 \pi}$. In this setting, it was shown in  \cite{Rignon-Bret:2024zhj, Rignon-Bret:2026ttb,Rignon-Bret:2026jzt}
that the free energy $F$ defined in \eqref{defF} is  non-increasing even when the contribution of the quantum-field entropy is properly included. This behaviour is entirely analogous to the generalized second law, in which the black hole entropy must similarly be supplemented by the entropy of the quantum fields in order to be monotonic. By contrast, the purely classical result \eqref{defF} can be seen as an extension of the classical area theorem to the perturbed regime \emph{and to} the inclusion of asymptotic observables in the detailed balance.

This notion of free energy does not admit a straightforward extension to the rotating case, since the Killing field $\partial_t + \Omega_{\sscr \cH} \partial_\phi$ becomes space-like towards $\scri$. The semiclassical analysis of this phenomenon nevertheless exists, and leads to a monotonic law for Kerr black holes as well \cite{Rignon-Bret:2024zhj, Rignon-Bret:2026ttb,Rignon-Bret:2026jzt}. At the semi-classical level, the difficulty arises because the non-time-like nature of the Killing generator outside the horizon means that there is 
no genuine analogue of the Hartle-Hawking vacuum for the Kerr geometry \cite{Kay:1988mu}. Consequently, the black hole cannot be placed in global thermal equilibrium with a bath of radiation at the Hawking temperature.\footnote{This obstruction is also closely related to the existence of superradiance for Kerr black hole.} The resolution is to consider instead the Unruh state, which is well-defined also in the Kerr background. This allows one to establish that a monotonic thermodynamic potential still exists at the semiclassical level, although its structure is more intricate than (for perturbations on top of the Hartle-Hawking vacuum) in the Schwarzschild case, since it involves non geometric contributions \cite{Rignon-Bret:2024zhj, Rignon-Bret:2026ttb,Rignon-Bret:2026jzt}.

As a second remark, we would like to stress that the laws \eqref{newlaw} and \eqref{inequality} derived above concern spacetime variations, and not phase space variations. They correspond to what is usually referred to as `physical process' first laws, as opposed to the `passive' first laws associated with phase space variations. In mathematical terms the `active process' version is based on the Noether current as done above, whereas the `passive' ones are associated with canonical generators along phase space perturbations. To obtain the latter, we start from the canonical generator formula of Iyer and Wald \cite{Iyer:1994ys}, extended to include field-dependent diffeomorphisms,
\be\label{Ixiom}
-I_\xi\om \eqons \d j_\xi - j_{\d\xi} - d i_\xi\th.
\ee
The second term is crucial in our context since \eqref{xiKerr} is field dependent. We include only the gravitational part in the dynamics, treating matter as an external source, and choose the standard Einstein-Hilbert symplectic potential \eqref{thEH}. Then
\be
j_\xi \eqons dq_\xi +T_{\m\n}\xi^\m d\Si^\n,
\ee
where $q_\xi$ is the Komar 2-form.
Next, we evaluate \eqref{Ixiom} for arbitrary perturbations around the Kerr metric. This implies that the background matter stress-tensor vanishes, hence
\be
\d j_\xi -j_{\d\xi} \eqons d(\d q_\xi-q_{\d\xi}) +\d T_{\m\n}\xi^\m d\Si^\n.
\ee
Inserting this in \eqref{Ixiom}, integrating it over $\Si$ and using that $I_\xi\om=0$ for a Killing vector, we obtain a relation between the surface term at $C$ and the one at $S$:
\be
\oint_C (\d q_\xi-q_{\d\xi} - i_\xi\th) = \oint_S (\d q_\xi-q_{\d\xi} - i_\xi\th) + \int_\Si \d T_{\m\n}\xi^\m d\Si^\n. %\d E_{\sscr matter}-\Om_{\sscr\cH}\d J_{\sscr matter}
\ee
We now specialize this formula to the Killing horizon generator \eqref{xiKerr}. 
To evaluate the surface term at $C$, we use the limits of the Komar 2-form and of the EH symplectic potential (see e.g. \cite{Odak:2022ndm}), 
\be
Q_\chi=\f{M_{\sscr B}}2-\Om_{\sscr \cH}J_{\sscr B}, \qquad \d\chi = (\d\Om_{\sscr\cH}) \p_\phi, \qquad Q_{\d\chi} = -\d\Om_{\sscr\cH}J_{\sscr B}, 
\qquad \oint_C i_\xi \th=-\f 12\d M_{\sscr B}.
\ee
To evaluate the surface term at $S$, we use the standard result of the Komar 2-form \eqref{KerrCFP}, and 
\be
Q_\chi=\f{\k A}{8\pi}, \qquad
\d\chi = (\d\k) V\p_V, \qquad Q_{\d\chi}= A\f{\d\k}{8\pi}.
\ee
For the standard symplectic potential, we have
\be
\pbi{\th}= \f1{8\pi}\d(\th\eps_\cN), \qquad \oint_S i_\chi \th= \f{\k}{8\pi}V\f{d\d A}{dV}.
\ee
Collecting the results, we conclude that 
\be\label{newlaw1}
    \d E_{\sscr matter} - \Om_{\sscr \cH} \d J_{\sscr matter} = \d (M - E_{\sscr \cH}) - \Om_{\sscr \cH} \d (J-J_{\sscr \cH})= \d M - \Om_{\sscr \cH} \d J - \frac{\kappa}{8 \pi} \d A_{\sscr D}.
\ee

This is the `passive' version of \eqref{newlaw}, and describes a first law in phase space, valid for arbitrary linear perturbations around Kerr, and relating changes in Bondi energy and angular momentum at $\scri$ to changes in the dynamical area. It is an extension of the recent phase space first law involving quantities at spatial rather than null infinity derived in \cite{Hollands:2024vbe,Visser:2024pwz}, itself an extension of the original derivation of \cite{Iyer:1994ys} in which the horizon was  stationary at all times, hence $A_{\sscr D}$ replaced by simply $A$.
Other generalizations of the `passive' version of the first law include also phase space perturbations around a much more general class of spacetimes without Killing vectors, in which $\cH$ is an isolated horizon \cite{Ashtekar:2000hw,Ashtekar:2001is}. 
See also the recent work \cite{Fu:2026, Fu:2026ddy}, where fluxes through both the event horizon and future null infinity enter a balance law for the modified canonical energy at second order in perturbations. Our analysis instead concerns first-order perturbations around Kerr and directly relates the variations of Bondi energy and angular momentum to that of the dynamical entropy, without assuming axi-symmetry of the perturbations.
For further current work comparing symmetries at $\scri$ with those of horizons, see e.g.  \cite{Ruzziconi:2025fct,Ruzziconi:2025fuy,Agrawal:2025fsv,deAguiarAlves:2025dce}. The different question of how to obtain charges at $\scri$ from limit of charges on null hypersurfaces was investigated in \cite{Adamo:2026wyb}, using a specific gauge-fixed extension of the BMS vectors fields. 

%-----------------------------------------------------
\section{Conclusions}
%-----------------------------------------------------

We have presented an overview of the different symmetry groups that have been studied at $\scri$ and finite-distance null hypersurfaces. We have explained how they can be understood equivalently as isometries of universal structures, or residual transformations preserving given boundary conditions in the phase space, and in the case of $\scri$, how this does not depend on whether the conformal compactification is affine (aka divergence-free, aka satisfies the Bondi condition), or not. We have highlighted that they can be organised in terms of a useful hierarchy. 
We have explained why the inaffinity of $\scri$ is universal with the BMS and gBMS boundary conditions, but not with the BMSW ones, and showed that requiring it to be universal as an additional condition, leads to a covariant definition of the BMSW group valid in every compactification. We hope that this contributes to the literature and current investigations of boundary conditions at null hypersurfaces, offering a clear and well-organized overview of the various options, their motivations and implications.

From a physical perspective, the BMS boundary conditions have a clear meaning: they allow the introduction of asymptotic inertial observers, and the BMS group acts as symmetry transformations relating the same solution as seen by different observers.
The normal to $\scri$ describes the world-lines of these (idealized) inertial observers if the compactification is affine, and non-inertial observers related by a time-dependent conformal transformation if it is not affine. A simple illustrative example that we proposed are \emph{Rindler observers} associated with constant but non-zero inaffinity. 
The general picture is that null infinity is a non-expanding horizon in affine compactifications, an inverted Rindler horizon in  compactifications with non-zero constant inaffinity, and a null hypersurface with arbitrary expansion but vanishing shear and Hajicek 1-form in generic compactifications.

We also proposed an interpretation for the observers associated with a gBMS symmetry group, based on the fact that the idealized asymptotic observers are causally disconnected. 
This already provides an interpretation for BMS super-translations: since the observers cannot communicate, there is no canonical clock synchronization among them.
An asymptotic family of causally disconnected observers also determines a preferred orientation at each point of the celestial sphere, and this can be used to introduce a preferred coordinate system. As the super-translations realize local time-reparametrizations of the causally disconnected observers, so Diff(S) super-rotations can be associated to transformations of their preferred coordinates. It is intriguing to support this picture attributing to the symmetries local observables on the celestial sphere, that can be ideally measured by these observers. For super-translations, a spatially local energy density can be indeed constructed \cite{Rignon-Bret:2024mef}, taking advantage of a specific corner improvement of the symplectic form.\footnote{It remains non-local in time, thus not in contradiction with the equivalence principle.} Enhancing the horizontal part of the symmetry group from $\SL$ to Diff(S) paves the way to finding also a spatially local angular momentum density. However to that end, a covariant construction of charges is necessary, and for the gBMS group, this is an open question. As a first step in that direction, we introduced the rest-frame Bondi sphere (RBS) universal structure, whose symmetry group is  the set of asymptotic diffeomorphisms preserving a late time Killing field. We presented its properties in affine and not affine compactifications, its relation to the other symmetry groups, in particular the fact that it is a subgroup of the BMSW group only in the former case, and its natural subgroups.
It contains Diff(S), so the observables attached to the RBS symmetries provide generalized angular momentum charges for spacetimes settling to a preferred stationary solution at late times, and a simpler action than the gBMS group. The construction of covariant charges and fluxes, and thus of a meaningful spatially local angular momentum density will appear in \cite{RBScharges}.

A final motivation for this paper was to discuss the similarities and differences between symmetry groups at $\scri$ and those on physical null hypersurfaces at finite distance. We identified two `levels' of boundary conditions. The first corresponds to arbitrary tangent diffeomorphisms, NU and BMSW diffeomorphisms at $\scri$. These can always be realized by suitable coordinate choices, they are thus `kinematical', and can be imposed equally at finite distances. The anomalies are different, capturing the different nature of the equivalence classes in the universal structures, in particular there is a boost gauge symmetry at finite distance that is naturally gauge-fixed and replaced by a conformal gauge symmetry at $\scri$. Nonetheless, this difference only affects the action of the symmetry groups. The second level corresponds to boundary conditions on the induced metric and derived quantities, such as volume form, expansion, or shear. At $\scri$, these can be still imposed universally on the phase space, thanks to the properties of asymptotically flat metrics, hence the gBMS and BMS groups are still universal. At finite distance, these lead to field-dependent restrictions on the diffeomorphisms, hence there is no longer a universal characterization of symmetry group. A special case of interest is restricting the phase space to describe a non-expanding horizon, and we showed how the AKKL group can be obtained as a further restriction of the CFP boundary conditions, and computed its anomalies.

The relation between symmetries at different boundaries can provide powerful tools to study the gravitational dynamics. As a simple application of this idea, we extended the recent derivation of the first law with dynamical entropy of \cite{Rignon-Bret:2023fjq,Hollands:2024vbe,Visser:2024pwz} to include outgoing flux at null infinity, obtaining a relation between the variation of the dynamical entropy at the horizon and the Bondi energy and angular momentum at null infinity, as a function of the variation of matter energy-momentum in the bulk. 
In this picture, the Bondi energy is canonically related to the dynamical entropy minus the angular momentum. We provided both the physical process and the passive version of the new law, where the variations occur respectively in spacetime and in phase space.

%----------------------------------------------------------------------------
\subsubsection*{Acknowledgements}
%----------------------------------------------------------------------------

We thank Abhay Ashtekar, Laura Donnay, Adrien Fiorucci, Laurent Freidel, Marc Geiller, Yannick Herfray, Roberto Oliveri and Celine Zwikel for discussions.

\appendix

%--------------------------------------------------------------
\section{Renormalization of the symplectic structure}\label{AppRen} 
%--------------------------------------------------------------

In this Appendix we compute the pull-back of the symplectic 2-form at $\scri$ for BMSW boundary conditions,  in arbitrary frames and arbitrary coordinates, and show that its only divergence can be written as a corner term, thus ensuring the existence of finite representatives in the equivalence class of allowed symplectic structures. 
Renormalization of the symplectic 2-form with gBMS boundary conditions was proved in \cite{Compere:2018ylh} using Bondi coordinates, and in \cite{Flanagan:2019vbl} with the coordinate-independent approach of \cite{Wald:1999wa}, in both cases using divergence-free frames. Renormalization with BMSW boundary conditions was proved in divergent-free frames in \cite{Freidel:2021yqe} and in general frames in \cite{McNees:2024iyu}, in both cases using Bondi coordinates. Our results provide an independent proof to the one of \cite{McNees:2024iyu} and valid in arbitrary coordinates.\footnote{On the other hand, \cite{McNees:2024iyu} contains an analysis of the divergences also for more general boundary conditions including variations of $n^\m$ and of the second-order extension of the conformal factor associated with the trace of $C_{AB}$, that is the expansion of $l$. The method used below can be extended to this more general case as well.}
Our method is based on the one used in \cite{Wald:1999wa,Flanagan:2019vbl}, which has the advantage of being coordinate-independent, and here extended to allow for arbitrary frames and for the BMSW boundary conditions. The method is based on using the unphysical metric and a near $\scri$ expansion in powers of $\Om$.

The pull-back of the symplectic 2-form at $\scri$ is given by
\be\label{pbomscri}
\pbi{\om}=\om_{u\th\phi}\big|_{\scri} du\w d\th\w d\phi  = n_\m\tl\om^\m du\w d\th\w d\phi = \f1{\sqrt q}n_\m\tl\om^\m\,\eps_\scri,
\ee
evaluated at $\Om=0$. Here we denoted $\tl\om^\m:=\sqrt{-g}\om^\m=-(1/3!)\tl\eps^{\m\n\r\s}\om_{\n\r\s}$ the Hodge dual of the 3-form, and $n_\m=\p_\m\Om$. From the standard Einstein-Hilbert symplectic potential
\be\label{thEH}
\th^\m = \f1{8\pi} g^{\r[\s} \d \G^{\m]}_{\r\s},\qquad \tl\th^\m=\sqrt{-g}\th^\m,
\ee
we have
\be
\tl\om^\m =\d\tl\th^\m = \sqrt{-g}P^{\m \n \r \s \t \l} \d {g}_{\n \r} \curlywedge {\nabla}_\s \d {g}_{\t\l},
\ee
where 
\be
P^{\m \n \r \s \t \l} = {g}^{\m \t} {g}^{\l \n} {g}^{\r \s} - \f12 {g}^{\m \s} {g}^{\n \t} {g}^{\l \r} - \f12 {g}^{\m \n} {g}^{\r \s} {g}^{\t \l} - \f12 {g}^{\n \r} {g}^{\m \t} {g}^{\l \s} + \f12 {g}^{\n \r} {g}^{\m \s} {g}^{\t \l}.
\ee
Expressing it in terms of the unphysical metric gives
\be\label{ompb1}
\tl\om^\m =\sqrt{-\hat g}\left[ \Omega^{-2} \hat P^{\m\n\r\s\t\l} \d \hat{g}_{\n\r}  \curlywedge \hat{\na}_\s \d \hat{g}_{\t\l} - 2 \Omega^{-3} \d \hat{g}^{\m\n}  \curlywedge (n_\n \d \ln\sqrt{-\hat{g}} +2n^\r\d\hat g_{\n\r})\right],
\ee
and\footnote{Using
\begin{align}\nn
&-n_\m \hat\na_\n(\d\hat g^{\m\n}\cw\d\ln\sqrt{-\hat g}) = - \hat\na_\m(\d n^\m \cw\d\ln\sqrt{-\hat g}) + \hat\na_\m n_\n \d\hat g^{\m\n}\cw\d\ln\sqrt{-\hat g}, \\\nn
&- 2\d\ln\sqrt{-\hat g} \curlywedge (n_\m \hat \na_\n\d\hat g^{\m\n}+\pounds_n \d\ln\sqrt{-\hat g})
= -2 \d\ln\sqrt{-\hat g} \curlywedge (\d(\hat \na_\m n^\m) -\d\hat g^{\m\n}\hat\na_\m n_\n),
\end{align}
the second line of \eqref{cafu} can be replaced by
\[
-\hat\na_\n(\d\hat g^{\m\n}\cw\d\ln\sqrt{-\hat g}) -2 \d\ln\sqrt{-\hat g} \curlywedge (\hat \na_\n\d\hat g^{\m\n}+\hat\na^\m\d\ln\sqrt{-\hat g}).
\] The expression given is however slightly more convenient for the expansion to be performed below.}
\begin{align}\label{cafu}
& \hat P^{\m\n\r\s\t\l}  \d \hat{g}_{\n\r}  \curlywedge \hat{\na}_\s \d \hat{g}_{\t\l}  =
\d\hat g_{\n\r}\curlywedge (\hat\na^\r\d\hat g^{\m\n}-\f12\hat\na^\m\d\hat g^{\n\r}) \\\nn &\hspace{4cm} 
+\d\ln\sqrt{-\hat g} \cw \Big( \d\hat g^{\m\n} \hat\na_\m n_\n - 2\d(\hat \na_\m n^\m) \Big)- \hat\na_\m(\d n^\m \cw\d\ln\sqrt{-\hat g}). 
\end{align}

To evaluate $n_\m\tl\om^\m$ at $\scri$, we expand various fields around $\Om=0$. We parametrize
\begin{align}\label{n2exp}
& n^2 = n_\m n_\n \hat g^{\m\n} =\hat g^{\Om\Om}=\Om\bar N+\Om^2\bar{\bar N}+O(\Om^3), \\
& \label{Vexp} \sqrt{-\hat g}=\sqrt q+\Om\bar{{\cal V}}+O(\Om^2), \\
& \hat \na_\m n^\m = (\hat\na n)^{\sscr (0)} +\Om (\hat\na n)^{\sscr (1)} +O(\Om^2).\label{divexp}
\end{align}
From the asymptotic field equations \eqref{EE}, we know that
\be
\bar N \eqons \th , \quad \bar{\bar N}\eqons\f\cR2,\quad \bar{{\cal V}}\eqons 0, \quad 
(\hat\na n)^{\sscr (0)} \eqons 2\th, \quad (\hat\na n)^{\sscr (1)} \eqons \cR,
\ee
where we have fixed the second-order extension of the conformal factor so to have vanishing transverse expansion, see \eqref{liel}.

Contracting \eqref{ompb1} with $n_\m$ and using the expansions above, the second term in the square bracket of \eqref{ompb1} gives
\begin{align}\label{omshift1}
& -2\Om^{-3}\d n^2 \cw \d\ln\sqrt{-\hat g}= 2\Om^{-2}\d\ln\sqrt q	\cw\d\th+\Om^{-1}\d\ln\sqrt q\cw\d\cR+O(1).
\end{align}
The first line of \eqref{cafu} gives
\begin{align}\label{omshift2}
& n_\m\d\hat g_{\a\b}\curlywedge (\hat\na^\b\d\hat g^{\m\a}-\f12\hat\na^\m\d\hat g^{\a\b}) = -\d\hat g^{\m\n}\curlywedge\d(\hat\na_\m n_\n)
\eqons \f1\Om \d\ln\sqrt{-\hat g}\cw \d n^2 + \f\Om2\d\hat g^{\m\n}\curlywedge\d \hat S_{\m\n}+O(\Om^2) \nn\\
&\quad =\d\ln\sqrt q\cw \d\th + \f\Om2 \left( \d\ln\sqrt q\cw\d\cR +\d\hat g^{\m\n}\cw\d \hat S_{\m\n} \right)+O(\Om^2)\nn\\
&\quad=\d\ln\sqrt q\cw \d\th + \f\Om2\d q^{ab}\cw\d \hat S_{\la ab\ra}+O(\Om^2),
\end{align}
where we used \eqref{EE} for the on-shell equality. To get the last equality, we used $\d \hat g^{\m\n}=\d\g^{\m\n}+O(\Om)$, and 
\be
\d\g^{\m\n}\cw\d \hat S_{\m\n}\eqonS \d q^{ab}\cw\d \hat S_{ab} \eqons  \d q^{ab}\cw\d \hat S_{\la ab\ra} -\d\ln\sqrt q\cw\d\cR,
\ee
thanks to $\hat S=q^{ab}\hat S_{ab}\eqons \cR$. 
We now look at the second line of \eqref{cafu}. For the first term, we use \eqref{EE} and \eqref{divexp} to get
\begin{align}
& \d\hat g^{\m\n}\hat\na_\m n_\n \eqons -\th\d\ln\sqrt q-\f\Om2\left(\cR \d\ln\sqrt q+\hat S_{\m\n}\d \hat g^{\m\n}\right)+O(\Om^2)
= -\th\d\ln\sqrt q-\f\Om2 \hat S_{\la ab\ra}\d q^{ab}+O(\Om^2),
\end{align}
hence
\begin{align}
& \d\ln\sqrt{-\hat g} \cw \Big( \d\hat g^{\m\n} \hat\na_\m n_\n - 2\d(\hat \na_\m n^\m) \Big) =
-4\d\ln\sqrt{q} \cw \d\th \nn\\ &\hspace{5cm} -\Om\Big(2\d\ln\sqrt{q}\cw \d\cR+\f12\d\ln\sqrt q\cw  \hat S_{\la ab\ra}\d q^{ab}\Big)
+O(\Om^2).\label{omshift3}
\end{align}
For the second term, we have
\begin{align}\label{omshift4}
- \hat \na_\m(\d n^\m \cw\d\ln\sqrt{-\hat g}) &= \d\ln\sqrt q\cw \d\th+\Om \d\ln\sqrt q\cw \d\cR+ O(\Om^2).
\end{align}

Adding up \eqref{omshift1}, \eqref{omshift2}, \eqref{omshift3} and \eqref{omshift4}, the terms in $\Om^{-2}$ cancel out, and we are left with a linear divergence. Therefore 
\begin{align}\label{gt0}
n_\m\tl\om^\m \eqons \f{\Om^{-1}}{2} \sqrt q \left( \d q^{ab}\cw\d \hat S_{\la ab\ra} - \d\ln\sqrt q\cw  \hat S_{\la ab\ra}\d q^{ab}\right)+O(1)
= \f{\Om^{-1}}{2}\d (\sqrt qq^{ab})\cw\d  \hat S_{\la ab\ra} +O(1),
\end{align}
and
\begin{align}\label{gt1}
\pbi{\om}\eqons \om^{\sscr D}+O(1), \qquad \om^{\sscr D}:=\f{\Om^{-1}}{2}\d (q^{ab}\eps_\scri)\cw\d  \hat S_{\la ab\ra}.
\end{align}
At this point we use $\hat S_{ab}=2\pounds_n\s_{ab}$ and integration by parts in time to rewrite
\begin{align}
\d (q^{ab}\eps_\scri)\cw\d \pounds_n \s_{ab} 
&= \pounds_n \big(\d (q^{ab}\eps_\scri)\cw\d \s_{ab}\big) - \d(\pounds_n (q^{ab}\eps_\scri))\cw\d \s_{ab}. %+O(\Om)
\end{align}
The last term vanishes thanks to $\pounds_n q_{ab}\eqons \th q_{ab}$ %$\pounds_n\ln\sqrt q$! 
which implies $\pounds_n (q^{ab}\eps_\scri)\eqons0$, and using $\d n=0$ the remaining term gives 
\begin{align}\label{gt1}
\pbi{\om}\eqons \Om^{-1}  d \big(\d (q^{ab}\eps_S)\cw\d \s_{ab}\big) +O(1).
\end{align}
which is subtracted off using the total derivative \eqref{omRen}.

%
%%----------------------------------------------------------------------------
%\bibliographystyle{../JHEPs}
%\bibliography{../biblio}

\begin{thebibliography}{100}

\bibitem{Bondi:1962px}
H.~Bondi, M.~G.~J. van~der Burg and A.~W.~K. Metzner, {\it {Gravitational waves
  in general relativity. 7. Waves from axisymmetric isolated systems}},  Proc.
  Roy. Soc. Lond. A {\bf 269} (1962) 21--52.

\bibitem{Sachs:1962zza}
R.~Sachs, {\it {Asymptotic symmetries in gravitational theory}},  Phys. Rev.
  {\bf 128} (1962) 2851--2864.

\bibitem{Geroch:1977jn}
R.~Geroch, {\em Asymptotic Structure of Space-Time}, ch.~1, pp.~1--106.
\newblock Springer US, Boston, MA, 1977.

\bibitem{Ashtekar:1981hw}
A.~Ashtekar, {\it {Radiative Degrees of Freedom of the Gravitational Field in
  Exact General Relativity}},  J. Math. Phys. {\bf 22} (1981) 2885--2895.
%%CITATION = JMAPA,22,2885;%%

\bibitem{Ashtekar:1981bq}
A.~Ashtekar and M.~Streubel, {\it {Symplectic Geometry of Radiative Modes and
  Conserved Quantities at Null Infinity}},  Proc. Roy. Soc. Lond. A {\bf 376}
  (1981) 585--607.

\bibitem{Campiglia:2014yka}
M.~Campiglia and A.~Laddha, {\it {Asymptotic symmetries and subleading soft
  graviton theorem}},  Phys. Rev. D {\bf 90} (2014), no.~12 124028
  [\href{http://arXiv.org/abs/1408.2228}{{\tt 1408.2228}}].

\bibitem{Freidel:2021yqe}
L.~Freidel, R.~Oliveri, D.~Pranzetti and S.~Speziale, {\it {The Weyl BMS group
  and Einstein's equations}},  JHEP {\bf 07} (2021) 170
  [\href{http://arXiv.org/abs/2104.05793}{{\tt 2104.05793}}].

\bibitem{Ashtekar:2024mme}
A.~Ashtekar and S.~Speziale, {\it {Horizons and null infinity: A fugue in four
  voices}},  Phys. Rev. D {\bf 109} (2024), no.~6 L061501
  [\href{http://arXiv.org/abs/2401.15618}{{\tt 2401.15618}}].

\bibitem{Ashtekar:2024bpi}
A.~Ashtekar and S.~Speziale, {\it {Null infinity as a weakly isolated
  horizon}},  Phys. Rev. D {\bf 110} (2024), no.~4 044048
  [\href{http://arXiv.org/abs/2402.17977}{{\tt 2402.17977}}].

\bibitem{Ashtekar:2024stm}
A.~Ashtekar and S.~Speziale, {\it {Null infinity and horizons: A new approach
  to fluxes and charges}},  Phys. Rev. D {\bf 110} (2024), no.~4 044049
  [\href{http://arXiv.org/abs/2407.03254}{{\tt 2407.03254}}].

\bibitem{Ashtekar:1978zz}
A.~Ashtekar and R.~O. Hansen, {\it {A unified treatment of null and spatial
  infinity in general relativity. I - Universal structure, asymptotic
  symmetries, and conserved quantities at spatial infinity}},  J. Math. Phys.
  {\bf 19} (1978) 1542--1566.

\bibitem{Grant:2021sxk}
A.~M. Grant, K.~Prabhu and I.~Shehzad, {\it {The Wald-Zoupas prescription for
  asymptotic charges at null infinity in general relativity}},  Class. Quant.
  Grav. {\bf 39} (2022), no.~8 085002
  [\href{http://arXiv.org/abs/2105.05919}{{\tt 2105.05919}}].

\bibitem{Ashtekar:2023wfn}
A.~Ashtekar and N.~Khera, {\it {Unified treatment of null and spatial infinity
  III: asymptotically minkowski space-times}},  JHEP {\bf 02} (2024) 210
  [\href{http://arXiv.org/abs/2311.14130}{{\tt 2311.14130}}].

\bibitem{Ashtekar:2023zul}
A.~Ashtekar and N.~Khera, {\it {Unified Treatment of null and Spatial Infinity
  IV: Angular Momentum at Null and Spatial Infinity}},
  \href{http://arXiv.org/abs/2311.14190}{{\tt 2311.14190}}.

\bibitem{Robinson:1960zzb}
I.~Robinson and A.~Trautman, {\it {Spherical Gravitational Waves}},  Phys. Rev.
  Lett. {\bf 4} (1960) 431--432.

\bibitem{Barnich:2026wpw}
G.~Barnich and A.~Seraj, {\it {Memory of Robinson-Trautman waves}},
  \href{http://arXiv.org/abs/2604.16703}{{\tt 2604.16703}}.

\bibitem{Ashtekar:2014zsa}
A.~Ashtekar, {\it {Geometry and Physics of Null Infinity}},
  \href{http://arXiv.org/abs/1409.1800}{{\tt 1409.1800}}.

\bibitem{Barnich:2010eb}
G.~Barnich and C.~Troessaert, {\it {Aspects of the BMS/CFT correspondence}},
  JHEP {\bf 05} (2010) 062 [\href{http://arXiv.org/abs/1001.1541}{{\tt
  1001.1541}}].

\bibitem{Barnich:2016lyg}
G.~Barnich and C.~Troessaert, {\it {Finite BMS transformations}},  JHEP {\bf
  03} (2016) 167 [\href{http://arXiv.org/abs/1601.04090}{{\tt 1601.04090}}].

\bibitem{Hopfmuller:2018fni}
F.~Hopfm\"uller and L.~Freidel, {\it {Null Conservation Laws for Gravity}},
  Phys. Rev. D {\bf 97} (2018), no.~12 124029
  [\href{http://arXiv.org/abs/1802.06135}{{\tt 1802.06135}}].

\bibitem{Chandrasekaran:2020wwn}
V.~Chandrasekaran and A.~J. Speranza, {\it {Anomalies in gravitational charge
  algebras of null boundaries and black hole entropy}},  JHEP {\bf 01} (2021)
  137 [\href{http://arXiv.org/abs/2009.10739}{{\tt 2009.10739}}].

\bibitem{Freidel:2021cjp}
L.~Freidel, R.~Oliveri, D.~Pranzetti and S.~Speziale, {\it {Extended corner
  symmetry, charge bracket and Einstein's equations}},  JHEP {\bf 09} (2021)
  083 [\href{http://arXiv.org/abs/2104.12881}{{\tt 2104.12881}}].

\bibitem{Rignon-Bret:2024gcx}
A.~Rignon-Bret and S.~Speziale, {\it {Centerless BMS charge algebra}},  Phys.
  Rev. D {\bf 110} (2024), no.~4 044050
  [\href{http://arXiv.org/abs/2405.01526}{{\tt 2405.01526}}].

\bibitem{Iyer:1994ys}
V.~Iyer and R.~M. Wald, {\it {Some properties of Noether charge and a proposal
  for dynamical black hole entropy}},  Phys. Rev. D {\bf 50} (1994) 846--864
  [\href{http://arXiv.org/abs/gr-qc/9403028}{{\tt gr-qc/9403028}}].

\bibitem{Compere:2018ylh}
G.~Comp\`ere, A.~Fiorucci and R.~Ruzziconi, {\it {Superboost transitions,
  refraction memory and super-Lorentz charge algebra}},  JHEP {\bf 11} (2018)
  200 [\href{http://arXiv.org/abs/1810.00377}{{\tt 1810.00377}}]. [Erratum:
  JHEP 04, 172 (2020)].

\bibitem{McNees:2024iyu}
R.~McNees and C.~Zwikel, {\it {The symplectic potential for leaky boundaries}},
   JHEP {\bf 01} (2025) 049 [\href{http://arXiv.org/abs/2408.13203}{{\tt
  2408.13203}}].

\bibitem{Dray:1984gz}
T.~Dray, {\it {Momentum Flux At Null Infinity}},  Class. Quant. Grav. {\bf 2}
  (1985) L7--L10.

\bibitem{Barnich:2010ojg}
G.~Barnich and C.~Troessaert, {\it {Supertranslations call for
  superrotations}},  PoS {\bf CNCFG2010} (2010) 010
  [\href{http://arXiv.org/abs/1102.4632}{{\tt 1102.4632}}].

\bibitem{Flanagan:2019vbl}
E.~E. Flanagan, K.~Prabhu and I.~Shehzad, {\it {Extensions of the asymptotic
  symmetry algebra of general relativity}},  JHEP {\bf 01} (2020) 002
  [\href{http://arXiv.org/abs/1910.04557}{{\tt 1910.04557}}].

\bibitem{Odak:2022ndm}
G.~Odak, A.~Rignon-Bret and S.~Speziale, {\it {Wald-Zoupas prescription with
  soft anomalies}},  Phys. Rev. D {\bf 107} (2023), no.~8 084028
  [\href{http://arXiv.org/abs/2212.07947}{{\tt 2212.07947}}].

\bibitem{Rignon-Bret:2024wlu}
A.~Rignon-Bret and S.~Speziale, {\it {General covariance and boundary symmetry
  algebras}},  EPL {\bf 149} (2025), no.~6 69002
  [\href{http://arXiv.org/abs/2403.00730}{{\tt 2403.00730}}].

\bibitem{Wald:1999wa}
R.~M. Wald and A.~Zoupas, {\it {A General definition of 'conserved quantities'
  in general relativity and other theories of gravity}},  Phys. Rev. D {\bf 61}
  (2000) 084027 [\href{http://arXiv.org/abs/gr-qc/9911095}{{\tt
  gr-qc/9911095}}].

\bibitem{Duval:2014uva}
C.~Duval, G.~W. Gibbons and P.~A. Horvathy, {\it {Conformal Carroll groups and
  BMS symmetry}},  Class. Quant. Grav. {\bf 31} (2014) 092001
  [\href{http://arXiv.org/abs/1402.5894}{{\tt 1402.5894}}].

\bibitem{RBScharges}
A.~Rignon-Bret and S.~Speziale, {\it {Covariant generalized angular momentum
  for rest-frame Bondi spheres}},  to appear.

\bibitem{Donnay:2016ejv}
L.~Donnay, G.~Giribet, H.~A. Gonz\'alez and M.~Pino, {\it {Extended Symmetries
  at the Black Hole Horizon}},  JHEP {\bf 09} (2016) 100
  [\href{http://arXiv.org/abs/1607.05703}{{\tt 1607.05703}}].

\bibitem{Chandrasekaran:2018aop}
V.~Chandrasekaran, E.~E. Flanagan and K.~Prabhu, {\it {Symmetries and charges
  of general relativity at null boundaries}},  JHEP {\bf 11} (2018) 125
  [\href{http://arXiv.org/abs/1807.11499}{{\tt 1807.11499}}].

\bibitem{Adami:2021nnf}
H.~Adami, D.~Grumiller, M.~M. Sheikh-Jabbari, V.~Taghiloo, H.~Yavartanoo and
  C.~Zwikel, {\it {Null boundary phase space: slicings, news \& memory}},  JHEP
  {\bf 11} (2021) 155 [\href{http://arXiv.org/abs/2110.04218}{{\tt
  2110.04218}}].

\bibitem{Chandrasekaran:2021hxc}
V.~Chandrasekaran, E.~E. Flanagan, I.~Shehzad and A.~J. Speranza, {\it
  {Brown-York charges at null boundaries}},  JHEP {\bf 01} (2022) 029
  [\href{http://arXiv.org/abs/2109.11567}{{\tt 2109.11567}}].

\bibitem{Ashtekar:2021wld}
A.~Ashtekar, N.~Khera, M.~Kolanowski and J.~Lewandowski, {\it {Non-expanding
  horizons: multipoles and the symmetry group}},  JHEP {\bf 01} (2022) 028
  [\href{http://arXiv.org/abs/2111.07873}{{\tt 2111.07873}}].

\bibitem{Ashtekar:2021kqj}
A.~Ashtekar, N.~Khera, M.~Kolanowski and J.~Lewandowski, {\it {Charges and
  fluxes on (perturbed) non-expanding horizons}},  JHEP {\bf 02} (2022) 066
  [\href{http://arXiv.org/abs/2112.05608}{{\tt 2112.05608}}].

\bibitem{Chandrasekaran:2023vzb}
V.~Chandrasekaran and E.~E. Flanagan, {\it {Horizon phase spaces in general
  relativity}},  JHEP {\bf 07} (2024) 017
  [\href{http://arXiv.org/abs/2309.03871}{{\tt 2309.03871}}].

\bibitem{Odak:2023pga}
G.~Odak, A.~Rignon-Bret and S.~Speziale, {\it {General gravitational charges on
  null hypersurfaces}},  JHEP {\bf 12} (2023) 038
  [\href{http://arXiv.org/abs/2309.03854}{{\tt 2309.03854}}].

\bibitem{Ciambelli:2023mir}
L.~Ciambelli, L.~Freidel and R.~G. Leigh, {\it {Null Raychaudhuri: canonical
  structure and the dressing time}},  JHEP {\bf 01} (2024) 166
  [\href{http://arXiv.org/abs/2309.03932}{{\tt 2309.03932}}].

\bibitem{Ashtekar:2001is}
A.~Ashtekar, C.~Beetle and J.~Lewandowski, {\it {Mechanics of rotating isolated
  horizons}},  Phys. Rev. D {\bf 64} (2001) 044016
  [\href{http://arXiv.org/abs/gr-qc/0103026}{{\tt gr-qc/0103026}}].

\bibitem{Rignon-Bret:2023fjq}
A.~Rignon-Bret, {\it {Second law from the Noether current on null
  hypersurfaces}},  Phys. Rev. D {\bf 108} (2023), no.~4 044069
  [\href{http://arXiv.org/abs/2303.07262}{{\tt 2303.07262}}].

\bibitem{Hollands:2024vbe}
S.~Hollands, R.~M. Wald and V.~G. Zhang, {\it {Entropy of dynamical black
  holes}},  Phys. Rev. D {\bf 110} (2024), no.~2 024070
  [\href{http://arXiv.org/abs/2402.00818}{{\tt 2402.00818}}].

\bibitem{Visser:2024pwz}
M.~R. Visser and Z.~Yan, {\it {Properties of dynamical black hole entropy}},
  JHEP {\bf 10} (2024) 029 [\href{http://arXiv.org/abs/2403.07140}{{\tt
  2403.07140}}].

\bibitem{Freidel:2024jyf}
L.~Freidel, S.~F. Moosavian and D.~Pranzetti, {\it {On the definition of the
  spin charge in asymptotically-flat spacetimes}},  Class. Quant. Grav. {\bf
  42} (2025), no.~1 015011 [\href{http://arXiv.org/abs/2403.19547}{{\tt
  2403.19547}}].

\bibitem{Bondi:1960jsa}
H.~Bondi, {\it {Gravitational Waves in General Relativity}},  Nature {\bf 186}
  (1960), no.~4724 535--535.

\bibitem{BMS}
H.~Bondi, M.~G.~J. van~der Burg and A.~W.~K. Metzner, {\it {Gravitational waves
  in general relativity. 7. Waves from axisymmetric isolated systems}},  Proc.
  Roy. Soc. Lond. {\bf A269} (1962) 21--52.
%%CITATION = PRSLA,A269,21;%%

\bibitem{Sachs:1962wk}
R.~K. Sachs, {\it {Gravitational waves in general relativity. 8. Waves in
  asymptotically flat space-times}},  Proc. Roy. Soc. Lond. A {\bf 270} (1962)
  103--126.

\bibitem{Penrose:1964ge}
R.~Penrose, {\it {Conformal treatment of infinity}}, .

\bibitem{DePaoli:2017sar}
E.~De~Paoli and S.~Speziale, {\it {Sachs free data in real connection
  variables}},  JHEP {\bf 11} (2017) 205
  [\href{http://arXiv.org/abs/1707.00667}{{\tt 1707.00667}}].

\bibitem{Geiller:2022vto}
M.~Geiller and C.~Zwikel, {\it {The partial Bondi gauge: Further enlarging the
  asymptotic structure of gravity}},  SciPost Phys. {\bf 13} (2022) 108
  [\href{http://arXiv.org/abs/2205.11401}{{\tt 2205.11401}}].

\bibitem{Geiller:2024amx}
M.~Geiller and C.~Zwikel, {\it {The partial Bondi gauge: Gauge fixings and
  asymptotic charges}},  SciPost Phys. {\bf 16} (2024) 076
  [\href{http://arXiv.org/abs/2401.09540}{{\tt 2401.09540}}].

\bibitem{Ashtekar:1981ar}
A.~Ashtekar and T.~Dray, {\it {On the Existence of Solutions to Einstein's
  Equation With Nonzero Bondi News}},  Commun. Math. Phys. {\bf 79} (1981)
  581--589.

\bibitem{Barnich:2011mi}
G.~Barnich and C.~Troessaert, {\it {BMS charge algebra}},  JHEP {\bf 12} (2011)
  105 [\href{http://arXiv.org/abs/1106.0213}{{\tt 1106.0213}}].
%%CITATION = ARXIV:1106.0213;%%

\bibitem{ashtekar1982nut}
A.~Ashtekar and A.~Sen, {\it Nut 4-momenta are forever},  Journal of
  Mathematical Physics {\bf 23} (1982), no.~11 2168--2178.

\bibitem{Godazgar:2019dkh}
H.~Godazgar, M.~Godazgar and C.~Pope, {\it {Dual gravitational charges and soft
  theorems}},  JHEP {\bf 10} (2019) 123
  [\href{http://arXiv.org/abs/1908.01164}{{\tt 1908.01164}}].

\bibitem{Godazgar:2018qpq}
H.~Godazgar, M.~Godazgar and C.~N. Pope, {\it {New dual gravitational
  charges}},  Phys. Rev. D {\bf 99} (2019), no.~2 024013
  [\href{http://arXiv.org/abs/1812.01641}{{\tt 1812.01641}}].

\bibitem{Oliveri:2020xls}
R.~Oliveri and S.~Speziale, {\it {A note on dual gravitational charges}},  JHEP
  {\bf 12} (2020) 079 [\href{http://arXiv.org/abs/2010.01111}{{\tt
  2010.01111}}].

\bibitem{Damour:1984rbx}
T.~Damour, {\it {The Motion of Compact Bodies and Gravitational Radiation}},
  Fundam. Theor. Phys. {\bf 9} (1984) 89--106.

\bibitem{Boschetti:2026ogm}
G.~Boschetti and M.~Campiglia, {\it {Peeling-violating coefficients in
  classical gravitational scattering}},  Phys. Rev. D {\bf 113} (2026), no.~10
  104064 [\href{http://arXiv.org/abs/2603.22681}{{\tt 2603.22681}}].

\bibitem{Bieri:2023cyn}
L.~Bieri, {\it {Radiation and Asymptotics for Spacetimes with Non-Isotropic
  Mass}},  Pure Appl. Math. Quart. {\bf 20} (2024), no.~4 1601--1634
  [\href{http://arXiv.org/abs/2304.00611}{{\tt 2304.00611}}].

\bibitem{Geiller:2024ryw}
M.~Geiller, A.~Laddha and C.~Zwikel, {\it {Symmetries of the gravitational
  scattering in the absence of peeling}},  JHEP {\bf 12} (2024) 081
  [\href{http://arXiv.org/abs/2407.07978}{{\tt 2407.07978}}].

\bibitem{Herfray:2021qmp}
Y.~Herfray, {\it {Carrollian manifolds and null infinity: a view from Cartan
  geometry}},  Class. Quant. Grav. {\bf 39} (2022), no.~21 215005
  [\href{http://arXiv.org/abs/2112.09048}{{\tt 2112.09048}}].

\bibitem{Fiorucci:2025twa}
A.~Fiorucci, S.~Pekar, P.~Marios~Petropoulos and M.~Vilatte, {\it
  {Carrollian-holographic Derivation of BMS Flux-balance Laws}},
  \href{http://arXiv.org/abs/2505.00077}{{\tt 2505.00077}}.

\bibitem{Campiglia:2015yka}
M.~Campiglia and A.~Laddha, {\it {New symmetries for the Gravitational
  S-matrix}},  JHEP {\bf 04} (2015) 076
  [\href{http://arXiv.org/abs/1502.02318}{{\tt 1502.02318}}].

\bibitem{Strominger:2013jfa}
A.~Strominger, {\it {On BMS Invariance of Gravitational Scattering}},  JHEP
  {\bf 07} (2014) 152 [\href{http://arXiv.org/abs/1312.2229}{{\tt 1312.2229}}].

\bibitem{He:2014laa}
T.~He, V.~Lysov, P.~Mitra and A.~Strominger, {\it {BMS supertranslations and
  Weinberg's soft graviton theorem}},  JHEP {\bf 05} (2015) 151
  [\href{http://arXiv.org/abs/1401.7026}{{\tt 1401.7026}}].

\bibitem{Campiglia:2021bap}
M.~Campiglia and A.~Laddha, {\it {BMS Algebra, Double Soft Theorems, and All
  That}},  \href{http://arXiv.org/abs/2106.14717}{{\tt 2106.14717}}.

\bibitem{Donnelly:2020xgu}
W.~Donnelly, L.~Freidel, S.~F. Moosavian and A.~J. Speranza, {\it
  {Gravitational edge modes, coadjoint orbits, and hydrodynamics}},  JHEP {\bf
  09} (2021) 008 [\href{http://arXiv.org/abs/2012.10367}{{\tt 2012.10367}}].

\bibitem{Ciambelli:2018wre}
L.~Ciambelli, C.~Marteau, A.~C. Petkou, P.~M. Petropoulos and K.~Siampos, {\it
  {Flat holography and Carrollian fluids}},  JHEP {\bf 07} (2018) 165
  [\href{http://arXiv.org/abs/1802.06809}{{\tt 1802.06809}}].

\bibitem{Compere:2019bua}
G.~Comp\`ere, A.~Fiorucci and R.~Ruzziconi, {\it {The $\Lambda$-BMS$_4$ group
  of dS$_4$ and new boundary conditions for AdS$_4$}},  Class. Quant. Grav.
  {\bf 36} (2019), no.~19 195017 [\href{http://arXiv.org/abs/1905.00971}{{\tt
  1905.00971}}]. [Erratum: Class.Quant.Grav. 38, 229501 (2021)].

\bibitem{Ciambelli:2022cfr}
L.~Ciambelli and R.~G. Leigh, {\it {Universal corner symmetry and the orbit
  method for gravity}},  Nucl. Phys. B {\bf 986} (2023) 116053
  [\href{http://arXiv.org/abs/2207.06441}{{\tt 2207.06441}}].

\bibitem{Campoleoni:2023fug}
A.~Campoleoni, A.~Delfante, S.~Pekar, P.~M. Petropoulos, D.~Rivera-Betancour
  and M.~Vilatte, {\it {Flat from anti de Sitter}},  JHEP {\bf 12} (2023) 078
  [\href{http://arXiv.org/abs/2309.15182}{{\tt 2309.15182}}].

\bibitem{Flanagan:2023jio}
E.~E. Flanagan and D.~A. Nichols, {\it {Fully nonlinear transformations of the
  Weyl-Bondi-Metzner-Sachs asymptotic symmetry group}},
  \href{http://arXiv.org/abs/2311.03130}{{\tt 2311.03130}}.

\bibitem{Speziale:2025lkm}
S.~Speziale, {\it {GGI lectures on boundary and asymptotic symmetries}},
  Class. Quant. Grav. {\bf 43} (2026), no.~16 163001
  [\href{http://arXiv.org/abs/2512.16810}{{\tt 2512.16810}}].

\bibitem{PenroseRindler2}
R.~Penrose and W.~Rindler, {\em {Spinors And Space-Time. Vol. 2: Spinor And
  Twistor Methods In Space-Time Geometry}}.
\newblock CUP, 1986.
%%CITATION = INSPIRE-238378;%%

\bibitem{Ciambelli:2018xat}
L.~Ciambelli, C.~Marteau, A.~C. Petkou, P.~M. Petropoulos and K.~Siampos, {\it
  {Covariant Galilean versus Carrollian hydrodynamics from relativistic
  fluids}},  Class. Quant. Grav. {\bf 35} (2018), no.~16 165001
  [\href{http://arXiv.org/abs/1802.05286}{{\tt 1802.05286}}].

\bibitem{Chandrasekaran:2022cip}
V.~Chandrasekaran, R.~Longo, G.~Penington and E.~Witten, {\it {An algebra of
  observables for de Sitter space}},  JHEP {\bf 02} (2023) 082
  [\href{http://arXiv.org/abs/2206.10780}{{\tt 2206.10780}}].

\bibitem{DeVuyst:2024fxc}
J.~De~Vuyst, S.~Eccles, P.~A. Hoehn and J.~Kirklin, {\it {Crossed products and
  quantum reference frames: on the observer-dependence of gravitational
  entropy}},  JHEP {\bf 07} (2025) 063
  [\href{http://arXiv.org/abs/2412.15502}{{\tt 2412.15502}}].

\bibitem{Giesel:2024xtb}
K.~Giesel, V.~Kabel and W.~Wieland, {\it {Linking Edge Modes and Geometrical
  Clocks in Linearized Gravity}},  \href{http://arXiv.org/abs/2410.17339}{{\tt
  2410.17339}}.

\bibitem{Speranza:2025joj}
A.~J. Speranza, {\it {An intrinsic cosmological observer}},
  \href{http://arXiv.org/abs/2504.07630}{{\tt 2504.07630}}.

\bibitem{DeLorenzo:2017tgx}
T.~De~Lorenzo and A.~Perez, {\it {Light Cone Thermodynamics}},  Phys. Rev. D
  {\bf 97} (2018), no.~4 044052 [\href{http://arXiv.org/abs/1707.00479}{{\tt
  1707.00479}}].

\bibitem{Donnay:2015abr}
L.~Donnay, G.~Giribet, H.~A. Gonzalez and M.~Pino, {\it {Supertranslations and
  Superrotations at the Black Hole Horizon}},  Phys. Rev. Lett. {\bf 116}
  (2016), no.~9 091101 [\href{http://arXiv.org/abs/1511.08687}{{\tt
  1511.08687}}].

\bibitem{Grumiller:2019fmp}
D.~Grumiller, A.~P\'erez, M.~M. Sheikh-Jabbari, R.~Troncoso and C.~Zwikel, {\it
  {Spacetime structure near generic horizons and soft hair}},  Phys. Rev. Lett.
  {\bf 124} (2020), no.~4 041601 [\href{http://arXiv.org/abs/1908.09833}{{\tt
  1908.09833}}].

\bibitem{Duval:2014lpa}
C.~Duval, G.~W. Gibbons and P.~A. Horvathy, {\it {Conformal Carroll groups}},
  J. Phys. A {\bf 47} (2014), no.~33 335204
  [\href{http://arXiv.org/abs/1403.4213}{{\tt 1403.4213}}].

\bibitem{ashtekar1980null}
A.~Ashtekar and B.~G. Schmidt, {\it Null infinity and killing fields},  Journal
  of Mathematical Physics {\bf 21} (1980), no.~4 862--867.

\bibitem{Wald:1993nt}
R.~M. Wald, {\it {Black hole entropy is the Noether charge}},  Phys. Rev. D
  {\bf 48} (1993), no.~8 R3427--R3431
  [\href{http://arXiv.org/abs/gr-qc/9307038}{{\tt gr-qc/9307038}}].

\bibitem{Jacobson:1993vj}
T.~Jacobson, G.~Kang and R.~C. Myers, {\it {On black hole entropy}},  Phys.
  Rev. D {\bf 49} (1994) 6587--6598
  [\href{http://arXiv.org/abs/gr-qc/9312023}{{\tt gr-qc/9312023}}].

\bibitem{Ashtekar:2025qqa}
A.~Ashtekar, D.~E. Paraizo and J.~Shu, {\it {Thermodynamics of Black Holes, Far
  from Equilibrium}},  Phys. Rev. Lett. {\bf 136} (2026), no.~25 251405
  [\href{http://arXiv.org/abs/2512.11659}{{\tt 2512.11659}}].

\bibitem{Ashtekar:2026jdz}
A.~Ashtekar, D.~E. Paraizo and J.~Shu, {\it {Thermodynamics of dynamical black
  holes beyond perturbation theory}},  Gen. Rel. Grav. {\bf 58} (2026), no.~8
  91 [\href{http://arXiv.org/abs/2604.00170}{{\tt 2604.00170}}].

\bibitem{Rignon-Bret:2024zhj}
A.~Rignon-Bret, {\it {Black hole thermodynamic potentials for asymptotic
  observers}},  Phys. Rev. D {\bf 110} (2024), no.~12 124002
  [\href{http://arXiv.org/abs/2406.15843}{{\tt 2406.15843}}].

\bibitem{Rignon-Bret:2026ttb}
A.~Rignon-Bret and M.~Vilatte, {\it {Black hole thermodynamics at null
  infinity. I. Dual generalized second law}},  Phys. Rev. D {\bf 114} (2026),
  no.~6 065012 [\href{http://arXiv.org/abs/2601.03353}{{\tt 2601.03353}}].

\bibitem{Rignon-Bret:2026jzt}
A.~Rignon-Bret and M.~Vilatte, {\it {Black hole thermodynamics at null
  infinity. II. Open systems, Markovian dynamics, and work extraction from
  nonrotating black holes}},  Phys. Rev. D {\bf 114} (2026), no.~6 065011
  [\href{http://arXiv.org/abs/2601.03356}{{\tt 2601.03356}}].

\bibitem{Kay:1988mu}
B.~S. Kay and R.~M. Wald, {\it {Theorems on the Uniqueness and Thermal
  Properties of Stationary, Nonsingular, Quasifree States on Space-Times with a
  Bifurcate Killing Horizon}},  Phys. Rept. {\bf 207} (1991) 49--136.

\bibitem{Ashtekar:2000hw}
A.~Ashtekar, S.~Fairhurst and B.~Krishnan, {\it {Isolated horizons: Hamiltonian
  evolution and the first law}},  Phys. Rev. D {\bf 62} (2000) 104025
  [\href{http://arXiv.org/abs/gr-qc/0005083}{{\tt gr-qc/0005083}}].

\bibitem{Fu:2026}
W.-T. Fu, M.-F. Ji, Y.-S. Zhou and L.-M. Cao, {\it The entropy of black hole
  under second-order deviation from equilibrium},
  \href{http://arXiv.org/abs/2606.16757}{{\tt 2606.16757}}.

\bibitem{Fu:2026ddy}
W.-T. Fu, M.-F. Ji, Y.-S. Zhou and L.-M. Cao, {\it {The entropy of dynamical
  black holes deviating from electrovacuum in second order}},
  \href{http://arXiv.org/abs/2607.12794}{{\tt 2607.12794}}.

\bibitem{Ruzziconi:2025fct}
R.~Ruzziconi and C.~Zwikel, {\it {Celestial symmetries of black hole
  horizons}},  Phys. Rev. D {\bf 113} (2026), no.~4 L041504
  [\href{http://arXiv.org/abs/2504.08027}{{\tt 2504.08027}}].

\bibitem{Ruzziconi:2025fuy}
R.~Ruzziconi and C.~Zwikel, {\it {Celestial Lw1+{\ensuremath{\infty}}
  symmetries and subleading phase space of null hypersurfaces}},  Phys. Rev. D
  {\bf 113} (2026), no.~4 044067 [\href{http://arXiv.org/abs/2511.07525}{{\tt
  2511.07525}}].

\bibitem{Agrawal:2025fsv}
S.~Agrawal, P.~Charalambous and L.~Donnay, {\it {Null infinity as an inverted
  extremal horizon: Matching an infinite set of conserved quantities for
  gravitational perturbations}},  SciPost Phys. {\bf 20} (2026), no.~2 054
  [\href{http://arXiv.org/abs/2506.15526}{{\tt 2506.15526}}].

\bibitem{deAguiarAlves:2025dce}
N.~de~Aguiar~Alves and A.~G.~S. Landulfo, {\it {Null infinity as a Killing
  horizon}},  Phys. Rev. D {\bf 112} (2025), no.~6 065017
  [\href{http://arXiv.org/abs/2504.12514}{{\tt 2504.12514}}].

\bibitem{Adamo:2026wyb}
M.~Adamo, L.~Ciambelli, F.~Diaz, M.~Imseis, L.~Sanhueza and S.~Speziale, {\it
  {BMS Charges from Null Hypersurfaces}},
  \href{http://arXiv.org/abs/2611.27488}{{\tt 2611.27488}}.

\bibitem{Rignon-Bret:2024mef}
A.~Rignon-Bret and S.~Speziale, {\it {Spatially local energy density of
  gravitational waves}},  JHEP {\bf 03} (2025) 048
  [\href{http://arXiv.org/abs/2405.08808}{{\tt 2405.08808}}].

\end{thebibliography}
%%----------------------------------------------------------------------------

\providecommand{\href}[2]{#2}\begingroup\raggedright\endgroup

%--------------------------------------------------------------
\end{document}